%% file: main.tex
\pdfoutput=1
\documentclass[letterpaper,twocolumn,10pt]{article}

\PassOptionsToPackage{unicode}{hyperref}
\usepackage{amsmath,amssymb,amsthm}
\usepackage{usenix-2019-v3}

\usepackage{textcomp}
\usepackage{graphicx}
\usepackage{xcolor}
\usepackage{url}
\usepackage{float}
\usepackage{placeins}
\usepackage{enumitem,fancyvrb}
\usepackage{booktabs,multirow,longtable,makecell,array,tabularx}
\usepackage{xspace}
\usepackage{siunitx}
\usepackage{listings}
\usepackage[ruled,vlined,linesnumbered]{algorithm2e}

\hypersetup{colorlinks=true,linkcolor=blue,citecolor=blue,urlcolor=blue}
\usepackage[noabbrev,capitalise]{cleveref}

\crefformat{section}{\S#2#1#3}
\crefformat{subsection}{\S#2#1#3}
\crefformat{subsubsection}{\S#2#1#3}

\usepackage{pgfplots}
\usepackage{pgfplotstable}
\usepgfplotslibrary{groupplots,fillbetween}
\usetikzlibrary{patterns}
\pgfplotsset{compat=1.18}
\input{plots/styles.tex}

\RecustomVerbatimEnvironment{Verbatim}{Verbatim}{frame=single,tabsize=4,fontsize=\footnotesize}
\newcommand{\parab}[1]{\noindent\textbf{#1}}
\newcommand{\sysname}{TRIAD\xspace}
\newcommand{\sys}{\sysname}

\newcolumntype{Y}{>{\raggedright\arraybackslash}X}

\theoremstyle{definition}

\theoremstyle{plain}
\newtheorem{theorem}{Theorem}[section]

\crefname{invariant}{Invariant}{Invariants}
\crefname{theorem}{Theorem}{Theorems}
\crefname{lemma}{Lemma}{Lemmas}
\crefname{corollary}{Corollary}{Corollaries}

\title{\textbf{TRIAD: An INC-Native Transport with In-band Resource Coordination}}
\author{
{\rm Ruizhe Zhou$^1$, Ziyu Wang$^1$, Yuan Yao$^1$, Tianyu Bai$^1$, Haoyang Tian$^1$,} \\
{\rm Weize Gao$^1$, Junkai Chen$^1$, Shaoke Fang$^1$, Yitao Yuan$^1$,} \\
{\rm Jianglong Nie$^1$, Yuanfeng Chen$^2$, Xiangrui Yang$^2$, Wenfei Wu$^{1,}$\thanks{Corresponding author: wenfeiwu@pku.edu.cn}} \\[0.6em]
$^1$Peking University \quad $^2$National University of Defense Technology
}
\date{}

\input{zilimacros}

\begin{document}

\maketitle

\input{section/0-abstract}
\input{section/1-introduction}

\input{section/2-problem}

\input{section/3-design}

\input{section/4-coordination}
\input{section/5-implementation}
\input{section/6-evaluation}
\input{section/7-related}
\input{section/8-conclusion}

\newpage\clearpage

\bibliographystyle{plain}
\bibliography{ref}

\newpage\clearpage

\input{section/9-appendix}
\end{document}

%% file: plots/styles.tex
\usetikzlibrary{patterns,plotmarks,arrows.meta,positioning,calc,fit,
  backgrounds,shapes.geometric,matrix}

\definecolor{spRed}{HTML}{D32F2F}    % MOSAIC mRed    / TOP oitcRed
\definecolor{spBlue}{HTML}{1E88E5}   % MOSAIC mBlue   / TOP oitcBlue
\definecolor{spOrange}{HTML}{D97706} % Dark orange keeps fine strokes legible.
\definecolor{spGreen}{HTML}{43A047}  % MOSAIC mGreen  / TOP oitcGreen
\definecolor{spPurple}{HTML}{8E44CC} % TOP oitcPurple
\definecolor{spCyan}{HTML}{00ACC1}   % TOP oitcCyan
\definecolor{spGray}{HTML}{7A858F}   % TOP oitcGray  (notes, secondary text)
\definecolor{spTick}{HTML}{929BA3}   % TOP oitcTick  (axis tick marks)
\definecolor{spInk}{HTML}{24313D}    % TOP oitcInk   (concept-figure strokes/text)
\definecolor{spLine}{HTML}{A9B2BA}   % TOP oitcLine  (panel border)
\definecolor{spPanel}{HTML}{F7F8F9}  % TOP oitcPanel (panel background)
\definecolor{spBlack}{HTML}{000000}
\colorlet{arborBlue}{spBlue}
\colorlet{arborRed}{spRed}
\colorlet{arborOrange}{spOrange}
\colorlet{arborGreen}{spGreen}
\colorlet{arborPurple}{spPurple}
\colorlet{arborCyan}{spCyan}
\colorlet{arborGray}{spGray}
\colorlet{arborInk}{spInk}
\colorlet{arborPanel}{spPanel}
\colorlet{ArborBlue}{spBlue}
\colorlet{ArborSky}{spCyan}
\colorlet{ArborOrange}{spOrange}
\colorlet{ArborGreen}{spGreen}
\colorlet{ArborPurple}{spPurple}
\colorlet{ArborGray}{spGray}
\colorlet{ArborLightGray}{spLine}

\providecommand{\SPBarOutlineWidth}{0.6pt}

\pgfplotsset{
  compat=1.18,
  ybar/.append style={xtick align=inside},
  ybar stacked/.append style={xtick align=inside},
  arbor axis/.style={
    axis lines=box,
    axis line style={draw=black, line width=0.5pt},
    tick align=inside, xtick align=inside, ytick align=inside,
    tick pos=both, xtick pos=both, ytick pos=both,
    major tick length=3.6pt, minor tick length=2pt,
    tick style={draw=spTick, line width=0.6pt},
    x tick style={draw=spTick, line width=0.6pt},
    y tick style={draw=spTick, line width=0.6pt},
    major tick style={draw=spTick, line width=0.6pt},
    minor tick style={draw=spTick, line width=0.5pt},
    ymajorgrids, xmajorgrids=false,
    grid style={solid, gray!45, line width=0.3pt},
    label style={font=\footnotesize},
    tick label style={font=\footnotesize},
    title style={font=\footnotesize},
    legend style={font=\footnotesize, draw=none, fill=white,
      inner sep=1.5pt, cells={anchor=west},
      /tikz/every even column/.append style={column sep=4pt}},
    legend cell align=left,
    every axis plot/.append style={line width=0.85pt},
    error bars/error bar style={solid, line width=0.5pt},
    error bars/error mark options={rotate=90, mark size=1.6pt,
      line width=0.5pt},
    scaled ticks=false,
    clip=false,
  },
  arbor panel/.style={
    title style={font=\bfseries\footnotesize,
      at={(axis description cs:0.5,1)}, anchor=south, yshift=-2pt},
  },
  arbor compact axis/.style={
    arbor axis,
    major tick length=3pt,
  },
}

\tikzset{
  sp line base/.style={line width=0.85pt, solid, mark size=1.7pt,
    mark options={solid, fill=white, line width=0.6pt}},
  m0line/.style={sp line base, spRed,    mark=o},
  m1line/.style={sp line base, spBlue, mark=square,
    dash pattern=on 4pt off 2pt},
  m2line/.style={sp line base, spOrange, mark=triangle, mark size=2.1pt,
    densely dotted},
  m3line/.style={sp line base, spGreen, mark=diamond, mark size=2.1pt,
    dash pattern=on 4pt off 1.5pt on 0.8pt off 1.5pt},
  m4line/.style={sp line base, spPurple, mark=pentagon,
    dash pattern=on 4pt off 1.5pt on 0.8pt off 1.5pt on 0.8pt off 1.5pt},
  m5line/.style={sp line base, spBlack,  mark=star,
    dash pattern=on 7pt off 2pt,
    mark options={solid, line width=0.6pt}},
  m6line/.style={sp line base, spCyan,   mark=triangle,
    mark options={solid, rotate=180, fill=white, line width=0.6pt}},
  m0mark/.style={m0line, only marks},
  m1mark/.style={m1line, only marks},
  m2mark/.style={m2line, only marks},
  m3mark/.style={m3line, only marks},
  m4mark/.style={m4line, only marks},
  m5mark/.style={m5line, only marks},
  sp ref line/.style={spGray, densely dashed, line width=0.6pt, mark=none},
  sp bound line/.style={black, densely dotted, line width=0.6pt, mark=none},
  sp budget line/.style={black, dashdotted, line width=0.7pt, mark=none},
  sp dashed/.style={densely dashed, line width=0.6pt},
  m0band/.style={fill=spRed,    fill opacity=0.12, draw=none},
  m1band/.style={fill=spBlue,   fill opacity=0.12, draw=none},
  m2band/.style={fill=spOrange, fill opacity=0.14, draw=none},
  m3band/.style={fill=spGreen,  fill opacity=0.12, draw=none},
  m4band/.style={fill=spPurple, fill opacity=0.12, draw=none},
  m5band/.style={fill=spBlack,  fill opacity=0.08, draw=none},
  sp shade/.style={fill=spPanel!60!spLine, fill opacity=0.45, draw=none},
  sp shade light/.style={fill=spBlue!6, draw=none},
}

\tikzset{
  m0bar/.style={draw=spRed,    fill=white, line width=\SPBarOutlineWidth,
    pattern=north east lines,  pattern color=spRed},
  m1bar/.style={draw=spBlue,   fill=white, line width=\SPBarOutlineWidth,
    pattern=north west lines,  pattern color=spBlue},
  m2bar/.style={draw=spOrange, fill=white, line width=\SPBarOutlineWidth,
    pattern=dots,              pattern color=spOrange},
  m3bar/.style={draw=spGreen,  fill=white, line width=\SPBarOutlineWidth,
    pattern=horizontal lines,  pattern color=spGreen},
  m4bar/.style={draw=spPurple, fill=white, line width=\SPBarOutlineWidth,
    pattern=crosshatch,        pattern color=spPurple},
  m5bar/.style={draw=spBlack,  fill=white, line width=\SPBarOutlineWidth,
    pattern=vertical lines,    pattern color=spBlack},
  m6bar/.style={draw=spCyan,   fill=white, line width=\SPBarOutlineWidth,
    pattern=vertical lines,    pattern color=spCyan},
  m0comp/.style={draw=spRed,    fill=spRed!30,
    postaction={pattern=north east lines, pattern color=spRed}},
  m1comp/.style={draw=spBlue,   fill=spBlue!28,
    postaction={pattern=north west lines, pattern color=spBlue}},
  m2comp/.style={draw=spOrange, fill=spOrange!30,
    postaction={pattern=dots,             pattern color=spOrange}},
  m3comp/.style={draw=spGreen,  fill=spGreen!28,
    postaction={pattern=horizontal lines, pattern color=spGreen}},
  m4comp/.style={draw=spPurple, fill=spPurple!28,
    postaction={pattern=crosshatch,       pattern color=spPurple}},
  m5comp/.style={draw=spBlack,  fill=black!15,
    postaction={pattern=vertical lines, pattern color=spBlack}},
  sp outlined bar/.style={fill=white, line width=\SPBarOutlineWidth},
}

\tikzset{
  sp panel/.style={draw=spLine, fill=spPanel, rounded corners=2pt,
    line width=0.55pt},
  sp module/.style={rectangle, draw=spInk, fill=white, rounded corners=1.5pt,
    line width=0.55pt, align=center, inner sep=2.5pt, minimum height=2.2em,
    text=spInk, font=\footnotesize},
  data module/.style={sp module, draw=spBlue, fill=spBlue!9, line width=0.6pt},
  host node/.style={sp module, draw=spBlue!85!black, fill=blue!20},
  switch node/.style={sp module, draw=spInk, fill=spPanel},
  agg cell/.style={rectangle, draw=spInk, fill=white, inner sep=0pt,
    minimum width=1.3em, minimum height=1.4em, font=\footnotesize,
    text=spInk},
  ok module/.style={sp module, draw=spGreen!75!black, fill=spGreen!10},
  warn module/.style={sp module, draw=spOrange!80!black, fill=spOrange!12},
  bad module/.style={sp module, draw=spRed!80!black, fill=spRed!10},
  ctrl module/.style={sp module, draw=spGray, fill=spPanel},
  sp queue/.style={matrix of nodes,
    nodes={draw=spInk, minimum width=1.35em, minimum height=1.55em,
      inner sep=0pt, font=\footnotesize, text=spInk},
    column sep=-\pgflinewidth, row sep=0pt, inner sep=0pt},
  step marker/.style={circle, draw=spInk, fill=spInk, text=white,
    font=\bfseries\footnotesize, inner sep=0pt, minimum size=1.6em},
  sp arrow base/.style={-{Latex[length=1.5mm,width=1.05mm]}, line width=0.7pt},
  mpacket arrow/.style={sp arrow base, draw=spBlue, densely dashed},
  rpacket arrow/.style={sp arrow base, draw=spOrange},
  feedback arrow/.style={sp arrow base, draw=spGreen!75!black},
  data arrow/.style={sp arrow base, draw=spBlue},
  ctrl arrow/.style={sp arrow base, draw=spGreen!75!black, line width=0.65pt},
  async arrow/.style={sp arrow base, draw=spGray, dashed, line width=0.65pt},
  plain arrow/.style={sp arrow base, draw=spInk},
  time axis/.style={-{Latex[length=1.4mm,width=1mm]}, draw=black!70,
    line width=0.5pt},
  event line/.style={black!55, densely dashed, line width=0.45pt},
  phase label/.style={font=\bfseries\footnotesize, text=spInk, align=center},
  small note/.style={font=\footnotesize, text=spGray, align=center},
  ink note/.style={font=\footnotesize, text=spInk, align=center},
  sub caption/.style={font=\footnotesize, text=spInk, align=center},
}

%% file: zilimacros.tex
\usepackage{titlesec}
\titlespacing*{\section}{0pt}{4pt}{3pt}
\titlespacing*{\subsection}{0pt}{3pt}{2pt}
\titlespacing*{\subsubsection}{0pt}{2pt}{1pt}

\usepackage[justification=RaggedRight,labelfont=bf,font=small,tableposition=below]{caption}

%% file: section/0-abstract.tex
% 在网集合通信(INC)在交换机内规约集合通信流量,片上 SRAM 用于缓冲中间结果,是其稀缺
% 资源。现有 INC 系统在三方面未能用好这份资源:通信组被钉在一棵树上而 fabric 的其它
% 路径闲置;交换机内存按作业分区或随机哈希,通信组无法把它填满;拖尾 rank 让聚合器在
% 同伴完成后仍被长期占用。三者都可以由协调解决——rank 之间协调路径、通信组之间协调
% 交换机内存、组内协调进度。中心化协调对逐包决策太慢,去中心化方案又无法最优分配。
\begin{abstract}

% memory is important
In-Network Collective (INC) is an effective way to accelerate collective communication, but it costs scarce switch memory (on-chip SRAM). 
% existing schemes are not satisfactory, due to txxx
When supporting concurrent communication groups in a shared switch fabric, existing INC solutions can hardly exploit the network-wide switch memory. Essentially, the traffic pattern is dynamic, but these solutions exhibit inabilities to achieve fast policy computation, resource efficiency, and rapid enforcement. 
% in-band management can solve the problem
We propose to leverage \emph{in-band resource management} as the principle to achieve the three abilities, where decision making and enforcement are performed along with the original user traffic. We construct a system named \sysname with this principle. \sysname provides an abstraction of TreeConnection which can derive six collective primitives and enable in-band coordination of multipath transmission, switch memory sharing, and group transmission progress. As a result, \sysname can exploit network-wide multipath resources, saturate switch memory, and avoid resource idle time due to stragglers.
% We build TRIAD, it is xx
% We implement TRIAD with DPDK, Tofino, and FPGA, 
We prototype \sysname as a library atop DPDK on hosts, and as INC functions on Tofino and FPGA. Our extensive experiments demonstrate that \sysname can accelerate collective communication and distributed training (e.g., 17.8-52.6\% in FSDP training on our testbed).

Our code is available at \url{https://anonymous.4open.science/r/TRIAD-NSDI/}.

\end{abstract}

%% file: section/1-introduction.tex
\section{Introduction}
\label{chap:intro}

% P1 背景与问题:在网集合通信(In-Network Collectives, INC)让交换机对途经的数据
% 就地计算,可有效减少网络流量以及重复的计算与传输,从而加速集合通信乃至整个并行计算
% 任务(如 AI 模型训练)。研究原型(ATP、SwitchML、NetReduce、A2TP 等)与商用交换机
% 特性(NVIDIA SHARP、Broadcom Tomahawk Ultra)都已证明这一点。INC 过程中,多个端点
% 的报文陆续抵达,交换机需要腾出片上 SRAM(下文称交换机内存)缓存中间结果等状态,这一
% 资源对 INC 的端到端性能至关重要。受交换芯片面积所限,交换机内存容量有限;而集群运行
% 时作业动态到达与离开,单个作业对网络的使用也是间歇性的。因此,如何把交换机内存分配给
% 各个作业(即其通信组),是决定性能的关键问题。
In-network collectives (INC) compute on data as it traverses the switches,
cutting network traffic as well as redundant computation and transmission,
and thereby accelerating collective communication and the parallel jobs built
on it, such as AI model training. Research prototypes, including ATP,
SwitchML, NetReduce, and A2TP~\cite{atp,switchml,netreduce,a2tp}, and
commercial switch features, such as NVIDIA SHARP and Broadcom Tomahawk
Ultra~\cite{sharp,tomahawk-ultra}, have demonstrated these gains. During
INC, packets from many endpoints arrive over time, so a switch must set
aside on-chip SRAM (called \emph{switch memory} in the following text) to buffer partial
results and other state; this resource is critical to end-to-end INC
performance. Chip area keeps switch memory scarce, whereas, in a running
cluster, jobs arrive and depart dynamically, and each job uses the network
only intermittently. 
\textit{Managing switch memory among jobs and their communication groups, therefore, is a key determinant of performance.}
% How switch memory is allocated among jobs, and among
% their communication groups, is therefore a key determinant of performance.

% P2 三点不足及其成因:现有方案在不同粒度上做分配决策——从粗到细依次对应
% job、collective、round(packet)的生命周期,粒度不同、权衡也不同:粗粒度
% 决策难以适应动态流量,过时的决策造成资源受限;细粒度决策必须在极短窗口
% 内完成决策与执行,决策的最优性与执行开销都影响其有效性(§2.2)。这些权衡
% 留下三点资源利用上的不足(\cref{sec:problem}):(1)多数方案未能利用 AI
% 集群中普遍存在的多路径交换机资源,未达到理论加速上限;(2)多个通信组共
% 享交换机时,受管理开销与策略最优性所限,(交换机内存, 占用时长)构成的二
% 维资源未被充分利用;(3)通信组内多端点的进度差异,会转化为(不必要的)资
% 源占用时长延长,挤占(本可更高效使用该资源的)其他通信组。
Existing schemes make allocation decisions at different granularities,
spanning from coarse to fine, over a job lifetime, a collective invocation, or a
packet round trip~(\cref{sec:problem}). However, this choice exhibits tradeoffs influencing resource efficiency.
Coarse-grained decisions struggle to adapt to
dynamic traffic, so stale decisions constrain resource efficiency; fine-grained
decisions must be made and enforced within a very short window, where both
policy optimality and enforcement overhead affect their effectiveness.
Existing schemes show three insufficiencies in terms of INC resource
efficiency (\cref{sec:problem}). 
\textbf{(i)} Most schemes do not exploit the available switch resources across
the multiple paths common in today's AI clusters, leaving the achievable 
INC resource unused.
\textbf{(ii)} When multiple groups share a switch, enforcement overhead and
policy optimality prevent the two-dimensional resources of switch memory and
occupancy time from being exploited~\cite{switchml,atp,a2tp,airp}.
\textbf{(iii)} When a group's endpoints progress
unevenly, the divergence surfaces as an unnecessarily long occupancy of
switch resources, crowding out other groups.

% P3 直觉:三点不足可由一个中心化 coordinator 解决——只要它能做出资源利用率
% 高的决策,且计算与实施该决策都低开销(去中心化协同,如 ATP 的随机哈希,通常
% 难以兼顾快速与高利用率,见脚注)。三点分别对应:(1)coordinator 协调一个通
% 信组的全部端点一致地使用多路径,既能用满多路径上的资源,又能保证数据在多
% 条路径上放置一致以维持正确性;(2)coordinator 用资源利用率高的策略管理交
% 换机上多个通信组的内存额度,并能快速分配与释放;(3)coordinator 让一个通
% 信组的多个端点按相近的进度发送数据,避免快端点在交换机上空等慢端点造成的
% 资源空闲。实现这一直觉的核心挑战,是让 coordinator 在很细的时间粒度下完成
% 决策并实施决策。
Intuitively, \textit{a centralized coordinator} that makes decisions with high
resource efficiency, at low computation and enforcement overhead, resolves
all three insufficiencies\footnote{Decentralized coordination, such as ATP's
random hashing, is typically unable to be both fast and
resource-efficient.}: \textbf{(i)} a coordinator can align every endpoint of a
group on the same multipath assignment, using the resources on all paths
while keeping data placed consistently across paths for correctness; 
\textbf{(ii)} a coordinator can manage the memory quotas of
multiple groups on a switch with a resource-efficient policy, allocating
and releasing them quickly; \textbf{(iii)} a coordinator can pace a group's
endpoints to keep their progress aligned, avoiding switch resources left idle by
fast endpoints waiting on a slow one.

% P4 系统与直觉的衔接:\sysname 的核心思路是把树状连接本身定义为传输抽象,
% 并在传输过程中做 in-band 决策,协调多路径选路、交换机内存分配与传输进度
% 三者——这正是 \sysname 得名的由来。该抽象称为 TreeConnection:它连接一个
% 通信组的多个端点、传输数据、并维护端点状态,其收发工作流可推导出六个常用
% 集合通信原语(§3)。一次 TreeConnection 传输中,端点分为一个 root 与多个
% leaf;root 及其相连的交换机是该组全部流量的必经之地(waypoint),能看到全
% 局状态——组内每个成员的发送速度与进度、交换机上并发活跃的其它组等——因此
% 适合承担第 3 段直觉中 coordinator 的角色。传输过程中,root 及其相连的交
% 换机实时做出决策,并把决策结果通过传输中的报文 in-band 携带给其它端点,
% 从而协调路径选择、交换机资源分配与传输进度。
The core challenge in realizing
this intuition is enabling the coordinator to choose resource-efficient policies
and act at a very fine time granularity, which motivates us to propose
\sysname\footnote{\textbf Tree-connection \textbf Route, 
\textbf In-band \textbf Allocation, and
progress \textbf Decisions}, an INC-native transport system. 
\sysname's main idea is to make the resource management decisions
in-band with transmission. \sysname defines a tree-shaped connection 
for collective communication, called
\emph{TreeConnection}; a TreeConnection connects the endpoints of a communication
group, carries their data, and maintains their per-endpoint state, with its
data-transfer workflow deriving all six INC primitives (\cref{sec:design}).
One transmission in a TreeConnection has a single \emph{root} endpoint and multiple \emph{leaf} endpoints;
the root is the waypoint that can view all members' traffic; thus, it can coordinate the multipath traffic distribution and progress among members. When multiple groups share a switch, the switch can also coordinate its memory allocation among groups. Thus, we place the coordinator on root endpoints and switches. During transmission, the
roots and switches decide in real time, and the traversing packets carry the decisions in band to the other endpoints, coordinating route
selection, switch-memory allocation, and progress.

We prototype \sysname on a testbed with four GPU servers, one Tofino switch, and one Alveo FPGA board, where the Tofino and FPGA interconnect and act as one INA-enabled switch. We develop host CCL on servers atop DPDK, INC functions on FPGA, and forwarding/multicast functions on Tofino. We also build a packet-level simulator to evaluate large-scale topologies and workloads. Testbed experiments show that  \sysname reduces mean
DDP job completion time (JCT) by 5.6--51.1\% against the fastest baseline , and
the mean FSDP2 JCT falls by 17.8--52.6\% relative to NCCL.
In simulations, a shared switch with 10.625~MiB memory saturates
96.8\% of NIC line rate as the job count grows to 256, outperforming the best baseline's 58.6\%.
This paper makes the following contributions:
\begin{itemize}[leftmargin=*,topsep=2pt,itemsep=1pt]
    % 贡献 1:原则 + 抽象
    \item In-band coordination as the principle for INC resource
          management, and the TreeConnection/TreeChannel abstraction enabling the route, memory, and progress coordination inside the collective's own packets.
    % 贡献 2:路径协调
    \item Root-driven multipath coordination that consistently distributes traffic to TreeChannels and saturates the multiple paths.
    % 贡献 3:内存协调 + 容量界
    \item A cyclic-pointer aggregator allocator shared by all groups at a
          switch, with a correctness argument and a proof that it fits the
          switch-wide memory budget without hurting throughput.
    % 贡献 4:进度协调

    \item Root-driven progress coordination across leaves, which overcomes the idle resource problem due to stragglers.
    % 贡献 5:实现与评估
    \item A prototype based on DPDK, Tofino, and Alveo V80 RTL, along with extensive
 evaluation showing the system effectiveness on microbenchmarks and DDP/FSDP2 training.
\end{itemize}

%% file: section/2-problem.tex
\section{Background}
\label{sec:problem}

We introduce existing INC solutions and analyze the shortcomings of their
resource management schemes, which motivate \sysname's design.

\subsection{INC Preliminaries}

\subsubsection{Semantics and Algorithms}
\parab{Collective Communication.} A parallel program launches multiple
processes, each called a \emph{rank} and assigned a distinct ID. A set
or subset of communicating ranks forms a communication \emph{group}.
Collective communication libraries (CCLs), such as MPI and NCCL,
provide commonly used communication patterns with fixed semantics.
This paper covers AllReduce, ReduceScatter, AllGather, Reduce, Broadcast,
and Barrier, which are widely used in HPC and AI programs.

% \wwu{move to appendix if no pages.}
AllReduce means summing up all group members' vectors and returning the result to all. Barrier does not compute on data but synchronizes the progress of ranks, which is equivalent to an AllReduce without data. Reduce means summing up all group members' vectors but giving the result to one member. ReduceScatter means summing up all group members' vectors, partitioning the result evenly, and giving each partition to one group member, which can actually be executed as multiple sequential or parallel Reduces. Broadcast is the reverse of Reduce; it means sending one rank's vector to all group members. AllGather means concatenating all group members' vectors into one and sending the result to all members, which can be executed as multiple sequential or parallel Broadcasts. As Barrier, ReduceScatter, and AllGather can be derived from the other three, this paper focuses on AllReduce, Reduce, and Broadcast. Typical algorithms for running collectives are ring-based or tree-based. 
% \wwu{cite sth.}

\parab{In-Network Collectives (INC).} INC is a method of running collective communications. INC organizes group ranks and network switches in a \emph{tree}.
For AllReduce, all group members send their vectors as sequences of packets that meet in the network switch; the switch adds up packets with the same vector element indexes to generate a result packet and multicasts the result packet to all group members. For Reduce, all members except the result receiver send the sequences of packets; the switch adds up packets but sends the result packet to the receiver; the receiver adds its own vector as the final result. For Broadcast, the sender delivers the sequence of packets to the switch; the switch multicasts the packets to all receivers.

Existing INC protocols typically use equal-sized packets numbered with
consecutive \textit{packet sequence numbers (PSN)}, with every group
member's sequence starting at the same PSN. Under these conventions,
``summing packets with the same vector-element indices'' is equivalent
to ``summing packets with the same PSN.''

\input{plots/row-motivation.tex}

\subsubsection{INC Resource Management Schemes}
\label{sec:inc-resource-management}

% switch memory organization, and flow control
Packets with the same PSN arrive at the switch at different times, so
the switch reserves on-chip SRAM to store the intermediate
results. This memory is organized as an array whose entries are called
\emph{aggregators}. Each aggregator has a \emph{payload} field, equal
in size to a packet payload, that stores the intermediate result.
To sum packets with the same PSN, the switch must map them to the same
aggregator. INC systems, therefore, need a scheme for allocating and
deallocating switch memory among groups. Existing approaches fall into
the following categories.

\parab{Type-I: Allocation in a Group's Lifetime.} As shown in \cref{fig:motivation-state-allocation}(a), a type-I class of solutions partitions the switch memory into disjoint regions, each denoted by the region {\tt base} and {\tt size}. The system allocates a region to a group for its entire lifetime and revokes the region for recycling when the group is closed. SwitchML~\cite{switchml} and NetReduce~\cite{netreduce} are examples of such schemes. Within a region, packets are usually mapped to an aggregator using a modulo operation,
\begin{equation}\label{eq:type-i-addressing}
    aggregator.index = base + PSN \% size.
\end{equation}

\parab{Type-II: Allocation for each Invocation.} A type-II class of solutions proposes that when a group invokes a collective, the system allocates a switch memory region to that invocation and revokes the region at the end of the invocation. FreeINA\cite{li2024host} has the endpoint detect the available switch memory, where the freshness of resource availability depends on the detection interval. AIRP\cite{airp} has the central controller frequently update the per-job allocation, and the allocation period spans multiple invocations, which is not resource efficient.
SHARP and EPIC propose having the concurrently invoking groups contend for the switch memory. If a region is allocated to an invocation, the packets are also addressed to an aggregator using a modulo operation.

\parab{Type-III: Allocation in each Packet's Round Trip.} As shown in \cref{fig:motivation-state-allocation}(b), a type-III class of solutions proposes that all groups share the entire switch memory. Packets are addressed to an aggregator in a decentralized manner, 
\begin{equation}\label{eq:type-iii-addressing}
    aggregator.index = Hash(GroupId, PSN).
\end{equation}
The data packets make the allocation, and the result packets on the return trip make the deallocation. ATP, A2TP, PA-ATP, and DSA are examples of such a scheme.

% \wwu{Embedding ref in the text}
% \Cref{fig:motivation-state-allocation,fig:motivation-hash-conflicts}
% illustrate idle reservations and address collisions in a shared pool.

\subsection{Analysis of Resource Requirement}
% We analyze the minimum switch memory requirement for a group and a switch, and derive the design rationale for INC resource management systems.

\label{sec:memory-requirement}
In the steady fluid model, the \emph{aggregator holding time}
$H$ is the longest round-trip time between the switch and a rank served
by its aggregation tree. For normal rounds, $H\le R$, where $R$ is the
RTT between communicating endpoints.

% \begin{table}[t]
% \centering
% \small
% \caption{Notation for the steady fluid memory budget. Rates are in
% bytes/s; memory is in bytes.}
% \label{tab:memory-symbols}
% \begin{tabularx}{\columnwidth}{@{}lX@{}}
% \toprule
% Symbol & Meaning \\
% \midrule
% $i$ & A group traversing the switch \\
% $T_i$ & Group $i$'s logical payload throughput \\
% $H_i$ & Aggregator holding time for group $i$ (seconds) \\
% $R$ & RTT bound used for memory provisioning (seconds) \\
% $C$ & Sum of all physical port rates in one direction;
%        ingress and egress each have capacity $C$ \\
% $P$ & Payload bytes per packet and per aggregator \\
% $M$ & Total payload storage held by the groups \\
% \bottomrule
% \end{tabularx}
% \end{table}

\begin{table}[t]
\centering
\small
\caption{Notations and Symbols.}
\label{tab:memory-symbols}
\begin{tabularx}{\columnwidth}{@{}cX@{}}
\toprule
\textbf{Symbol} & \textbf{Meaning} \\
\midrule
$i$ & A group traversing the switch \\
$T_i$ & A member's throughput of Group $i$ \\
$H_i$ & Aggregator holding time for Group $i$ \\
$T_i^{\text{(in)}},T_i^{\text{(out)}}$ & Total inbound/outbound switch traffic from Group $i$\\
$R$ & RTT upper bound \\
$C$ & Switch capacity; total inbound or outbound bandwidth\\
\bottomrule
\end{tabularx}
\end{table}

\begin{theorem}[Per-group Requirement.]
\label{thm:group-memory}
For an INC group streaming packets at a steady throughput $T$ with RTT bound $R$,
$RT$ is a sufficient switch-memory budget.
\end{theorem}
\begin{proof}
    
In the ideal case where all group members progress with synchronized
PSNs, the payloads for distinct in-flight PSNs require $HT$ bytes
of storage. Since $H\le R$, this requirement is bounded by one
bandwidth-delay product (BDP), $RT$.

There are non-ideal cases, but increasing memory is not mandatory. If group members progress differently (requiring more memory for a larger PSN span), there are approaches 
to slow down the fast member to synchronize them~\cite{epic, paatp}. If there are lossy members (requiring more memory to buffer results for retransmission\cite{switchml, netreduce}), there are approaches to handle such loss off the INC datapath~\cite{dsa}.   

% In practice, group members' PSNs may progress differently. Some solutions buffer the computation result in the switch, where the maximum PSN span of all members is twice the BDP \wwu{cite SwitchML, NetReduce}. But it is also possible to keep only a one-BDP buffer: EPIC (mode-III) forces the fast endpoint to slow down to wait for the slow one; DSA uses other transmissions off the INC datapath to handle the desynchronization.

Overall, a group requires $RT$ memory to avoid bottlenecking its throughput.

\end{proof}
\begin{theorem}[Per-switch Requirement]
\label{thm:switch-memory} A switch running concurrent INC groups, each group indexed by $i$ and with throughput $T_i$ and aggregator holding time $H_i\le R_i$, can satisfy its INC groups with $CR$, where $C$ is the switch capacity and $R$ is the RTT upper bound.
\end{theorem}
\begin{proof}
The switch requires memory $M=\sum_i T_iH_i$ for all groups. Each group incurs at most $T_i^{\text{(in)}}$ inbound and $T_i^{\text{(out)}}$ outbound traffic to the switch. All groups' inbound/outbound traffic does not exceed switch capacity; thus,  $\sum_iT_i^{\text{(in)}}\le C$ and $\sum_iT_i^{\text{(out)}}\le C.$ Therefore, we have     
\begin{equation}
    M=\sum_i T_iH_i\le R\sum_i T_i\le R\cdot\max\left(\sum_i T_i^{\text{(in)}}, \sum_i T_i^{\text{(out)}}\right) \le CR.
    \label{eq:optimal-memory}
\end{equation}

\end{proof}

% To sustain group $i$'s throughput $T_i$, at least $T_i$ bytes/s of data
% must enter the switch, and at least $T_i$ bytes/s of data or aggregation
% results must leave it. Each direction has capacity $C$, so
% $\sum_i T_i\le C$. Combining this with
% $H_i\le R$ and the per-group
% requirement gives \cref{eq:optimal-memory}.

% \wwu{something else, discuss later today.}

Considering very extreme cases where mPackets (defined in \cref{ssec:abstraction}) burst at all ports, the switch needs $2CR$ to safely compute all traffic; see proof in \Cref{app:capacity-packets} . 

% \wwu{refine this later}
% The above results apply to steady fluid data traffic and count only
% payload storage in aggregators. Metadata and additional result copies
% are excluded; Barrier requires a separate budget.
% \Cref{app:capacity-packets} gives a packet-level bound that accounts for bursts.

\parab{Design Rationale of Resource Management.} With the analysis above, the system should be designed with three considerations. (1) Considering the chip area, estimate a reasonable RTT upper bound, and build the switch with memory of size $CR$. 
%\wwu{or add a slack factor $\alpha$}

(2) Devise a runtime resource management mechanism to allocate each group a quota of $R_iT_i$, which should be lightweight without incurring performance-influencing overhead.

(3) Devise failure handling mechanisms for transient abnormal cases to ensure transmission correctness and performance isolation with other groups. For example, there would be stragglers ($H_i>R$) or packet loss, violating the minimum per-group memory requirement in \cref{thm:group-memory}.

% where $H_i>R$, e.g., stragglers cause a long desynchronized makespan, ensuring the collective terminates with correct results and avoids influencing other groups.

\subsection{Insufficiencies of Existing Schemes}
\label{ssec:insufficiencies}

Beyond leaving the per-switch resource management unexplored, existing schemes also fail to exploit network-wide (multi-switch) resources. They exhibit the following insufficiencies.

% Existing solutions seldom analyze the minimum switch memory requirements to satisfy all groups without affecting throughput; and few of them provide the resource management scheme at such an extreme setting. Combining the network-wide (multiple switches) and per-switch memory management, existing solutions show three symptoms in resource underutilization; we analyze solutions in these three aspects.

\parab{(1) Unable to leverage multipath INC resources in the switch fabric.}
INC requires packets with the same PSN to meet at the same switch to enable the aggregation. Most solutions simply construct a single tree in the switch fabric; a single tree cannot leverage the INC resources on other paths; multiple groups' trees could also lead to load imbalance in the switch fabric if trees are not placed evenly in the fabric. 
% \wwu{mention tree in early text.}
GOAT\cite{fang_accelerating_2024} proposes to partition data to multiple INC trees; but the partition is based on static network bandwidth, which is hard to adapt to runtime dynamic network conditions.

% \wwu{Check Gongming Zhao's work, then fill this.}
% There are solutions proposing to divide a collective invocation's data into slices and assign one tree for each slice. This approach still lacks exploration: if data is statically divided into slices, a slice with a busy tree would slow down the overall collective; if data is dynamically divided into slices according to the network condition, all endpoints of the system need to agree on the packet PSN splitting among slices so that packets with the same PSN can meet in the same slice, which is non-trivial and lacks mechanism design in the existing schemes.

\parab{(2) Unable to saturate switch memory with dynamic traffic workload.}
A switch with concurrent INC groups needs to allocate its memory to groups. For the type-I scheme, AI training jobs periodically compute and transmit, leaving the allocated memory idle. 
For the type-II scheme, existing solutions let the host detect available resources or the controller allocate resources; however, none can be performed as fine-grained as invocations due to the overhead.
For the type-III scheme, decentralized random addressing
(\cref{eq:type-iii-addressing}) has two negative effects on resource
utilization: (1) some aggregators remain idle because they are not
selected, and (2) address collisions between different
{\tt <GroupId, PSN>} pairs cause collectives to fall back to PS
processing, overloading the PS's link and slowing down the whole group (\cref{fig:motivation-hash-conflicts}).

% \wwu{cite} propose having the switch or controller allocate the switch memory to a group at the beginning of an invocation; however, the switch cannot run complex policies to make the allocation resource-efficient, and the controller can run complex policies but incurs a non-negligible overhead when enforcing the policy on the switch data plane.

\parab{(3) Unable to exploit allocated memory in case of stragglers.} 
% A straggler prolongs the interval from receiving early contributions to completing the round and coordinating reuse of its aggregator. 
Since endpoints may progress differently and deliver packets to the switch at different timings, the timespan of the aggregator reservation would be prolonged by the slow endpoints, called \emph{stragglers}; the aggregator stays idle during the prolonged timespan, which also prevents other PSNs from reusing the aggregator. DSA\cite{dsa} proposes a priority-based method: collisions reduce the priority in the aggregator, and a high-priority PSN can preempt the aggregator and evict the low-priority one; this method reduces the aggregation chances (due to swapping) and increases the fallback traffic volume. PA-ATP\cite{paatp} has the PS notify senders about their progress and forces the faster ones to slow down by reducing the congestion window; this method is reactive, allowing the faster member to send first, and then detecting the progress difference and slowing it down.

\subsection{Challenge and Intuition}

% \subsection{Coordinating INC Resources}
\label{ssec:intuition}

\parab{Challenge.} Essentially, the symptoms stem from the management schemes' inability to simultaneously achieve fast computation, resource efficiency, and rapid enforcement, which is also the challenge in system design. An ideal management scheme with these three abilities can coordinate (i) all members of a group to dynamically and consistently split traffic among multiple paths, (ii) all active groups of a switch to share and saturate the switch memory, and (iii) all senders in a group to transmit at the same progress.

% It is challenging to achieve the three abilities simultaneously. In the type-I scheme, the coarse-grained resource policy can hardly be efficient due to the dynamic nature of traffic. The type-II scheme requires a coordinator to record active invocations and memory allocation layout; if the coordinator is in the control plane, it can hardly achieve rapid enforcement to interact with the data plane; if it is in the data plane (on the switch), the switch programmability limitations discourage fast computation due to the complexity. Type-III scheme can compute and enforce allocation quickly. Its policy adapts to dynamic traffic, but its resource efficiency is not satisfactory. 

% An ideal scheme should coordinate multipath routing, switch memory allocation, and endpoint progress with fast and resource-efficient policy computation and low-overhead policy enforcement. Decentralized coordination (used in type-III schemes) usually cannot 

% The three pain points reflect decisions made at different scopes and
% timescales. An ideal coordinator with a global view could align routes,
% aggregation state, and group progress at the granularity of rounds.
% \emph{Route coordination} gives each round a common aggregation tree
% while spreading successive rounds across available paths (P1).
% \emph{Switch-memory coordination} assigns state from the shared pools
% along those paths to the rounds using them (P2). \emph{Progress
% coordination} gives the participants common per-round transmission
% permissions (P3). Together, these decisions match aggregation state to
% traffic across the network.

\parab{Our Intuition: In-band Coordination.} Our intuition is to improve the type-III scheme's resource efficiency without hurting its policy computation and enforcement speed. Instead of using decentralized resource allocation, we apply a centralized coordinator; to avoid incurring the interaction overhead between the coordinator and the data plane, we place the coordinator in band with traffic transmission.

We observe that the root endpoint is the waypoint that views all group members' traffic, so it can decide traffic splitting on multiple paths and the progress of leaves (senders). A switch observes all groups' traffic traversing it, so it can decide the switch memory allocation and addressing. We place the coordinator at the two locations.
All the decisions can be piggybacked by existing traffic and synchronized with other nodes. Such \emph{in-band coordination} achieves low-overhead and rapid enforcement. In \cref{ssec:collective-invocation} and \cref{sec:coord-memory}, we describe the detailed algorithms, which achieve fast computation and resource efficiency.

% Global resource planning must collect traffic and state information,
% compute memory allocations and routes, and install the resulting
% configuration. Planning at job or controller-epoch granularity amortizes
% this cost, but the resulting decisions cannot follow short-lived changes
% within collective invocations.
% Repeating the work for individual rounds would place observation,
% optimization, and configuration on the traffic's critical path. The
% challenge is to coordinate at this finer granularity without per-round
% controller intervention.

% \parab{Our Approach: In-band Coordination.}
% \sysname coordinates routes, aggregation state, and group progress
% through a credit-driven in-band exchange. The root issues a common
% \emph{credit}, which authorizes participants to send their contributions;
% the accompanying information identifies the round's tree and aggregation
% locations. Each aggregation node assigns state from its shared pool,
% and group completion feeds back into subsequent credit issuance. The
% exchange carries consistent decisions along the round's path without a
% separate controller negotiation. \Cref{sec:design} presents the
% abstraction, and \cref{sec:coord} explains the three coordination
% mechanisms.

%% file: plots/row-motivation.tex
% The early addressing comparison and its physical collision measurement.
\begin{figure*}[t]
\centering
\begin{minipage}[b]{0.64\textwidth}
\centering
\input{plots/motivation_state_allocation.tex}\par
\caption{Static partitioning and shared hashing.}
\label{fig:motivation-state-allocation}
\end{minipage}\hfill
\begin{minipage}[b]{0.32\textwidth}
\centering
\input{plots/motivation_hash_conflicts.tex}\par
\caption{[Testbed] ATP collision rate.}
\label{fig:motivation-hash-conflicts}
\end{minipage}
\end{figure*}

%% file: plots/motivation_state_allocation.tex
\begin{tikzpicture}[
    x=1cm,y=1cm,font=\fontsize{7.5}{8.5}\selectfont,
    alabel/.style={inner sep=0.7pt,text=spInk},
    acollective/.style={draw=spInk!60,dashed,line width=0.45pt},
    arule/.style={draw=spInk,fill=spPanel,rounded corners=1pt,
      minimum height=0.30cm,inner sep=1.5pt},
    ablue/.style={draw=spPurple,line width=0.6pt,-{Latex[length=1.1mm,width=0.8mm]}},
    aorange/.style={draw=spGreen!85!black,line width=0.6pt,-{Latex[length=1.1mm,width=0.8mm]}},
    aarrow/.style={draw=spInk!65,line width=0.5pt,-{Latex[length=1.1mm,width=0.8mm]}}]
\newcommand{\CollectivePacketInputs}{%
 \draw[acollective] (0.20,2.07) rectangle (2.29,2.76);
 \draw[acollective] (2.58,2.07) rectangle (4.67,2.76);
 \node[alabel,font=\fontsize{7.5}{8.5}\selectfont\bfseries] at (1.245,2.59) {Group A};
 \node[alabel,font=\fontsize{7.5}{8.5}\selectfont\bfseries] at (3.625,2.59) {Group B};
 \foreach \x/\n in {0.60/0,1.245/1,1.89/2} {
\node[draw=spPurple,fill=spPurple!12,minimum width=0.51cm,
    minimum height=0.25cm,inner sep=0.5pt] at (\x,2.29) {$A_{\n}$};
 }
 \foreach \x/\n in {2.98/0,3.625/1,4.27/2} {
\node[draw=spGreen!85!black,fill=spGreen!12,minimum width=0.51cm,
    minimum height=0.25cm,inner sep=0.5pt] at (\x,2.29) {$B_{\n}$};
 }
}
\newcommand{\CompactAllocationArray}{%
 \foreach \i in {0,...,16} {\draw[spInk!65,line width=0.35pt] (0.35+0.255*\i,0.65) -- +(0,0.25);}
 \draw[spInk!65,line width=0.35pt] (0.35,0.65) rectangle (4.43,0.90);
 \node[alabel,font=\fontsize{7}{8}\selectfont] at (2.39,0.15) {Aggregation pool};
}
\begin{scope}
 \node[alabel,font=\footnotesize\bfseries] at (2.44,-0.32) {(a) Static partition};
 \CollectivePacketInputs
 \node[arule,minimum width=2.05cm] (sa) at (1.245,1.63) {$\mathrm{base}+\mathrm{PSN} \bmod 4$};
 \node[arule,minimum width=2.05cm] (sb) at (3.625,1.63) {$\mathrm{base}+\mathrm{PSN}\bmod 4$};
 \draw[aarrow] (1.245,2.07) -- (sa.north);
 \draw[aarrow] (3.625,2.07) -- (sb.north);
 \draw[spInk!70,rounded corners=1.5pt,line width=0.45pt] (0.16,0.0) rectangle (4.70,1.08);
 \fill[spPurple!20] (0.35,0.65) rectangle +(1.02,0.25);
 \fill[spGreen!24] (1.37,0.65) rectangle +(1.02,0.25);
 \fill[spGray!22] (2.39,0.65) rectangle +(2.04,0.25);
 \CompactAllocationArray
 \foreach \i in {4,8,12} {\draw[spInk,line width=0.75pt] (0.35+0.255*\i,0.65) -- +(0,0.25);}
 \draw[ablue] (sa.south) -- (0.7325,0.93);
 \draw[aorange] (sb.south) -- (1.7525,0.93);
 \node[alabel] at (0.86,0.43) {A};
 \node[alabel] at (1.88,0.43) {B};
 \node[alabel,text=spGray] at (3.41,0.43) {Reserved, idle};
\end{scope}
\begin{scope}[xshift=5.20cm]
 \node[alabel,font=\footnotesize\bfseries] at (2.44,-0.32) {(b) Shared hash};
 \CollectivePacketInputs
 \node[arule,minimum width=4.40cm] (hash) at (2.435,1.63) {Hash(GroupId, PSN)};
 \draw[aarrow] (1.245,2.07) -- (1.245,1.80);
 \draw[aarrow] (3.625,2.07) -- (3.625,1.80);
 \draw[spInk!70,rounded corners=1.5pt,line width=0.45pt] (0.16,0.0) rectangle (4.70,1.08);
 \fill[spRed!18] (0.86,0.65) rectangle +(0.255,0.25);
 \foreach \i in {8,13} {\fill[spPurple!20] (0.35+0.255*\i,0.65) rectangle +(0.255,0.25);}
 \foreach \i in {5,11} {\fill[spGreen!24] (0.35+0.255*\i,0.65) rectangle +(0.255,0.25);}
 \CompactAllocationArray
 \draw[ablue] (1.245,1.46) -- (0.9475,0.93);
 \draw[aorange] (3.625,1.46) -- (1.0275,0.93);
 \draw[spRed,line width=0.8pt] (0.888,0.68) -- (1.087,0.87);
 \draw[spRed,line width=0.8pt] (0.888,0.87) -- (1.087,0.68);
 \node[alabel,text=spRed] at (1.01,0.42) {Collision};
 \node[alabel] at (3.35,0.42) {Unused rows};
\end{scope}
\end{tikzpicture}

%% file: plots/motivation_hash_conflicts.tex
\begin{tikzpicture}
\begin{axis}[
  arbor axis,
  scale only axis,width=120pt,height=70pt,
  xmode=log,log basis x=2,xmin=8,xmax=1024,ymin=0,ymax=70,
  xtick={8,32,128,1024},
  xticklabels={8,32,128,1k},
  ytick={0,20,40,60},
  xlabel={Aggregators $A$},
  ylabel={Collisions (\%)},
  xlabel style={yshift=4pt}
]
\addplot[m2line,mark size=1.2pt]
  table[col sep=comma,x=physicalAggregators,y=atpHashCollisionPct]
    {plots/data/pgf/motivation-atp-hash-collisions.csv};
\end{axis}
\end{tikzpicture}

%% file: section/3-design.tex
\section{Design Overview}
\label{chap:design}
\label{sec:design}

% \wwu{need leading-in}
We define an abstraction that can derive six collective primitives and is also friendly for applying in-band resource management (\cref{ssec:abstraction}), followed by the workflow of collective invocation (\cref{ssec:arch}).
% \Cref{sec:coord} develops the mechanisms for in-band resource coordination.

\subsection{Abstraction}
\label{ssec:abstraction}

\parab{System Organization and Interfaces.}
\sys installs functions on hosts and switches. The host runs a \textit{CCL} that interfaces with applications through collectives. The switch runs two modules: a \emph{FwdEngine} that replicates and routes packets and an \emph{IncEngine} that aggregates packets.

In an IncEngine, the switch memory is organized as an aggregator array. The aggregator array is shared among all active groups, also called an aggregator pool. The array size is inferred by \cref{thm:switch-memory} and fixed at runtime.
The IncEngine maintains a pointer for runtime aggregator allocation. The pointer increments circularly in the array when allocating aggregators.

% Applications invoke collectives through a collective communication library (CCL). 

% It partitions collective data and submits transmissions with the required buffers and reduction operation.

% Each node provides two logical
% functions: \emph{forwarding} routes and replicates packets, while an
% \emph{IncEngine} holds aggregation state and combines the replies of a
% round. These functions may share a device or run on separate devices
% (\cref{sec:impl}). 

% \parab{Service and roles.}

\parab{TreeConnection and TreeChannels.} In the runtime, when a communication group is initialized, \sysname establishes a \emph{TreeConnection} to run the collectives within the group; a TreeConnection  consists of \textit{endpoints} and \emph{TreeChannel}s. Each endpoint is associated with one group member, maintaining runtime transmission states. 

A TreeChannel connects all endpoints with a concrete tree in the switch fabric, where the intermediate nodes (i.e., non-endpoint nodes) are INC-enabled switches. A TreeConnection is allowed to set up multiple TreeChannels, distinguished by their channel ID. TreeChannels (within one connection or across connections) can overlap on switches and links in the fabric.

A collective invocation is executed as one or several \textit{transmissions}. When running one transmission, \sys assigns one endpoint as the \textit{root} and other endpoints as \textit{leaves}.

% BEGIN LAYOUT-20260918-001
% 原稿保留：\input{plots/fig-arch.tex}（移到 3.2.2 Transmission 段之前，使 Fig.3 与首次引用同页）
% END LAYOUT-20260918-001

\parab{Rounds of mPacket/rPackets in a Transmission.} One transmission is performed as \emph{rounds} of interaction between the root and leaves. In one round, the root chooses a TreeChannel and sends a \emph{multicast packet (mPacket)} towards all leaves along the channel, where switches on the channel replicate and multicast the packet towards the leaves; each leaf endpoint replies with a \emph{reducecast (rPacket)} towards the root along the same channel, where switches on the channel aggregate rPackets and send the aggregated packet towards the root.

A TreeConnection maintains a group \emph{PSN}, which is stored and synchronized on each endpoint. The distinct rounds in transmissions are also numbered with this PSN. The root advances the PSN by sending mPackets, and a leaf advances it by receiving mPackets; thus, the PSN is kept synchronized among endpoints during transmission.

\sys also allows CCL to run several rounds concurrently, e.g., by a windowing protocol. The root pipelines the sending and receiving in the concurrent rounds. Across rounds, the root can choose different TreeChannels to balance the traffic in the network.

We note that the interaction between mPacket and rPacket is similar to the receiver-driven transport, such as ExpressPass and Homa~\cite{expresspass, homa}. In a receiver-driven transport, the receiver sends a credit to the sender, permitting the sender to release a data packet to the network. 
In \sysname, the root sends an mPacket to all leaves, permitting each leaf to release an rPacket to the network.

\parab{Deriving 6 Collectives.} \sys supports six collective primitives that can be expressed by the mPacket/rPacket transmission. (1) Broadcast naturally fits one transmission, with the sender as the root and the receivers as the leaves. The mPackets piggyback the data, and rPackets act as acknowledgments. (2) AllGather runs as multiple concurrent Broadcasts: consecutive and non-overlapping PSN ranges are assigned to each Broadcast, and each member acts as the root once.

(3) Reduce fits one transmission like a receiver-driven transport, with the receiver as the root. The receiver sends mPackets like credits, each permitting the sender to release an rPacket towards the receiver; rPackets piggyback data, and switches aggregate data (rPacket payload) along the TreeChannel. (4) ReduceScatter runs as several concurrent Reduces in a similar way to AllGather. (5) Barrier runs as a one-round transmission without any payload.

(6) AllReduce involves complexity. When performing AllReduce on a vector, the vector is divided into payload-size ``chunks'' for packetization. Performing AllReduce on one chunk from each member needs two rounds: a ``collect-round'' where the root's mPacket is without payload and the leaves' rPackets contain payload data, and a ``distribute-round'' where the root's mPacket has the payload of the result and the leaves' rPackets are without payload. 

When performing AllReduce on multiple chunks, e.g., $n$ ones (distinguished by their offsets in the vector), \sysname pipelines the chunks. When performing AllReduce on two chunks $a$ and $b$ concurrently ($a<b$), \sysname can merge $a$'s distribute-round with $b$'s collect-round: i.e., the mPacket carries $a$'s result to leaves, and its rPackets carry $b$'s data from leaves. A whole multi-chunk AllReduce process runs in three phases: (i) rounds where mPackets carry no payload (like credits) and rPackets carry leaves' data in the payload; (ii) rounds where both mPackets carry results in the payload and rPackets carry data in the payload (but the mPacket/result and rPackets/data are for different chunks); and (iii) rounds where mPackets carry results in the payload and rPackets carry no payload (like acknowledgments). 

Thus, \sys's PSN is decoupled from the chunk offset in the vector. Its packet header contains two fields that describe the chunk offsets of mPacket and rPackets in the current round. At runtime, the root decides and disseminates the PSN-offsets association, and all leaves comply with the association.

\sys also applies an optimization to make AllReduce traffic symmetric across all members. With $S$ members, large data is partitioned evenly into $S$ pieces. \sys runs $S$ concurrent transmissions, where transmissions are assigned consecutive but non-overlapping PSN ranges. Each member acts as the root in one transmission. As all members play the role of root with the same amount of data, the overall traffic is symmetric.

\subsection{Workflows}
\label{ssec:arch}

\subsubsection{System and Group Initialization}
\label{ssec:group-init}

% launch 
In system initialization, the system launches host CCLs and switch FwdEngines and IncEngines. These host and switch modules connect to a cluster INC controller\cite{epic}. The controller also discovers the cluster topology (via other methods such as LLDP\cite{tarnaras2015sdn}). 

% group creation
When host CCLs create a communication group, they create the TreeConnection local endpoint states and notify the controller. The controller leverages the topology information and the endpoint location to compute multiple TreeChannels. The controller
installs forwarding and multicast entries in the switch FwdEngines. The controller notifies CCLs about the Group ID, the channel IDs, and the message that the switch fabric is ready. The CCL is ready to accept collective invocations from applications. 

We note that the IncEngine does not need to configure per-group states. At runtime, it contains soft states, where the system still operates even if soft states are missing.

% group teardown

When host CCLs close a group, they notify the controller. The controller clears the forwarding and routing entries in FwdEngine. It does not need to reset the IncEngine. The CCL then clears its local connection states.

\subsubsection{Collective Invocation}
\label{ssec:collective-invocation}

% BEGIN LAYOUT-20260918-001
\input{plots/fig-arch.tex}
% END LAYOUT-20260918-001
\parab{Transmission.} A collective invocation runs as one or several transmissions. And in a transmission, endpoints repeat rounds of mPacket-rPackets exchange. \cref{fig:arch} shows the workflow.

% \begin{enumerate}[leftmargin=*,topsep=2pt,itemsep=2pt,label=\textbf{\arabic*.}]
  % \item 
\parab{(1)} The root takes the next unissued PSN and selects a TreeChannel {\tt ChanId} chosen by the congestion control algorithm (CCA). It sends an
    mPacket carrying {\tt ConnId}, {\tt ChanId}, and {\tt PSN}.
% \begin{itemize}[leftmargin=*,topsep=0pt,itemsep=0pt]
    % \item 
    
    $\bullet$ In Reduce, the mPacket carries no payload but requires a data chunk in the vector; its header carries the offset {\tt r\_offset}.
    % \item 
    
    $\bullet$ In Broadcast, the mPacket carries a data chunk; its header records the data chunk's offset {\tt m\_offset} in the vector.
    % \item 
    
    $\bullet$ In AllReduce, if the root has new results to distribute (phase-ii and phase-iii), the mPacket carries the result chunk; its header carries the chunk offset {\tt m\_offset}; if the root has data to collect (phase-i and phase-ii), the mPacket carries the data chunk offset {\tt r\_offset}. 
% \end{itemize}
  % \item 
  
\parab{(2)} The mPacket arrives at the switch on the channel; its IncEngine assigns the
    current aggregator maintained by the pointer {\tt AgtrIdx}; the IncEngine appends the aggregator index to the mPacket; the IncEngine increments the pointer (circularly) and clears the new aggregator. FwdEngine replicates the mPacket and sends it toward the leaves.
% \begin{itemize}[leftmargin=*,topsep=0pt,itemsep=0pt]
    % \item 
    
    $\bullet$ An mPacket and its replica traverse a series of switches along the TreeChannel. Each hop runs the same aggregator assignment, pointer update, and replication. The assigned aggregators are appended to the header as a stack {\tt Agtrs[*]}.
% \end{itemize}
  % \item 
  
\parab{(3)} Each leaf receives the mPacket and returns one rPacket with the same {\tt ConnId}, {\tt ChanId}, {\tt PSN}, and {\tt Agtrs[*]}.
% \begin{itemize}[leftmargin=*,topsep=0pt,itemsep=0pt]
    % \item 
    
    $\bullet$ In Reduce, the rPacket carries the data chunk required by the {\tt r\_offset}.
    % \item 
    
    $\bullet$ In Broadcast, the rPacket carries no payload, but the leaf stores the mPacket's payload in the receive buffer with the chunk's offset {\tt m\_offset}.
    % \item 
    
    $\bullet$ In AllReduce, if mPacket's {\tt m\_offset} is valid, it stores the payload in the receive buffer with offset {\tt m\_offset}; if mPacket's {\tt r\_offset} is valid, the rPacket carries the data chunk whose offset is {\tt r\_offset}.
% \end{itemize}
  % \item 
  
\parab{(4)} The rPacket arrives at the switch on the TreeChannel {\tt ChanId}. The switch IncEngine pops {\tt Agtrs[*]} and gets the aggregator index. The switch addresses the rPacket to the aggregator and increments the aggregator's contribution counter; if the rPacket payload carries a data chunk, the switch accumulates the packet payload to the aggregator payload (vector summation); if the counter reaches the fan-in degree, the switch writes the aggregator payload back to the packet and sends the rPacket towards the root according to the FwdEngine; otherwise, the packet is dropped.
% \begin{itemize}[leftmargin=*,topsep=0pt,itemsep=0pt]
    % \item 
    
    $\bullet$ The rPacket traverses the reverse path of its mPacket; each switch hop processes with the same logic as above. The {\tt Agtrs[*]} in the header is popped hop by hop.
% \end{itemize}
  % \item 
  
\parab{(5)} The root receives the eventually aggregated rPacket and completes the round. If the rPacket has a valid {\tt r\_offset}, the root accumulates its own data chunk with the same offset to the packet payload and writes the result to its receive buffer with the offset; if the rPacket inherits a valid {\tt m\_offset}, the root records that the {\tt m\_offset} chunk is acknowledged. 
% \begin{itemize}[leftmargin=*,topsep=0pt,itemsep=0pt]
    % \item 
    
    $\bullet$ In Reduce, the root continues with new rounds until all receive buffer chunks are filled.
    % \item
    
    $\bullet$ In Broadcast, the root continues with new rounds until all send buffer chunks are acknowledged by rPackets.
    % \item
    
    $\bullet$ In AllReduce, the received aggregated chunk is recorded as ``ready to distribute''; the root continues with new rounds until all receive buffer chunks are acknowledged.
% \end{itemize}
% \end{enumerate}

\parab{Loss Recovery.} Packets may be dropped in the network, causing the root to be unable to receive the rPacket of an mPacket. \sys sets a timeout threshold for each mPacket-rPacket round. If the root does not receive the rPacket before the timeout, it retransmits the mPacket for loss recovery.

The retransmitted mPacket is marked with the {\tt resend} flag in the header. The switch bypasses its IncEngine processing but still follows the FwdEngine's entry to send it to the leaves. A leaf processes the retransmitted mPacket in the same way as a normal transmission and replies with an rPacket inheriting the {\tt resend} flag. The switch still bypasses its IncEngine processing but has the FwdEngine forward the packet to the root. If the rPacket requires payload aggregation (in AllReduce and Reduce), the root performs aggregation to get the final aggregated rPacket; then the root processes the final rPacket in the same way as the normal transmission.

\parab{Congestion Control} is described in \cref{sec:coord-multipath}.

% \parab{Recovery.}
% On a round timeout or collision notification, the root reissues credit
% for the same round in an mPacket marked for retransmission. Leaves echo
% the flag in their rPackets, which bypass in-network allocation and
% aggregation. The root deduplicates these replies and performs any
% required reduction locally. Once recovery starts, the round completes
% only from the recovered replies; late in-network aggregates are
% discarded (\cref{sec:coord-memory}).

\subsubsection{System Failure Tolerance}

Non-transient system component failures, such as CCL/IncEngine/FwdEngine crashes, are not handled within the transmission process. Instead, the cluster management system should monitor the liveness of the system components; if a failure is detected, the operator should intervene to reboot the system. For training and inference jobs, the framework could be equipped with checkpointing for failure recovery.

For collective communication, one can apply services like MCCS\cite{wu2024mccs} to provide an alternative to \sysname.
To build a \sysname failover system, it requires sandboxing ranks and runtime group member changes, and methods like TrainMover can be applied \cite{lao2026trainmover}.

% \wwu{system robustness.}

% The fault model covers packet loss, delay, and duplication. The transport
% does not proactively detect host crashes or replace group members. If a
% rank remains unavailable, the CCL reports an error when its separate
% collective timeout expires.

% \parab{Others.} Congestion control is discussed in \ref{sec:coord-multipath}.

% \parab{Data transfer.}
% For each transmission, the endpoint repeats the exchange in \cref{fig:arch}:

%% file: plots/fig-arch.tex
\begin{figure}[t]
\centering
\begin{tikzpicture}[x=1cm,y=1cm,font=\fontsize{7}{8}\selectfont,
  narlabel/.style={inner sep=1pt,text=spInk},
  narnode/.style={minimum width=2.65cm,minimum height=0.42cm,inner sep=0pt},
  narhost/.style={draw=spInk,fill=spBlue!7,rounded corners=1.5pt,
    minimum width=1.25cm,minimum height=0.34cm,inner sep=0pt,
    font=\fontsize{6.8}{7.8}\selectfont},
  narm/.style={draw=spBlue,line width=0.8pt,-{Latex[length=1.3mm,width=0.9mm]}},
  narr/.style={draw=spOrange!85!black,line width=0.8pt,-{Latex[length=1.3mm,width=0.9mm]}},
  naralt/.style={draw=spGray!75,line width=0.65pt,dashed},
  narapi/.style={draw=spInk,line width=0.6pt,-{Latex[length=1.3mm,width=0.9mm]}},
  narnumber/.style={circle,draw,fill=white,line width=0.45pt,
    minimum size=8.5pt,inner sep=0pt,font=\fontsize{6.5}{6.5}\selectfont},
  narnote/.style={narlabel,anchor=west,align=left,
    font=\fontsize{6.5}{7.5}\selectfont}]
\newcommand{\NarrowIncNode}[3]{%
\node[narnode] (#1) at (#2,#3) {};
\path[fill=spBlue!5] (#1.south west) rectangle (#1.north);
\path[fill=spOrange!8] (#1.south) rectangle (#1.north east);
\draw[spInk,line width=0.5pt] (#1.south west) rectangle (#1.north east);
\draw[spInk!65,line width=0.4pt] (#1.south) -- (#1.north);
\node[narlabel] at ($(#1.center)+(-0.6625,0)$) {FwdEngine};
\node[narlabel] at ($(#1.center)+(0.6625,0)$) {IncEngine};
}
\draw[narm] (0.55,5.16) -- (1.04,5.16);
\node[narlabel,anchor=west] at (1.17,5.16) {mPacket};
\draw[narr] (2.95,5.16) -- (3.44,5.16);
\node[narlabel,anchor=west] at (3.57,5.16) {rPacket};
\draw[naralt] (5.28,5.16) -- (5.77,5.16);
\node[narlabel,anchor=west] at (5.90,5.16) {TreeChannel B};

\NarrowIncNode{nodeone}{2.04}{4.65}
\begin{scope}[opacity=0.68]
\NarrowIncNode{nodetwo}{6.05}{4.65}
\end{scope}
\NarrowIncNode{nodethree}{2.04}{3.00}
\NarrowIncNode{nodefour}{6.05}{3.00}
\begin{scope}[on background layer]
 \draw[naralt] (nodetwo.south west) -- (nodethree.north east);
 \draw[naralt] (nodetwo.south) -- (nodefour.north);
 \draw[narm,preaction={draw=white,line width=2.2pt}]
   ($(nodethree.north)+(-0.11,0)$) -- ($(nodeone.south)+(-0.11,0)$);
 \draw[narr,preaction={draw=white,line width=2.2pt}]
   ($(nodeone.south)+(0.11,0)$) -- ($(nodethree.north)+(0.11,0)$);
 \draw[narm,preaction={draw=white,line width=2.2pt}]
   ($(nodeone.south east)+(-0.10,0)$) -- ($(nodefour.north west)+(-0.10,0)$);
 \draw[narr,preaction={draw=white,line width=2.2pt}]
   ($(nodefour.north west)+(0.10,0)$) -- ($(nodeone.south east)+(0.10,0)$);
\end{scope}
\node[narhost] (root) at (1.25,1.35) {Root};
\foreach \host/\x/\n in {leafone/3.15/1,leaftwo/5.20/2,leafthree/7.00/3} {
 \node[narhost] (\host) at (\x,1.35) {Leaf \n};
}
% Colored packet arrows alone represent each endpoint-to-switch connection.
\draw[narm] (1.14,1.55) -- (1.14,2.79);
\draw[narr] (1.36,2.79) -- (1.36,1.55);
\foreach \x in {3.15,5.20,7.00} {
 \draw[narm] (\x-0.11,2.79) -- (\x-0.11,1.55);
 \draw[narr] (\x+0.11,1.55) -- (\x+0.11,2.79);
}
% Six steps follow the exchange; each annotation stays at its actor or arrow.
\node[narnumber,text=spBlue,draw=spBlue] at (0.83,1.99) {1};
\node[narnote,anchor=east] at (0.63,1.99) {Issue\\mPacket};
\node[narnumber,text=spBlue,draw=spBlue] at (0.50,3.45) {2};
\node[narnote] at (0.71,3.45) {Assign\\aggregator};
\node[narnumber,text=spBlue,draw=spBlue] at (4.80,1.99) {3};
\node[narnote,anchor=east] at (4.59,1.99) {Receive\\mPacket};
\node[narnumber,text=spOrange!85!black,draw=spOrange!85!black] at (5.68,1.99) {4};
\node[narnote] at (5.89,1.99) {Reply\\rPacket};
\node[narnumber,text=spOrange!85!black,draw=spOrange!85!black] at (2.35,3.45) {5};
\node[narnote] at (2.56,3.45) {Aggregate};
\node[narnumber,text=spOrange!85!black,draw=spOrange!85!black] at (1.58,1.99) {6};
\node[narnote] at (1.78,1.99) {Complete;\\update CC};
\end{tikzpicture}

\caption{\sysname transport workflow.}
\label{fig:arch}
\end{figure}

%% file: section/4-coordination.tex
\section{In-band Coordination}
\label{sec:coord}

In-band coordination enables resource-efficient multipath transmission (\cref{sec:coord-multipath}), switch memory saturation (\cref{sec:coord-memory}), and straggler alleviation (\cref{sec:coord-progress}). We also show the correctness of such coordination.

% \wwu{refine leading-in later}
% \sysname uses in-band coordination to exploit multipath INC resources
% (\cref{sec:coord-multipath}), use switch memory efficiently under dynamic
% traffic (\cref{sec:coord-memory}), and reuse allocated memory in the
% presence of stragglers (\cref{sec:coord-progress}). The root and IncEngines
% make these per-round decisions through credit-bearing mPackets without
% per-round controller intervention or per-connection tables in IncEngines.

\subsection{Multipath Coordination between Ranks}
\label{sec:coord-multipath}

% \wwu{write until here.}

\parab{Multipath consistency naturally holds.} The root fixes a TreeChannel for each round and encodes the channel in the mPacket. Each leaf returns an rPacket that inherits the same channel. Thus, all rPackets in that round use the same tree (channel) and could meet and get aggregated in the INC-enabled switches.

\parab{Per-channel Congestion Control (CC).} 
The root maintains separate CC states for each TreeChannel of a transmission.
\sys is compatible with applying rate-based or window-based CC algorithms (CCAs). The root enforces a CCA by controlling mPackets: pacing spaces mPackets, while a window limits the number of inflight mPackets.

\sys is also compatible with applying RTT-based or ECN-based congestion signaling. For rounds completed without retransmission, the CC supplies an RTT sample and/or an ECN indication. The root measures RTT from mPacket issuance to the return of the final rPacket, covering multicast, leaf processing, and reducecast. If switches mark ECN, leaves echo ECN marks back by the rPacket (IncEngine aggregates/ORs ECN flags during aggregation). The two signals can support RTT-based CC such as TIMELY~\cite{timely}, Swift~\cite{swift}, and OSCAR~\cite{oscar}, or ECN-based mechanisms such as DCQCN~\cite{dcqcn}.

% For each round completed without retransmission, the CC interface
% supplies an RTT sample and an Explicit Congestion
% Notification (ECN) indication. The root measures RTT from credit
% issuance to the return of the aggregate, covering multicast, leaf
% processing, and upstream aggregation. Leaves echo ECN marks from
% payload-carrying mPackets in their
% rPackets, including replies without payload;
% IncEngines OR these echoed marks with upstream marks from
% payload-carrying rPackets. Adapters for
% TIMELY~\cite{timely}, Swift~\cite{swift}, and Oscar~\cite{oscar} use RTT or
% its gradient; a DCQCN-style adapter~\cite{dcqcn} uses the merged ECN
% signal.

\parab{Adaptive Channel Selection.}
The root sends new rounds of mPackets by round robin among TreeChannels whose CC policies permit sending new packets.
When a channel's CCA reduces its rate or window, the root
can use other eligible channels in later rounds and switch traffic shares to less congested channels. Choosing among eligible channels affects traffic
distribution.

\parab{Tradeoff of RTT or ECN as Congestion Signal.}
A tree-structured channel has multiple branches. 
The RTT reflects the slowest branch. A faster branch can wait in a
queue and still finish earlier; its \emph{slack} ($\Delta$) is the
longest branch RTT minus its own RTT. With other branch delays
unchanged, extra queuing increases the round RTT only by the amount
exceeding this slack; on the slowest branch, all added queuing
increases the RTT (\cref{fig:app-cc-slack}). Connections with
different slack can nevertheless respond differently to the same
congested link and obtain unequal bandwidth shares. In addition, the RTT sample includes
both network delivery and leaf processing, and it cannot identify which is the source of a slowdown.

ECN remains sensitive to congestion on payload-carrying branches even
when their queuing can be hidden in the slack. For example, a transient congestion on
a short branch should have been hidden, but the ECN mark would trigger the root
to (unnecessarily) react and slow down. \Cref{sec:eval-cc} evaluates these
tradeoffs.

\subsection{Memory Coordination between Groups}
\label{sec:coord-memory}

The step (2) in \cref{ssec:collective-invocation} shows the IncEngine workflow in normal cases. We detail the overall workflow and analysis.

\subsubsection{Switch Memory Management Mechanism}
Each mPacket can be identified by its TreeConnection, TreeChannel, and PSN, i.e., the tuple of {\tt <ConnId, ChanId, PSN>}, called \emph{mPacket identity}. In the IncEngine, each aggregator also contains these three fields. In the runtime, the IncEngine pointer always clears an aggregator immediately when it moves to the aggregator.

\input{plots/fig-inc-engine.tex}

In the runtime, when a new mPacket (without the {\tt resend} flag) arrives at the switch, the IncEngine assigns the pointed aggregator to it (\cref{fig:inc-engine}). The mPacket carries the aggregator index, and the aggregator records the mPacket identity. The pointer increments (circularly) and clears its new location.
The rPackets on the return path inherit the same identity and aggregator index; thus, they are aggregated at the aggregator and returned to the root.

There are abnormal cases. (1) The mPacket is lost; it would start loss recovery as described in \cref{ssec:collective-invocation}. The aggregator would be used by another mPacket. (2) An rPacket is lost; it still starts loss recovery. The aggregator keeps the partial result until the pointer wraps around and clears it. (3) Another stale packet $x$ with the same aggregator index arrives; as $x$'s identity differs from the aggregator's record; the IncEngine refuses and drops $x$. (4) The rPacket is delayed; the pointer wraps around and assigns the aggregator to another packet $y$; as $y$'s identity is recorded in the aggregator and differs from the rPacket, the rPacket would be refused and dropped.

\subsubsection{Analysis}

\parab{In the normal case, switch memory is sufficient without bottlenecking throughput.} By \cref{thm:group-memory} and \cref{thm:switch-memory}, in normal cases (without packet loss and RTT exceeding the upper bound), the total amount of inflight packets of all groups does not exceed the switch memory. And the current pointer's aggregator is the least recently used one in the array. Thus, the new mPacket would always get an aggregator without falsely clearing other mPacket-rPacket data. Thus, memory management would not hurt the current throughput. \Cref{sec:eval-population}
measures goodput as more groups share a fixed aggregation-memory budget.

\parab{In normal and abnormal cases, \sys is safe to give correct computation results.}
In normal cases, the mPacket and rPackets of a round have only one copy. Every vector element from leaves is computed once. Thus, the result is correct.\footnote{Floating-point values are computed in their order of arrival at the IncEngine, which we regard as correct. If a fixed computation order is desired, the IncEngine needs to buffer all packets first and then perform computation.}

In all abnormal cases, the root does not get the eventual rPacket and thus sends an mPacket with the {\tt resend} flag, bypassing the INC datapath. With the retransmitted mPacket fetching all rPackets (with the {\tt resend} flag bypassing IncEngine), the root computes the correct result.

\parab{Abnormal cases do not cause memory leak in IncEngine.} Once a round of mPacket-rPackets is corrupted and falls back to host-centric retransmission and computation, the aggregator is no longer used. As the pointer wraps around, the aggregator is eventually reclaimed for a new mPacket.

\subsection{Progress Coordination between Ranks}
\label{sec:coord-progress}

\parab{Members' progress is naturally synchronized with the current workflow.}
A transmission involves multiple leaves sending to the root. Leaves may differ in progress, with some acting as stragglers. According to the workflow, leaves are only allowed to send rPackets once they observe the mPacket. If the root sends the mPacket close to the straggler, the faster members are forced to send rPackets after the mPacket, synchronized with the straggler.

If the root sends the mPacket at a time before the straggler's rPacket is ready, the faster members wait for the straggler at the aggregator. (1) The influence is limited because the eventual rPacket does not reach the root, discouraging the root from sending new mPackets (as well as triggering faster leaves' replies). (2) Waiting for the straggler would trigger retransmission, increasing the traffic volume and further triggering congestion control. Thus, the root would slow down, still discouraging the faster leaves' replies.

\parab{A desynchronized group would not hurt other groups.} Assume group $A$'s leaves desynchronize without completing the aggregation. The IncEngine's pointer advances without being affected. Other groups can still obtain new aggregators. Once the pointer wraps around, group $A$'s aggregator is reclaimed and reassigned to other groups.

% \parab{Root-driven credit.}
% Each credit permits every leaf to send one reply for the same
% round. A faster leaf cannot send an input for a round that the root has
% not credited. IncEngines forward an aggregate only after the required
% contributions arrive, so its return confirms that every leaf has
% contributed. The root uses this group-wide feedback to adjust later
% credits according to the selected CC algorithm. Several credited rounds
% may be in flight, and leaves may still reply at different times.

% \parab{State reclamation.}
% A slow branch or straggler can prolong aggregator holding time until
% readout or the root's timeout-driven switch to recovery. When the cyclic
% pointer returns to an aggregator, the engine reassigns it even if its
% previous round is unfinished. Thus a stalled round cannot block later
% allocations;
% overwritten rounds recover through retransmission and host-side
% reduction at the root. 
% \wwu{hesitating about this.}

% \Cref{sec:eval-progress} and
% \cref{app:eval-heterogeneous} evaluate performance with asymmetric branches.

%% file: plots/fig-inc-engine.tex
\begin{figure}[t]
\centering
% First-pass allocation and aggregation in one engine; sources are outside it.
% Allocation-only counterpart to Figure 1, using the same 16-cell array.
\begin{tikzpicture}[x=1cm,y=1cm,font=\fontsize{7}{8}\selectfont,
 englabel/.style={inner sep=0.7pt,text=spInk},
 engm/.style={draw=spBlue,line width=0.6pt,-{Latex[length=1.1mm,width=0.8mm]}},
 engptr/.style={draw=spInk!65,line width=0.5pt,-{Latex[length=1.1mm,width=0.8mm]}}]
\draw[spInk!60,dashed,line width=0.4pt] (0.20,2.52) rectangle (2.29,3.21);
\draw[spInk!60,dashed,line width=0.4pt] (2.58,2.52) rectangle (4.67,3.21);
\node[englabel,font=\fontsize{7}{8}\selectfont\bfseries] at (1.245,3.04) {Group A};
\node[englabel,font=\fontsize{7}{8}\selectfont\bfseries] at (3.625,3.04) {Group B};
\foreach \x/\n in {0.60/0,1.245/1,1.89/2} {
 \node[draw=spPurple,fill=spPurple!12,minimum width=0.51cm,
   minimum height=0.25cm,inner sep=0.5pt] at (\x,2.74) {$A_{\n}$};
}
\foreach \x/\n in {2.98/0,3.625/1,4.27/2} {
 \node[draw=spGreen!85!black,fill=spGreen!12,minimum width=0.51cm,
   minimum height=0.25cm,inner sep=0.5pt] at (\x,2.74) {$B_{\n}$};
}
\draw[spInk!70,fill=spPanel,rounded corners=1.5pt,line width=0.45pt]
 (0.16,0.0) rectangle (4.70,2.30);
\node[draw=spInk,fill=white,rounded corners=1pt,minimum width=4.12cm,
  minimum height=0.30cm,inner sep=1.5pt] (pointer) at (2.435,1.63)
 {Shared cyclic pointer};
\draw[engm] (1.245,2.52) -- (1.245,1.81);
\draw[engm] (3.625,2.52) -- (3.625,1.81);
\node[englabel] at (2.435,2.10) {mPackets};
\foreach \i in {0,3,4} {\fill[spPurple!20] (0.35+0.255*\i,0.65) rectangle +(0.255,0.25);}
\foreach \i in {1,2,5} {\fill[spGreen!24] (0.35+0.255*\i,0.65) rectangle +(0.255,0.25);}
\foreach \i in {0,...,16} {\draw[spInk!65,line width=0.35pt] (0.35+0.255*\i,0.65) -- +(0,0.25);}
\draw[spInk!65,line width=0.35pt] (0.35,0.65) rectangle (4.43,0.90);
\draw[engptr] (2.0075,1.45) -- (2.0075,0.94);
\node[englabel,anchor=west] at (2.15,1.18) {next};
\node[englabel] at (1.6,0.42) {$A_0,\ B_0,\ B_1,\ A_1,\ A_2,\ B_2$};
\node[englabel,font=\fontsize{6.5}{7.5}\selectfont] at (2.39,0.14) {IncEngine};
\end{tikzpicture}
\caption{Shared cyclic allocation.}
\label{fig:inc-engine}
\end{figure}
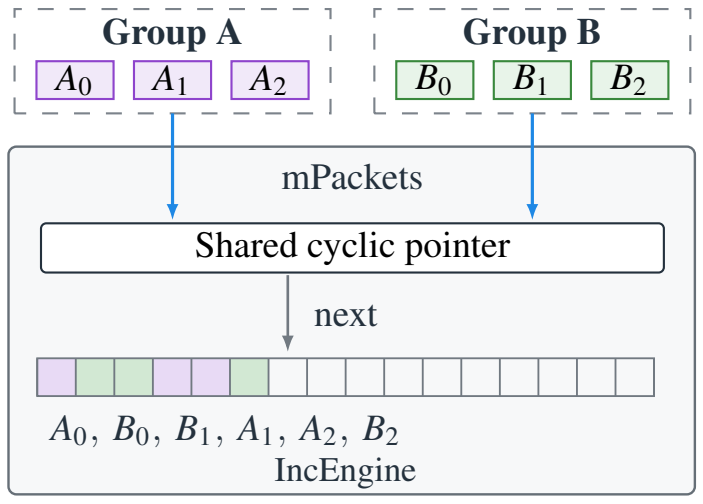

%% file: section/5-implementation.tex
\section{Implementation}
\label{sec:impl}

% 物理测试床执行 FP32 和真实训练；所有仿真结果均来自 ns-3 包级实验。
% 原稿保留（本轮讨论前，供作者对照）：
% We evaluate \sysname with a physical testbed and a packet-level simulator.
% The testbed anchors results on a real FP32 datapath and training workloads;
% ns-3 extends the mechanisms beyond the testbed's scale. The 405B
% supplement composes packet-level slice results under the training DAG
% (\cref{app:eval-training}).
% 本轮修改：实现章开头简化，训练补充方法集中放对应附录。

\input{plots/fig-impl-testbed.tex}

\input{plots/row-pollers-state.tex}

We implement TRIAD on a testbed and use packet-level ns-3 simulations to evaluate larger network topologies and higher job counts.

\subsection{Testbed Prototype}
\label{sec:impl-testbed}

% 物理原型由四台 DPDK 端点、一台 Tofino 交换机和一块 Alveo V80 组成。Tofino
% 连接四个 100-GbE 端点端口和 V80 的四个 100-GbE DCMAC 端口，只做单播/组播
% 转发；FP32 聚合由 V80 上的四端口 RTL kernel（IncEngine）执行。两层实验在
% 同一块 V80 上实现四个逻辑交换机。通信组建立与销毁只在端点完成，不向 FPGA
% 写任何 per-group 配置。
% The prototype consists of four DPDK endpoints with 100-GbE NICs, one
% Tofino switch~\cite{tofino}, and one Alveo V80 FPGA board with four
% 100-GbE ports. Tofino performs unicast and multicast forwarding, while
% the V80 executes FP32 aggregation. Group setup creates endpoint contexts
% and installs Tofino forwarding and multicast entries, without per-group
% IncEngine configuration.

\parab{Testbed Cluster.} Our testbed consists of four GPU servers, one Tofino switch~\cite{tofino}, and one Alveo V80 FPGA board.  Each server has one NVIDIA GeForce RTX 3090
GPU, two Xeon(R) Silver 4316 CPUs with 40 physical cores, 128
GB memory, 1 TB SSD, and one 100GbE CX-5 NIC. The Tofino switch has 32 ports, each with 100 Gbps bandwidth. The FPGA board has four 100 Gbps ports.

We attach the FPGA board to the switch and use both as one INC-enabled switch. We develop CCL on the GPU server and integrate it with the training framework. We develop the IncEngine on FPGA and FwdEngine on Tofino.

% The prototype consists of four DPDK endpoints with 100-GbE NICs, one
% Tofino switch~\cite{tofino}, and one Alveo V80 FPGA board with four
% 100-GbE ports. Tofino implements the FwdEngine, while
% the V80 implements the IncEngine. 

% Group setup creates endpoint contexts
% and installs Tofino forwarding and multicast entries, without per-group
% IncEngine configuration.

\parab{CCL Runtime.} The CCL is developed atop DPDK. The CCL establishes TreeConnection endpoints at runtime, where the endpoints can run on a tunable number of DPDK lcores.
% In the runtime, one  TreeConnection endpoint is assigned to one DPDK lcore,
% which handles all of its TreeChannels. Multiple connections can share
% an lcore to reduce CPU resource use.
Header layouts appear in \cref{app:eval-baselines}.

\parab{Training Framework Integration.}
PyTorch DistributedDataParallel (DDP) invokes \sysname through an AllReduce communication hook;
FSDP2 uses custom \mbox{AllGather} and \mbox{ReduceScatter} communication callbacks.

Both stage GPU tensors through host memory for network transfer and
copy received results back to the GPU.

\parab{FwdEngine and IncEngine.}
The Tofino FwdEngine steers mPacket/rPacket to FPGA for aggregator allocation/aggregation, and multicasts/forwards mPackets/rPacket returned from FPGA. 
The FPGA IncEngine reduces 8-KiB FP32 payloads with SUM, MAX, and
MIN, without using CAMs, hash tables, per-flow tables, or per-packet timers.
We use FP32 as a representative precision to evaluate the design.
The protocol core, including FP32 arithmetic, uses 3.0\% of the V80's
LUTs (\cref{tab:app-resources}). Other precisions can be supported by adding arithmetic units with expected resource costs comparable to those of the existing
FP32 units. The number of aggregators is tunable at runtime.

% Tofino steers packets through these pipelines 
% for allocation or aggregation and forwards the returned
% packets. The number of enabled aggregators can be set at runtime by writing
% to FPGA registers. The kernel reduces 8-KiB FP32 payloads with SUM, MAX, and
% MIN, without CAMs, hash tables, per-flow tables, or per-packet timers.
% We use FP32 as a representative precision to evaluate the design.
% The protocol core, including FP32 arithmetic, uses 3.0\% of the V80's
% LUTs (\cref{tab:app-resources}). Other precisions can be supported by adding arithmetic units
% with expected resource costs comparable to those of the existing
% FP32 units.

% BEGIN LAYOUT-20260918-002
% END LAYOUT-20260918-002
\parab{Constructing Two Topologies.} We build two topologies for experiments. The first one is a star topology with Tofino/FPGA running one instance of FwdEngine/IncEngine. The Tofino connects to the FPGA with four 100Gbps links. The IncEngine is configured with 1K available aggregators.

The second topology (\cref{fig:impl-testbed}) is logically the same as \cref{fig:arch}.
We set up four FwdEngine instances on Tofino and four IncEngine instances on FPGA, and interconnect instances according to \cref{fig:arch}. Each IncEngine instance has 256 available aggregators. The links between instances are 100 Gbps, and the link between the host NIC and Tofino is configured to be 40 Gbps, leaving headroom on the FPGA-Tofino link.

% We build two FPGA images for \sysname. The single-tier image provides
% 1k aggregators in four banks under one cyclic allocator. The two-tier
% image provides four IncEngine pipelines, each serving one V80 port
% with its own cyclic allocator and 256-aggregator pool. 

% We divide Tofino's physical ports into four disjoint sets, representing
% two logical leaf switches and two logical spine switches. Each leaf
% connects to two ranks. Four Ethernet cables directly connect the Tofino
% ports belonging to each leaf--spine pair. Each logical switch connects
% to a different V80 port and uses its IncEngine pipeline.

% Traffic from the two ranks connected to the same logical leaf is
% forwarded to a single 100-GbE FPGA port. We therefore set each rank's link rate to 40~Gbps,
% leaving headroom on the FPGA link.

\parab{Runtime System Settings.}  
By default, the aggregator pool in IncEngine is configured to use 128 aggregators,
sized as described in \cref{app:capacity-fluid}. 
Microbenchmarks (\cref{sec:eval-micro}, \cref{sec:eval-design}) use
four DPDK lcores per endpoint for \sysname and eight
per host for ATP, SwitchML, and A2TP.
For LLM training experiments, each INC system uses eight DPDK lcores per
host to accommodate the CPU overhead of GPU staging. NCCL uses host-staged RoCE, with a
separate process and CUDA context per job.

\parab{Baseline Implementations.}
We implement ATP~\cite{atp}, A2TP~\cite{a2tp}, and
SwitchML~\cite{switchml} on the same testbed with 8-KiB payloads and
FP32 aggregation. ATP and A2TP use one endpoint in each group as the
parameter server (PS) and the others as workers.
We optimize these implementations on a best-effort
basis. These optimizations preserve the protocols' core allocation and
recovery algorithms.

\subsection{Packet-level Simulation}
\label{sec:impl-pktsim}

We implement packet-level models of \sysname, ATP~\cite{atp},
A2TP~\cite{a2tp}, SwitchML~\cite{switchml}, and NCCL~\cite{nccl}
in ns3-datacenter~\cite{ns3datacenter} (ns-3.39).
The network model supports ECN and PFC. The default one-way link delay
is 3~\textmu s, based on testbed measurements. INC packets carry
8-KiB payloads.
% , and RDMA packets carry 4-KiB payloads.

%% file: plots/fig-impl-testbed.tex
\begin{figure}[t]
\centering
% plots/impl_testbed.tex -- Testbed organization (Section 5, sec:impl-testbed).
% The two-tier experiment uses four logical switches, but they are hosted by
% two physical devices: one Tofino holds the four Fwd Engines (two logical
% leaves and two logical spines, on four disjoint port sets), and one Alveo
% V80 holds the four matching IncEngine pipelines, one per 100-GbE port.
% Style follows plots/final_arch.tex: blue tint = forwarding, orange tint =
% IncEngine, light blue endpoints, spPanel panels, ink strokes.
\begin{tikzpicture}[x=1cm,y=0.85cm,font=\fontsize{7}{8}\selectfont,
  tblabel/.style={inner sep=1pt,text=spInk},
  tbnote/.style={inner sep=1pt,text=spGray,
    font=\fontsize{6.5}{7.5}\selectfont},
  tbpanel/.style={draw=spLine,fill=spPanel,rounded corners=2pt,
    line width=0.55pt},
  tbfwd/.style={draw=spInk,fill=spBlue!5,rounded corners=1.5pt,
    line width=0.5pt,minimum width=1.90cm,minimum height=0.68cm,
    inner sep=1pt,align=center},
  tbinc/.style={draw=spInk,fill=spOrange!8,rounded corners=1.5pt,
    line width=0.5pt,minimum width=1.90cm,minimum height=0.68cm,
    inner sep=1pt,align=center},
  tbrank/.style={draw=spInk,fill=spBlue!7,rounded corners=1.5pt,
    line width=0.5pt,minimum width=1.15cm,minimum height=0.46cm,
    inner sep=1pt,font=\fontsize{6.8}{7.8}\selectfont},
  tbport/.style={draw=spInk,line width=0.7pt},
  tbcable/.style={draw=spInk!70,line width=0.65pt},
  tbaccess/.style={draw=spInk!50,line width=0.55pt}]

% ---------------------------------------------------------------- devices
\draw[tbpanel] (0.02,4.34) rectangle (8.48,5.66);
\draw[tbpanel] (0.02,2.38) rectangle (8.48,3.78);

\node[tblabel,anchor=west,font=\fontsize{7}{8}\selectfont\bfseries]
  at (0.18,5.47) {Alveo V80 FPGA};
\node[tbnote,anchor=east] at (8.32,5.47) {four 100-GbE ports};
% The Tofino labels are drawn after the 100-GbE links, below.

% -------------------------------------------------- IncEngine pipelines
\node[tbinc] at (1.10,4.90) {\textbf{IncEngine} $P_0$\\256 aggregators};
\node[tbinc] at (3.20,4.90) {\textbf{IncEngine} $P_1$\\256 aggregators};
\node[tbinc] at (5.30,4.90) {\textbf{IncEngine} $P_2$\\256 aggregators};
\node[tbinc] at (7.40,4.90) {\textbf{IncEngine} $P_3$\\256 aggregators};

% ------------------------------------------------------- Fwd Engines
\node[tbfwd] at (1.10,2.94) {\textbf{FwdEngine}\\leaf $L_0$};
\node[tbfwd] at (3.20,2.94) {\textbf{FwdEngine}\\spine $S_0$};
\node[tbfwd] at (5.30,2.94) {\textbf{FwdEngine}\\spine $S_1$};
\node[tbfwd] at (7.40,2.94) {\textbf{FwdEngine}\\leaf $L_1$};

% Each logical switch reaches its own pipeline over one 100-GbE port.
\foreach \x in {1.10,3.20,5.30,7.40} {
\draw[tbport] (\x,3.28) -- (\x,4.56);
}
\node[tbnote,fill=white,inner sep=1pt] at (2.15,4.06) {100-GbE};
% Drawn last of the Tofino row so the links pass behind these labels.
\node[tblabel,anchor=west,fill=spPanel,inner sep=1.5pt,
  font=\fontsize{7}{8}\selectfont\bfseries] at (0.18,3.60) {Tofino switch};
\node[tbnote,anchor=east,fill=spPanel,inner sep=1.5pt] at (8.32,3.60)
  {physical ports split into four disjoint sets};

% ------------------------------------------- leaf--spine loopback cables
% Four Ethernet cables connect the Tofino ports of each leaf--spine pair.
\draw[tbcable] (1.92,2.60) .. controls (1.92,2.02) and (2.95,2.02)
  .. (2.95,2.60);
\draw[tbcable] (6.58,2.60) .. controls (6.58,2.02) and (5.55,2.02)
  .. (5.55,2.60);
\draw[tbcable,preaction={draw=white,line width=2.2pt}]
  (1.72,2.60) .. controls (1.72,1.35) and (5.05,1.35) .. (5.05,2.60);
\draw[tbcable,preaction={draw=white,line width=2.2pt}]
  (6.78,2.60) .. controls (6.78,1.35) and (3.45,1.35) .. (3.45,2.60);
\node[tbnote] at (4.25,1.46) {four leaf--spine cables};

% ------------------------------------------------------------- ranks
\node[tbrank] at (0.62,1.12) {Rank 0};
\node[tbrank] at (1.82,1.12) {Rank 1};
\node[tbrank] at (6.66,1.12) {Rank 2};
\node[tbrank] at (7.86,1.12) {Rank 3};
\draw[tbaccess] (0.55,2.60) -- (0.62,1.35);
\draw[tbaccess] (0.95,2.60) -- (1.82,1.35);
\draw[tbaccess] (7.95,2.60) -- (7.86,1.35);
\draw[tbaccess] (7.55,2.60) -- (6.66,1.35);
\node[tbnote,anchor=west] at (0.05,0.68)
  {four DPDK endpoints; rank-facing links configured at \textcolor{orange}{\textbf{40~Gbps}}};
\end{tikzpicture}
\caption{Two-tier topology (\cref{fig:arch}) on Testbed.}
\label{fig:impl-testbed}
\end{figure}
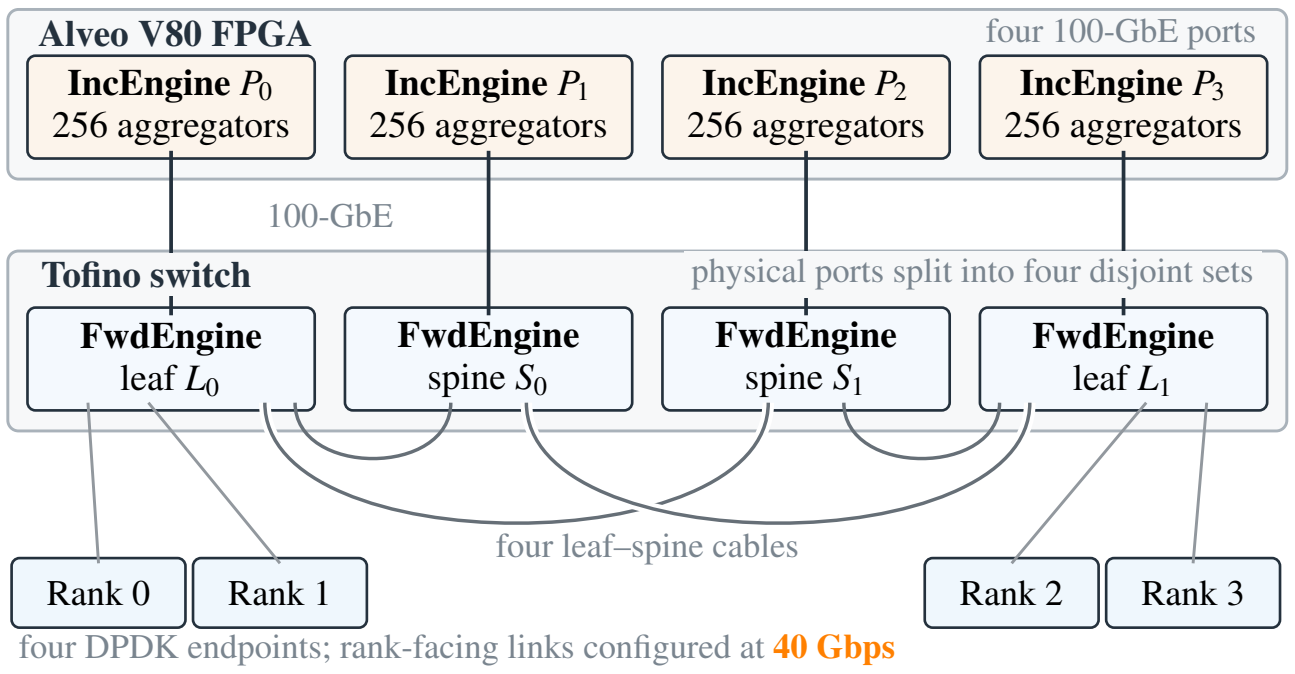

%% file: plots/row-pollers-state.tex
% One legend serves the lcore scan and the memory sweep: same four systems.
\begin{figure*}[t]
\centering
\pgfplotslegendfromname{physicalstatejobslegend}\par\vspace{-10pt}
\begin{minipage}[t]{0.26\textwidth}
\vspace{0pt}
\centering
\input{plots/eval_physical_endpoint_pollers.tex}
\captionsetup{skip=-4pt}
\caption{[Testbed] AllReduce goodput vs lcores.}
\label{fig:eval-pollers}
\end{minipage}\hfill
\begin{minipage}[t]{0.72\textwidth}
\vspace{0pt}
\centering
\input{plots/eval_physical_state_jobs.tex}
% Negative skip pulls this one-line caption level with Fig. 6's two-line one.
\captionsetup{skip=-7pt}
\caption{[Testbed] Aggregation-memory sweep with 1, 2, and 4 jobs.}
\label{fig:eval-phys-state}
\end{minipage}
\end{figure*}

%% file: plots/eval_physical_endpoint_pollers.tex
% Values are the five-process medians and full ranges from
% plots/data/pgf/poller-scan.csv.
% Presentation: symmetric 1/1, 2/2, 4/4, 8/8 profiles only for every system.
% The publication CSV uses this four-profile selection; full raw data are archived.
\begin{tikzpicture}
\begin{axis}[
  arbor axis,
  scale only axis,width=0.80\linewidth,height=68pt,
  xmin=0.7,xmax=8.3,ymin=0,ymax=101,
  xtick={1,2,4,8},
  xlabel={Lcores per endpoint},
  ylabel={Goodput (Gbps)},
]
\addplot[sp bound line,forget plot] coordinates {(1,95) (8,95)};
\addplot[m0line,
  error bars/.cd,y dir=both,y explicit]
table[row sep=\\,x=pollers,y=median,
  y error minus=minus,y error plus=plus] {
pollers median minus plus\\
1 46.588 0.056 0.023\\
2 96.666 0.271 0.319\\
4 97.501 0.026 0.023\\
8 97.471 0.046 0.035\\
};
% BEGIN ATP GENERATED
% END ATP GENERATED
\addplot[m1line,error bars/.cd,y dir=both,y explicit]
table[row sep=\\,x=pollers,y=median,
  y error minus=minus,y error plus=plus] {
pollers median minus plus\\
1 29.987 0.021 0.035\\
2 47.805 0.121 0.254\\
4 56.731 4.356 1.023\\
8 96.627 0.240 0.067\\
};
\addplot[m2line,error bars/.cd,y dir=both,y explicit]
table[row sep=\\,x=pollers,y=median,
  y error minus=minus,y error plus=plus] {
pollers median minus plus\\
1 37.655 0.043 0.017\\
2 61.580 0.292 0.473\\
4 92.973 0.232 0.136\\
8 96.492 0.066 0.046\\
};
% BEGIN A2TP GENERATED
\addplot[m3line,error bars/.cd,y dir=both,y explicit]
table[row sep=\\,x=pollers,y=median,
  y error minus=minus,y error plus=plus] {
pollers median minus plus\\
1 33.625 0.105 0.022\\
2 55.544 0.103 0.587\\
4 85.810 1.378 1.430\\
8 96.476 0.351 0.304\\
};
% END A2TP GENERATED
\node[font=\footnotesize,text=spRed,anchor=north west,fill=white,inner sep=1pt]
  at (axis cs:0.80,89) {2 lcores};
\node[font=\footnotesize,anchor=north east,fill=white,inner sep=1pt]
  at (axis cs:7.85,74) {8 lcores};
\end{axis}
\end{tikzpicture}

%% file: plots/eval_physical_state_jobs.tex
% Fluid reference: ceil((100e9/8)*40.47e-6/8192) = 62 aggregators.
\pgfplotstableread[col sep=comma]
  {plots/data/pgf/physical-state-jobs.csv}\physicalstatejobsdata
\pgfplotstableread[col sep=comma]
  {plots/data/pgf/physical-state-jobs-switchml-k1.csv}\physicalstatejobskonedata

\begin{tikzpicture}
\begin{groupplot}[
  group style={group size=3 by 1,horizontal sep=0.031\linewidth},
  arbor axis,
  arbor panel,
  % Panel titles sit under the xlabel so the plot tops align with Fig. 6.
  title style={font=\bfseries\footnotesize,
    at={(axis description cs:0.5,-0.46)},anchor=north},
  scale only axis,width=0.289\linewidth,height=68pt,
  xmin=4,xmax=164,ymin=0,ymax=102,
  xtick={8,64,128,160},
  xticklabel style={font=\footnotesize},
  ytick={0,20,40,60,80,100},
  xlabel={No. of Aggregators ($A$)},
]
\nextgroupplot[
  title={(a) 1 Job}, %$J=1$},
  ylabel={Goodput (Gbps)},
  legend to name=physicalstatejobslegend,
  legend columns=4,
  ylabel style={yshift=-5pt},
]
\addplot[sp bound line,forget plot] coordinates {(8,100) (160,100)};
\addplot[sp budget line,forget plot] coordinates {(62,0) (62,102)};
\addplot[m0line,mark size=1.5pt,
  error bars/.cd,y dir=both,y explicit]
  table[col sep=comma,x=physicalA,y=arborMedian,
    y error minus=arborMinus,y error plus=arborPlus,
    restrict expr to domain={\thisrow{jobs}}{1:1}]
    {\physicalstatejobsdata};
\addlegendentry{\sysname}
\addplot[m1line,mark size=1.5pt,
  error bars/.cd,y dir=both,y explicit]
  table[x=physicalA,y=median,y error minus=minus,y error plus=plus]
    {\physicalstatejobskonedata};
\addlegendentry{SwitchML}
\addplot[m2line,mark size=1.4pt,
  unbounded coords=jump,error bars/.cd,y dir=both,y explicit]
  table[x=physicalA,y=atpMedian,
    y error minus=atpMinus,y error plus=atpPlus,
    restrict expr to domain={\thisrow{jobs}}{1:1}]
    {\physicalstatejobsdata};
\addlegendentry{ATP}

% BEGIN A2TP J1
\addplot[m3line,mark size=1.5pt,
  error bars/.cd,y dir=both,y explicit]
  table[x=physicalA,y=a2tpMedian,
    y error minus=a2tpMinus,y error plus=a2tpPlus,
    restrict expr to domain={\thisrow{jobs}}{1:1}]
    {\physicalstatejobsdata};
\addlegendentry{A2TP}
% END A2TP J1

\nextgroupplot[
  title={(b) 2 Jobs}, %$J=2$},
  yticklabels={},
]
\addplot[sp bound line,forget plot] coordinates {(8,100) (160,100)};
\addplot[sp budget line,forget plot] coordinates {(62,0) (62,102)};
\addplot[m0line,mark size=1.5pt,
  error bars/.cd,y dir=both,y explicit]
  table[col sep=comma,x=physicalA,y=arborMedian,
    y error minus=arborMinus,y error plus=arborPlus,
    restrict expr to domain={\thisrow{jobs}}{1:1}]
    {\physicalstatejobsdata};
\addplot[m2line,mark size=1.4pt,
  unbounded coords=jump,error bars/.cd,y dir=both,y explicit]
  table[x=physicalA,y=atpMedian,
    y error minus=atpMinus,y error plus=atpPlus,
    restrict expr to domain={\thisrow{jobs}}{1:1}]
    {\physicalstatejobsdata};
\addplot[m1line,mark size=1.5pt,
  unbounded coords=jump,error bars/.cd,y dir=both,y explicit]
  table[x=physicalA,y=switchmlMedian,
    y error minus=switchmlMinus,y error plus=switchmlPlus,
    restrict expr to domain={\thisrow{jobs}}{1:1}]
    {\physicalstatejobsdata};

% BEGIN A2TP J1
\addplot[m3line,mark size=1.5pt,
  error bars/.cd,y dir=both,y explicit]
  table[x=physicalA,y=a2tpMedian,
    y error minus=a2tpMinus,y error plus=a2tpPlus,
    restrict expr to domain={\thisrow{jobs}}{1:1}]
    {\physicalstatejobsdata};
% END A2TP J1

\nextgroupplot[
  title={(c) 4 Jobs}, %$J=4$},
  yticklabels={},
]
\addplot[sp bound line,forget plot] coordinates {(8,100) (160,100)};
\addplot[sp budget line,forget plot] coordinates {(62,0) (62,102)};
\addplot[m0line,mark size=1.5pt,
  error bars/.cd,y dir=both,y explicit]
  table[col sep=comma,x=physicalA,y=arborMedian,
    y error minus=arborMinus,y error plus=arborPlus,
    restrict expr to domain={\thisrow{jobs}}{2:2}]
    {\physicalstatejobsdata};
\addplot[m2line,mark size=1.4pt,
  unbounded coords=jump,error bars/.cd,y dir=both,y explicit]
  table[x=physicalA,y=atpMedian,
    y error minus=atpMinus,y error plus=atpPlus,
    restrict expr to domain={\thisrow{jobs}}{2:2}]
    {\physicalstatejobsdata};
\addplot[m1line,mark size=1.5pt,
  unbounded coords=jump,error bars/.cd,y dir=both,y explicit]
  table[x=physicalA,y=switchmlMedian,
    y error minus=switchmlMinus,y error plus=switchmlPlus,
    restrict expr to domain={\thisrow{jobs}}{2:2}]
    {\physicalstatejobsdata};

% BEGIN A2TP J2
\addplot[m3line,mark size=1.5pt,
  error bars/.cd,y dir=both,y explicit]
  table[x=physicalA,y=a2tpMedian,
    y error minus=a2tpMinus,y error plus=a2tpPlus,
    restrict expr to domain={\thisrow{jobs}}{2:2}]
    {\physicalstatejobsdata};
% END A2TP J2

\end{groupplot}
\end{tikzpicture}

%% file: section/6-evaluation.tex
\section{Evaluation}
\label{sec:eval}

We run testbed experiments and packet-level simulations, and show \sysname's acceleration in collective communication (\cref{sec:eval-micro}) and distributed training (\cref{sec:eval-app}), the effectiveness of in-band coordination, system congestion control behavior (\cref{sec:eval-design}), and loss recovery performance (\cref{sec:eval-recovery}).

\subsection{Collective Performance}
\label{sec:eval-micro}

\subsubsection{Single-Collective Throughput}
\label{sec:eval-single}

With one job and sufficient aggregation state, all four INC systems on
the testbed reach at least 90~Gbps for the tested input sizes of 16~MiB and above.
\Cref{tab:app-primitives} reports the complete AllReduce sweep and
\sysname's performance for five data primitives.
% ; \sysname also supports Barrier.

With 64-MiB inputs, we test 1, 2, 4, and 8 DPDK lcores per endpoint. \sysname reaches the
95-Gbps AllReduce target with
two, while ATP, SwitchML, and A2TP require eight among the tested
configurations (\cref{fig:eval-pollers}). \sysname uses 75\% fewer lcores than baselines to reach the
same throughput target.

On two tiers, the five 64-MiB data primitives reach 90.4--96.7\% of the
40-Gbps host rate in link-equivalent goodput (\cref{tab:app-ml2}).
Simulated topology extensions appear in \cref{app:eval-depth}.

\subsubsection{Concurrent Collectives with Shared Memory}
\label{sec:eval-multi}

\input{plots/fig-app-handoff.tex}

\input{plots/fig-eval-training.tex}

\parab{Goodput.} \Cref{fig:eval-phys-state} compares memory budgets from 8 to 160
aggregators of 8~KiB each on the testbed, with jobs sharing
aggregation state and access links. The vertical lines mark the
62-aggregator budget from \cref{sec:memory-requirement}, calculated
in \cref{app:capacity-fluid}. \sysname reaches near line rate with
48, 56, and 64 aggregators for 1, 2, and 4 jobs, respectively,
supporting the budget estimate and the efficiency of cyclic allocation.

With 4 jobs sharing 128 aggregators, \sysname sustains 96.8~Gbps,
compared with 81.9~Gbps for SwitchML and about 54~Gbps for ATP
and A2TP. SwitchML cannot reuse aggregators reserved for idle jobs.
ATP and A2TP can access the entire pool, but their fallback and
recovery traffic competes with normal traffic on the shared access
links. The simulations in \cref{app:eval-capacity} extend this memory
sweep to larger job counts, using disjoint NICs to isolate
aggregation-state contention from shared access-link contention.

\parab{Backfilling Vacated Resources of Departed Jobs.}
In \cref{fig:app-handoff}, two jobs with 64-MiB and 256-MiB inputs share
128 aggregators. With \sysname, the remaining job reaches 99.1~Gbps
in the 1-ms bin centered 1.5~ms after the short job finishes and remains
near 99~Gbps. Hash collisions initially limit ATP and A2TP's goodput, but both
reach near line rate after the short job finishes. SwitchML reaches
only 83.5~Gbps because its aggregator partition remains fixed.
To isolate state reuse from shared-link contention, we simulate
a job pause with disjoint NICs (\cref{app:eval-capacity}).

\input{plots/fig-eval-tree-timeline.tex}

\subsection{LLM Training Performance}
\label{sec:eval-app}

\parab{Job Completion Time (JCT).}
We benchmark FP32 BERT-Large training (335M parameters) using
synthetic inputs on four hosts, each with one RTX 3090
and one NIC. Each job runs 20 warm-up steps followed by 1k measured
steps. Concurrent jobs share the GPU and NIC on each host.
We measure job completion time (JCT) from scheduled arrival.
Aggregate training throughput is measured over the interval from
the first job's arrival to the last job's completion.

\subsubsection{DDP under Changing Job Overlap}
\label{sec:eval-single-job}
\label{sec:eval-multi-job}

\parab{JCT.}
We vary job overlap using arrival intervals $\Delta=50,150,200$~s
with 1, 2, and 4 jobs.
\Cref{fig:eval-training}(a--c) compares mean JCT on a log scale across five systems;
per-job results appear in \cref{app:eval-training}. The single-job
result is reused across arrival intervals.

% BEGIN LAYOUT-20260918-004
% 原稿保留：\input{plots/fig-eval-training.tex}（figure* 总是排到下一页顶部，提前到 row-state-sharing 之后，使 Fig.9 与 6.2 的引用同页）
% END LAYOUT-20260918-004

With 1 job, \sysname completes in 165.3~s versus 175.1~s for
SwitchML, the fastest baseline. With 4 jobs, \sysname reduces mean
JCT by 23.0\%, 51.1\%, and 42.8\% relative to the fastest baseline
at the three arrival intervals, respectively. As job overlap decreases,
more of SwitchML's statically reserved aggregators remain idle,
allowing A2TP's dynamic sharing to outperform it.

\subsubsection{FSDP2}
\label{sec:eval-fsdp}

FSDP2 shards parameters and gradients across the four ranks. ATP,
SwitchML, and A2TP do not support its AllGather/ReduceScatter workflow.
We compare \sysname with NCCL using 1, 2, and 4 jobs, with
arrivals spaced 50~s apart.

In \cref{fig:eval-training}(d), \sysname reduces mean JCT by
17.8\%, 42.0\%, and 52.6\% relative to NCCL, respectively,
accelerating FSDP2 training.

The simulations in \cref{app:eval-training} extend the evaluation
to Llama 3.1 models with 8B, 70B, and 405B parameters.

\input{plots/tab-eval-tree-selection.tex}

\subsection{Validate and Measure Mechanisms}
\label{sec:eval-design}

\subsubsection{Multipath Coordination}
\label{sec:eval-route}

The two-tier testbed connects the same 4 ranks through 2 possible
TreeChannels, one through each logical spine.

\parab{Responsiveness to Dynamic Bandwidth.}
To verify adaptation, we use dynamic TreeChannel selection
and repeatedly submit batches of 8 concurrent 64-MiB AllReduces
to sustain traffic throughout the 12-s sequence.
We limit TreeChannel~0's internal links from 100 to 10~Gbps
during 2--6~s, then apply the same limit to TreeChannel~1 during 6--10~s.
Both TreeChannels are unrestricted during 0--2~s and 10--12~s.
\Cref{fig:eval-tree-timeline} shows the traffic split and normalized endpoint
goodput under Dynamic. When the limit moves to TreeChannel~1,
TreeChannel~0's share rises from 16.8\% to 82.8\%.
Median job goodput over the 12-s window is 37.0~Gbps, or 92.5\%
of the 40-Gbps host-link rate.

\parab{JCT.}
We compare 2 policies. An \emph{equal split} preassigns PSNs
to the 2 TreeChannels in round-robin order, with independent queues
for each channel. \emph{Dynamic selection} uses \sysname's adaptive
TreeChannel selection mechanism.
Both use Swift. Each job runs 10 consecutive 64-MiB AllReduces
(\cref{tab:eval-tree-selection}).
Limiting either TreeChannel's internal links
from 100 to 10~Gbps increases Equal split's median JCT to 416--422~ms,
while Dynamic completes in 146--150~ms, reducing JCT by 64.0--65.4\%.
With equal splitting, the faster TreeChannel finishes its assigned
PSNs but cannot take over the slower TreeChannel's remaining work.
The next AllReduce must wait for both TreeChannels, extending JCT.
Dynamic selection assigns more new PSNs to the faster TreeChannel
and shortens this wait.

Additional simulations in \cref{app:eval-multipath} extend the comparison
to 4 candidate TreeChannels, compare Dynamic with Best static, and test
adaptation to changes in available bandwidth and competition among
groups whose candidate TreeChannels share links.

\subsubsection{Progress Coordination}
\label{sec:eval-progress}

We test resource sharing between 2 AllReduce jobs on the testbed,
each with 3 ranks. The fast job runs on hosts $H_0$--$H_2$, and the
slow job on hosts $H_1$--$H_3$. We cap the uplink of $H_3$, used
only by the slow job, at 30~Gbps. Both jobs use 64-MiB inputs and
share 128 aggregators. Rates are measured over the common
5--20-ms communication window.

The max-min fair bandwidth allocation is 30~Gbps for the slow job
and 70~Gbps for the fast job, marked by dashed lines in
\cref{fig:eval-straggler}. \sysname approaches both targets,
achieving 29.5 and 67.9~Gbps, respectively. SwitchML and ATP provide
lower goodput to the fast job. A2TP achieves higher fast-job goodput
at the expense of substantially lower goodput for the slow job.
Its link and aggregation windows remain at 1 packet, with no
active bypass during measurement.

\input{plots/fig-eval-straggler.tex}

Additional simulations in \cref{app:eval-progress} test whether
congestion control reduces input arrival skew and the resulting
aggregator demand under branch congestion.
We also test whether \sysname can efficiently share a small but
theoretically sufficient aggregator pool between 2 jobs with no
shared links, allowing both to approach their bandwidth limits
even when one job has a slow branch.

\subsubsection{Memory Allocation Efficiency}
\label{sec:eval-population}

We evaluate cyclic allocation in a simulation with 64 NICs connected
to a single switch by 400-Gbps links. Each 4-rank job uses 1 of
16 fixed sets of 4 NICs, shared with other jobs.
We increase $J$ from 32 to 256 while keeping the
pool fixed at 1,360 aggregators (8~KiB each, 10.625~MiB total),
following the budget in \cref{sec:memory-requirement}
(\cref{app:capacity-fluid}).

Goodput is normalized by the NIC-share reference $400/k$~Gbps, with
$k=J/32$ active jobs per NIC. \Cref{fig:eval-population} reports means of
three runs: \sysname sustains 92.3--96.8\% of this reference across an
eightfold increase in job count. The baselines fall well below the
reference at larger job counts.

\input{plots/fig-eval-population.tex}

\input{plots/fig-eval-cc-topology.tex}
\input{plots/fig-eval-cc-slack-goodput.tex}
\subsubsection{Congestion Control Behaviors}
\label{sec:eval-cc}

We test Swift, OSCAR, TIMELY, and group ECN (a DCQCN-style adapter)
through the root's credit-control interface during a simulated
200/100/200-Gbps access-link rate change. All 4 controllers achieve
at least 94.0\% average utilization in each steady-state phase
(\cref{app:eval-cc}).

\parab{Slack can hide transient glitches.}
We compare two connections for group~1 in \cref{fig:eval-cc-topology},
one rooted at $H_1$ and the other at $H_3$, with group~2 inactive.
With $H_3$ as the root, the branch through $E$ has 12.7~\textmu s of
slack, measured in an independent run without queueing. With $H_1$,
$E$ lies on the slowest branch. We inject queuing delay at $E$
while keeping its link rate at 200~Gbps. At a delay equal to the
measured slack, the $H_3$ connection retains 100\% of its baseline
goodput, versus 89.4\% with $H_1$
(\cref{fig:eval-cc-slack-goodput}). Beyond this branch slack, both
connections lose goodput. This shows that branch slack can preserve
goodput under transient queueing (\cref{sec:coord-multipath}).

% BEGIN LAYOUT-20260918-005
% 原稿保留：\input{plots/row-cc-slack.tex}（figure* 总是排到下一页顶部，提前到 6.3.4 标题前，使 Fig.13/14 落在第 12 页而不是参考文献之后）
% END LAYOUT-20260918-005

\parab{Slack can cause unfairness.}
We next run both groups, with group~1 rooted at $H_3$ and group~2
at $H_7$. Both groups always have data to send. In this deliberately
asymmetric placement, $E$ lies on a faster branch of group~1 and
the slowest branch of group~2. Their competition on $E$ creates
queuing delay below group~1's branch slack, so only group~2's RTT
increases. Swift, therefore, slows group~2, allowing group~1 to obtain
93\% of their combined goodput.
Changing only group~1's root to $H_1$ makes both RTTs reflect
queuing on $E$, yielding nearly equal
shares.

The bias depends on the controller: OSCAR and TIMELY show
smaller deviations, while group ECN remains near equal sharing.
\Cref{app:eval-cc} gives the full comparisons.

\subsection{Loss Recovery Performance}
\label{sec:eval-recovery}

\parab{Packet loss.}
We simulate a 16-rank AllReduce over one TreeChannel in a two-tier
leaf–spine topology with 200-Gbps links. We inject independent
per-hop packet loss of 0.01\% on either host-facing or inter-switch links.
All 20 runs for each setting complete, with a mean goodput of
62.7–65.8~Gbps; about 0.31\% of rounds complete through host-side
recovery.

\parab{Packet faults.}
We deliberately drop, delay, or duplicate data and control packets.
All 14 simulation cases completed successfully (\cref{app:eval-reliability}).

%% file: plots/fig-app-handoff.tex
\begin{figure}[t]
\centering
\pgfplotslegendfromname{physicalstatejobslegend}\par
\pgfplotstableread[col sep=comma]
  {plots/data/pgf/physical-state-handoff-timeseries.csv}\physicalstatehandoffdata

\begin{tikzpicture}
\begin{axis}[
  arbor axis,
  axis on top,
  arbor panel,scale only axis,width=0.60\linewidth,height=68pt,
  xmin=-8,xmax=10,ymin=0,ymax=103,
  xtick={-8,-4,0,4,8},
  ytick={0,20,40,60,80,100},
  xlabel={Time (ms)},
  ylabel={Throughput (Gpbs)},
]
\addplot[sp bound line,forget plot] coordinates {(-8,100) (10,100)};

\addplot[name path=arborHandoffUpper,draw=none,forget plot]
  table[x=time_ms,y=q3_gbps,
    restrict expr to domain={\thisrow{system_id}}{0:0}]
    {\physicalstatehandoffdata};
\addplot[name path=arborHandoffLower,draw=none,forget plot]
  table[x=time_ms,y=q1_gbps,
    restrict expr to domain={\thisrow{system_id}}{0:0}]
    {\physicalstatehandoffdata};
\addplot[fill=spRed,fill opacity=0.13,draw=none,forget plot]
  fill between[of=arborHandoffUpper and arborHandoffLower];

\addplot[name path=atpHandoffUpper,draw=none,forget plot]
  table[x=time_ms,y=q3_gbps,
    restrict expr to domain={\thisrow{system_id}}{1:1}]
    {\physicalstatehandoffdata};
\addplot[name path=atpHandoffLower,draw=none,forget plot]
  table[x=time_ms,y=q1_gbps,
    restrict expr to domain={\thisrow{system_id}}{1:1}]
    {\physicalstatehandoffdata};
\addplot[fill=spOrange,fill opacity=0.10,draw=none,forget plot]
  fill between[of=atpHandoffUpper and atpHandoffLower];

\addplot[name path=switchmlHandoffUpper,draw=none,forget plot]
  table[x=time_ms,y=q3_gbps,
    restrict expr to domain={\thisrow{system_id}}{2:2}]
    {\physicalstatehandoffdata};
\addplot[name path=switchmlHandoffLower,draw=none,forget plot]
  table[x=time_ms,y=q1_gbps,
    restrict expr to domain={\thisrow{system_id}}{2:2}]
    {\physicalstatehandoffdata};
\addplot[fill=spBlue,fill opacity=0.10,draw=none,forget plot]
  fill between[of=switchmlHandoffUpper and switchmlHandoffLower];

% Marks are thinned and phase-shifted so the four series stay legible
% while still matching the shared legend.
\addplot[m0line,mark repeat=4,mark phase=1]
  table[x=time_ms,y=median_gbps,
    restrict expr to domain={\thisrow{system_id}}{0:0}]
    {\physicalstatehandoffdata};
\addplot[m1line,mark repeat=4,mark phase=2]
  table[x=time_ms,y=median_gbps,
    restrict expr to domain={\thisrow{system_id}}{2:2}]
    {\physicalstatehandoffdata};
\addplot[m2line,mark repeat=4,mark phase=3]
  table[x=time_ms,y=median_gbps,
    restrict expr to domain={\thisrow{system_id}}{1:1}]
    {\physicalstatehandoffdata};

% BEGIN A2TP HANDOFF
\addplot[name path=a2tpHandoffUpper,draw=none,forget plot]
  table[x=time_ms,y=q3_gbps,restrict expr to domain={\thisrow{system_id}}{3:3}]
    {\physicalstatehandoffdata};
\addplot[name path=a2tpHandoffLower,draw=none,forget plot]
  table[x=time_ms,y=q1_gbps,restrict expr to domain={\thisrow{system_id}}{3:3}]
    {\physicalstatehandoffdata};
\addplot[fill=spGreen,fill opacity=0.10,draw=none,forget plot]
  fill between[of=a2tpHandoffUpper and a2tpHandoffLower];
\addplot[m3line,mark repeat=4,mark phase=4,unbounded coords=jump]
  table[x=time_ms,y=median_gbps,restrict expr to domain={\thisrow{system_id}}{3:3}]
    {\physicalstatehandoffdata};
% END A2TP HANDOFF
\draw[spGray,densely dashed] (axis cs:0,0) -- (axis cs:0,103);
\node[font=\footnotesize,text=spInk,anchor=south west,inner sep=1.5pt]
  at (axis cs:0.4,1) {job completion};
% Donor completion is the vertical t=0 reference; defined in the caption.
\end{axis}
\end{tikzpicture}
\caption{[Testbed] Aggregator and bandwidth reuse.}
\label{fig:app-handoff}
\end{figure}
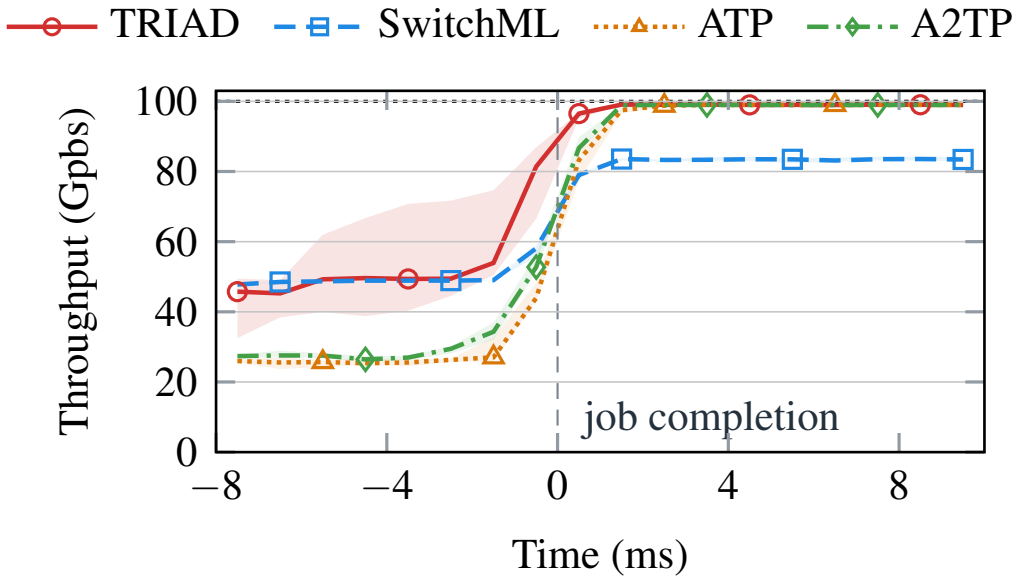

%% file: plots/fig-eval-training.tex
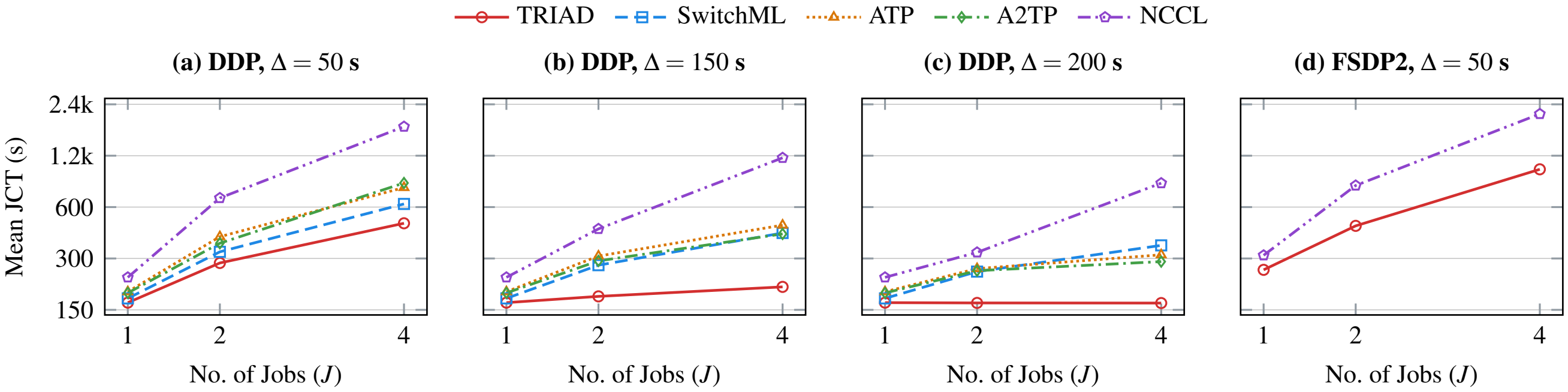
\begin{figure*}[t]
\centering
\begin{tikzpicture}
\begin{groupplot}[
  group style={group size=4 by 1,horizontal sep=0.035\textwidth,
    ylabels at=edge left,yticklabels at=edge left},
  arbor axis,arbor panel,scale only axis,width=0.20\textwidth,height=68pt,
  xmin=0.75,xmax=4.25,xtick={1,2,4},xlabel={No. of Jobs ($J$)},
  ymode=log,log basis y=2,ymin=140,ymax=2600,
  ytick={150,300,600,1200,2400},yticklabels={150,300,600,1.2k,2.4k},
  ylabel={Mean JCT (s)},
]
\nextgroupplot[title={(a) DDP, $\Delta=50$ s},legend to name=trainingflowlegend,legend columns=5]
\addplot[m0line,sharp plot,mark size=1.6pt]
  table[col sep=comma,x=jobs,y=mean0]
    {plots/data/pgf/ddp-presentation-means-50.csv};
\addlegendentry{\sysname}
\addplot[m1line,sharp plot,mark size=1.6pt]
  table[col sep=comma,x=jobs,y=mean1]
    {plots/data/pgf/ddp-presentation-means-50.csv};
\addlegendentry{SwitchML}
\addplot[m2line,sharp plot,mark size=1.6pt]
  table[col sep=comma,x=jobs,y=mean2]
    {plots/data/pgf/ddp-presentation-means-50.csv};
\addlegendentry{ATP}
\addplot[m3line,sharp plot,mark size=1.6pt]
  table[col sep=comma,x=jobs,y=mean3]
    {plots/data/pgf/ddp-presentation-means-50.csv};
\addlegendentry{A2TP}
\addplot[m4line,sharp plot,mark size=1.6pt]
  table[col sep=comma,x=jobs,y=mean4]
    {plots/data/pgf/ddp-presentation-means-50.csv};
\addlegendentry{NCCL}
\nextgroupplot[title={(b) DDP, $\Delta=150$ s}]
\addplot[m0line,sharp plot,mark size=1.6pt]
  table[col sep=comma,x=jobs,y=mean0]
    {plots/data/pgf/ddp-presentation-means-150.csv};
\addplot[m1line,sharp plot,mark size=1.6pt]
  table[col sep=comma,x=jobs,y=mean1]
    {plots/data/pgf/ddp-presentation-means-150.csv};
\addplot[m2line,sharp plot,mark size=1.6pt]
  table[col sep=comma,x=jobs,y=mean2]
    {plots/data/pgf/ddp-presentation-means-150.csv};
\addplot[m3line,sharp plot,mark size=1.6pt]
  table[col sep=comma,x=jobs,y=mean3]
    {plots/data/pgf/ddp-presentation-means-150.csv};
\addplot[m4line,sharp plot,mark size=1.6pt]
  table[col sep=comma,x=jobs,y=mean4]
    {plots/data/pgf/ddp-presentation-means-150.csv};
\nextgroupplot[title={(c) DDP, $\Delta=200$ s}]
\addplot[m0line,sharp plot,mark size=1.6pt]
  table[col sep=comma,x=jobs,y=mean0]
    {plots/data/pgf/ddp-presentation-means-200.csv};
\addplot[m1line,sharp plot,mark size=1.6pt]
  table[col sep=comma,x=jobs,y=mean1]
    {plots/data/pgf/ddp-presentation-means-200.csv};
\addplot[m2line,sharp plot,mark size=1.6pt]
  table[col sep=comma,x=jobs,y=mean2]
    {plots/data/pgf/ddp-presentation-means-200.csv};
\addplot[m3line,sharp plot,mark size=1.6pt]
  table[col sep=comma,x=jobs,y=mean3]
    {plots/data/pgf/ddp-presentation-means-200.csv};
\addplot[m4line,sharp plot,mark size=1.6pt]
  table[col sep=comma,x=jobs,y=mean4]
    {plots/data/pgf/ddp-presentation-means-200.csv};
\nextgroupplot[title={(d) FSDP2, $\Delta=50$ s}]
\addplot[m0line,sharp plot,mark size=1.6pt]
  table[col sep=comma,x=jobs,y=triad_mean_flow_s]
    {plots/data/pgf/fsdp-flow-presentation.csv};
\addplot[m4line,sharp plot,mark size=1.6pt]
  table[col sep=comma,x=jobs,y=nccl_mean_flow_s]
    {plots/data/pgf/fsdp-flow-presentation.csv};
\end{groupplot}
\node[anchor=south,yshift=15pt] at ($(group c1r1.north west)!0.5!(group c4r1.north east)$)
  {\pgfplotslegendfromname{trainingflowlegend}};
\end{tikzpicture}
\caption{[Testbed] BERT-Large training JCT with DDP and FSDP2.}
\label{fig:eval-training}
\end{figure*}

%% file: plots/fig-eval-tree-timeline.tex
\begin{figure}[t]
\centering
\pgfplotstableread[col sep=comma]
  {plots/data/pgf/physical-ml2-timeline.csv}\mltwotimelinedata
\pgfplotstableread[col sep=comma]
  {plots/data/pgf/physical-ml2-endpoint-timeline.csv}\mltwoendpointdata

\begin{tikzpicture}
\begin{axis}[
  arbor axis,axis on top,
  scale only axis,width=0.68\linewidth,height=70pt,
  xmin=0,xmax=12,ymin=0,ymax=100,
  xtick={0,2,4,6,8,10,12},ytick={0,25,50,75,100},
  xlabel={Time (s)},ylabel={Percentage},
  legend style={at={(0.5,1.10)},anchor=south,legend columns=2},
]
\path[fill=black,fill opacity=0.035,draw=none] (axis cs:2,0) rectangle (axis cs:6,100);
\path[fill=black,fill opacity=0.065,draw=none] (axis cs:6,0) rectangle (axis cs:10,100);
\draw[event line] (axis cs:2,0) -- (axis cs:2,100);
\draw[event line] (axis cs:6,0) -- (axis cs:6,100);
\draw[event line] (axis cs:10,0) -- (axis cs:10,100);
\node[font=\footnotesize,anchor=north] at (axis cs:4,66)
  {\shortstack{TreeChannel 0\\limited}};
\node[font=\footnotesize,anchor=north] at (axis cs:8,66)
  {\shortstack{TreeChannel 1\\limited}};

\addplot[m0line,mark size=1.3pt]
  table[x=time_s,y=dynamic_median_pct]{\mltwotimelinedata};
\addlegendentry{TreeChannel 0 share}
\addplot[spInk,densely dashed,line width=0.85pt,
  mark=square*,mark size=1.2pt,mark options={solid,fill=white,line width=0.6pt}]
  table[x=time_s,y expr=100*\thisrow{median_gbps}/40]{\mltwoendpointdata};
\addlegendentry{Job goodput}
\end{axis}
\end{tikzpicture}
\caption{[Testbed] Adaptation to changing link rates.}
\label{fig:eval-tree-timeline}
\end{figure}
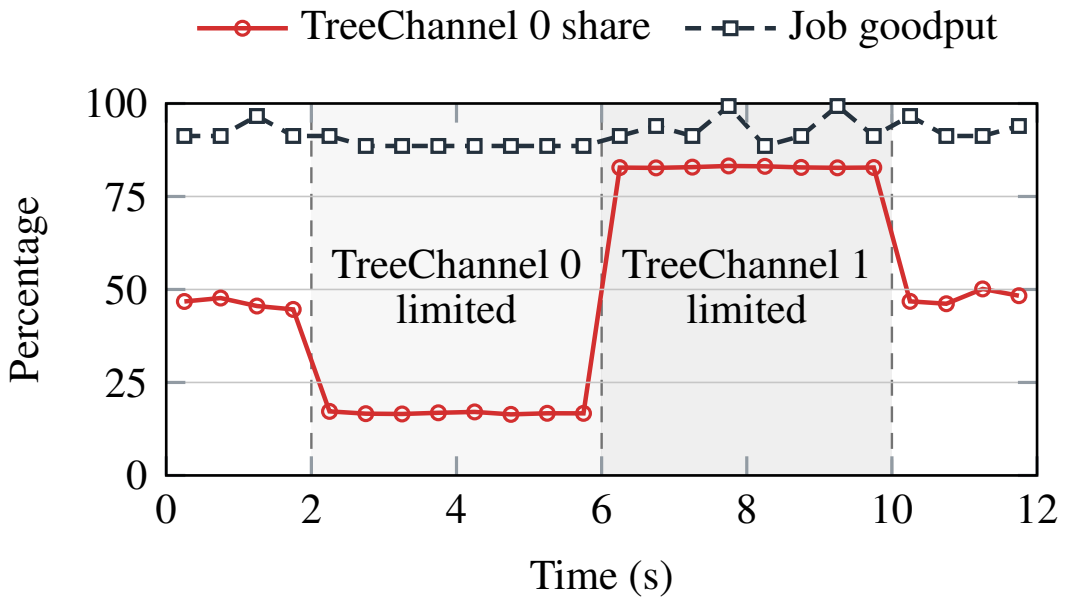

%% file: plots/tab-eval-tree-selection.tex
\begin{table}[t]
\centering
\small
\caption{[Testbed] JCT (ms) under fixed link rates.}
\label{tab:eval-tree-selection}
\begin{filecontents*}{plots/data/pgf/physical-ml2-static-jct.csv}
scenario,scenario_label,dynamic_median_ms,dynamic_min_ms,dynamic_max_ms,equal_median_ms,equal_min_ms,equal_max_ms
balanced,Both unrestricted,143.369167,140.402216,147.597011,143.586848,142.678080,146.339745
slow0,TreeChannel 0 limited,145.806599,143.931087,152.670254,421.580385,419.294213,422.422631
slow1,TreeChannel 1 limited,149.664436,144.769015,151.102171,415.635361,414.603924,419.239308
\end{filecontents*}
\pgfplotstabletypeset[
  col sep=comma,
  columns={scenario_label,dynamic_median_ms,equal_median_ms},
  columns/scenario_label/.style={string type,column name={Link setting},column type=l},
  columns/dynamic_median_ms/.style={column name={Dynamic},column type=r,
    fixed,fixed zerofill,precision=1},
  columns/equal_median_ms/.style={column name={Equal split},column type=r,
    fixed,fixed zerofill,precision=1},
  every head row/.style={before row=\toprule,after row=\midrule},
  every last row/.style={after row=\bottomrule},
]{plots/data/pgf/physical-ml2-static-jct.csv}
\end{table}

%% file: plots/fig-eval-straggler.tex
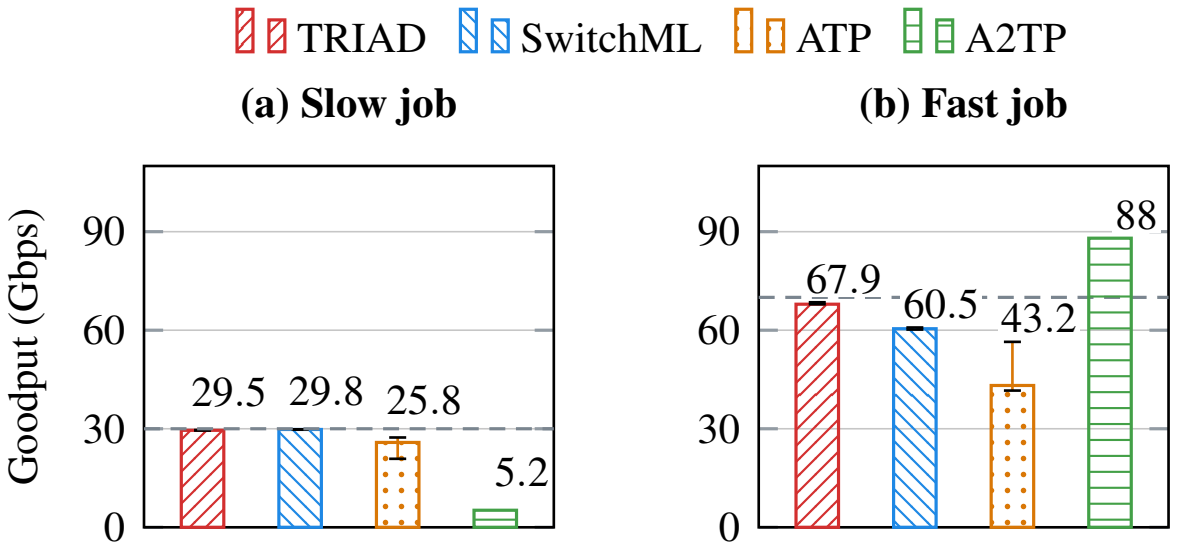
\begin{figure}[t]
\centering
\pgfplotstableread[col sep=comma]{plots/data/pgf/physical-straggler-presentation.csv}\stragglerdata
% Draw ranges only for rows with reported per-run extrema.
\begin{tikzpicture}
\begin{groupplot}[
  group style={group size=2 by 1,horizontal sep=0.16\linewidth},
  arbor axis,arbor panel,ybar,/pgf/bar width=8pt,
  scale only axis,width=0.32\linewidth,height=68pt,
  xmin=-0.6,xmax=3.6,ymin=0,ymax=110,
  xtick=\empty,ytick={0,30,60,90},
]
\nextgroupplot[
  title={(a) Slow job},ylabel={Goodput (Gbps)},
  legend to name=stragglerlegend,legend columns=0,
]
\addlegendimage{m0bar}\addlegendentry{\sysname}
\addlegendimage{m1bar}\addlegendentry{SwitchML}
\addlegendimage{m2bar}\addlegendentry{ATP}
\addlegendimage{m3bar}\addlegendentry{A2TP}
\pgfplotsinvokeforeach{0,1,2,3}{
\ifnum#1<3
\addplot[m#1bar,bar shift=0pt,forget plot,
      error bars/.cd,y dir=both,y explicit]
      table[x expr=\coordindex,y=slow,
        restrict expr to domain={\coordindex}{#1:#1},
        y error minus expr=\thisrow{slow}-\thisrow{slowMin},
        y error plus expr=\thisrow{slowMax}-\thisrow{slow}]{\stragglerdata};
\else
\addplot[m#1bar,bar shift=0pt,forget plot]
      table[x expr=\coordindex,y=slow,
        restrict expr to domain={\coordindex}{#1:#1}]{\stragglerdata};
\fi
}
\addplot[only marks,mark=none,forget plot,point meta=explicit,
  nodes near coords={\pgfmathprintnumber[fixed,precision=1]{\pgfplotspointmeta}},
  every node near coord/.append style={font=\footnotesize,anchor=south}]
  table[x expr=\coordindex,y expr=\thisrow{slowMax}+1,meta=slow]{\stragglerdata};
\addplot[sharp plot,sp ref line,forget plot] coordinates {(-0.6,30) (3.6,30)};

\nextgroupplot[title={(b) Fast job}]
\addplot[sharp plot,sp ref line,forget plot] coordinates {(-0.6,70) (3.6,70)};
\pgfplotsinvokeforeach{0,1,2,3}{
\ifnum#1<3
\addplot[m#1bar,bar shift=0pt,forget plot,
      error bars/.cd,y dir=both,y explicit]
      table[x expr=\coordindex,y=fast,
        restrict expr to domain={\coordindex}{#1:#1},
        y error minus expr=\thisrow{fast}-\thisrow{fastMin},
        y error plus expr=\thisrow{fastMax}-\thisrow{fast}]{\stragglerdata};
\else
\addplot[m#1bar,bar shift=0pt,forget plot]
      table[x expr=\coordindex,y=fast,
        restrict expr to domain={\coordindex}{#1:#1}]{\stragglerdata};
\fi
}
\addplot[only marks,mark=none,forget plot,point meta=explicit,
  nodes near coords={\pgfmathprintnumber[fixed,precision=1]{\pgfplotspointmeta}},
  every node near coord/.append style={font=\footnotesize,anchor=south,
    fill=white,inner sep=0.6pt}]
  table[x expr=\coordindex,y expr=\thisrow{fastMax}+1,meta=fast]{\stragglerdata};
\end{groupplot}
\node[anchor=south,yshift=13pt]
  at ($(group c1r1.north west)!0.5!(group c2r1.north east)$)
  {\pgfplotslegendfromname{stragglerlegend}};
\end{tikzpicture}
\caption{[Testbed] Goodput of fast and slow jobs.}
\label{fig:eval-straggler}
\end{figure}

%% file: plots/fig-eval-population.tex
\begin{figure}[t]
\centering
% Author-provided three-run means, in percent; totalJobs is configured J.
\begin{tikzpicture}
\begin{axis}[
  arbor axis,
  scale only axis,width=0.64\linewidth,height=66pt,
  xmode=log,log basis x=2,xmin=28,xmax=290,
  xtick={32,64,128,192,256},xticklabels={32,64,128,192,256},
  ymin=0,ymax=105,ytick={0,20,40,60,80,100},
  xlabel={Configured jobs $J$},ylabel={Goodput (\%)},
  legend style={at={(0.5,1.03)},anchor=south,legend columns=4,
    /tikz/every even column/.append style={column sep=5pt}},
]
\addplot[sp bound line,forget plot] coordinates {(32,100) (256,100)};
\addplot[m0line]
  table[col sep=comma,x=totalJobs,y=arbor]
    {plots/data/pgf/g5-single-switch64-400g-population-20260914.csv};
\addlegendentry{\sysname}
\addplot[m1line]
  table[col sep=comma,x=totalJobs,y=switchml]
    {plots/data/pgf/g5-single-switch64-400g-population-20260914.csv};
\addlegendentry{SwitchML}
\addplot[m2line]
  table[col sep=comma,x=totalJobs,y=atp]
    {plots/data/pgf/g5-single-switch64-400g-population-20260914.csv};
\addlegendentry{ATP}
\addplot[m3line]
  table[col sep=comma,x=totalJobs,y=a2tp]
    {plots/data/pgf/g5-single-switch64-400g-population-20260914.csv};
\addlegendentry{A2TP}
\end{axis}
\end{tikzpicture}
% Match the visible x-label-to-caption gap of the neighboring panels.
\captionsetup{skip=2pt}
\caption{[Simulation] Job scaling with fixed memory.}
\label{fig:eval-population}
\end{figure}
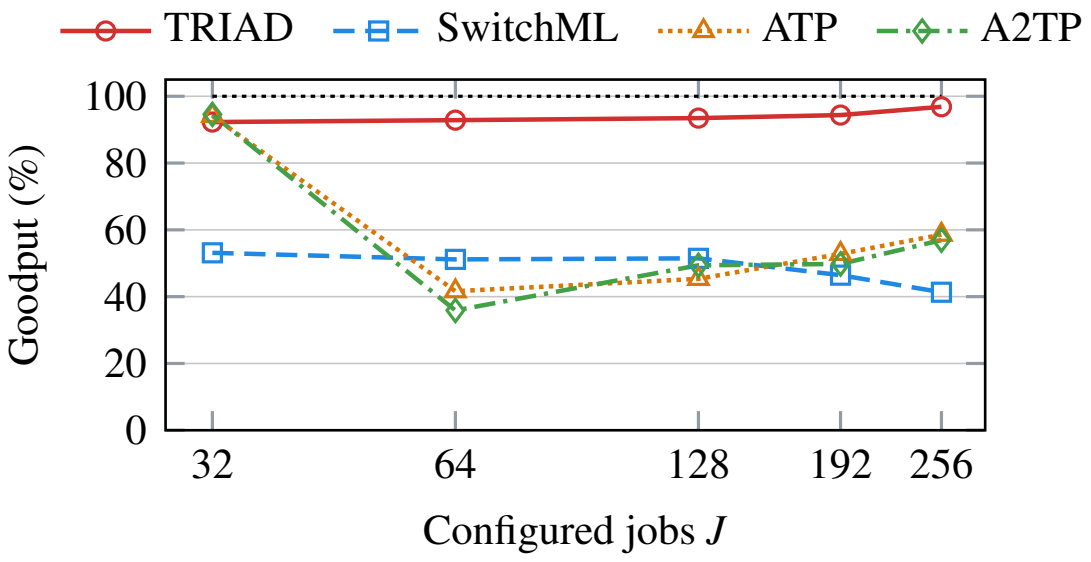

%% file: plots/fig-eval-cc-topology.tex
\begin{figure}[t]
\centering
% Preserve the topology; highlighted paths assume queueing has not changed the slowest branches.
\begin{tikzpicture}[
  x=1cm,y=0.85cm,font=\fontsize{8}{9}\selectfont,
  >={Latex[length=1.05mm,width=0.8mm]},
  sw/.style={draw=spInk!65,fill=white,line width=0.45pt,
    minimum width=4.8mm,minimum height=3.5mm,inner sep=0.8pt},
  host/.style={circle,minimum size=4.5mm,inner sep=0.5pt,line width=0.45pt},
  redhost/.style={host,draw=spRed,fill=white},
  bluehost/.style={host,draw=spBlue,fill=white},
  redpath/.style={->,draw=spRed,line width=0.8pt},
  bluepath/.style={->,draw=spBlue,line width=0.8pt,
    dash pattern=on 2.7pt off 1.6pt},
  otherpath/.style={->,draw=spLine,line width=0.45pt}
]
\draw[redpath] (0.85,2.50) -- (1.35,2.50);
\node[anchor=west,inner sep=1pt] at (1.45,2.50) {Group 1};
\draw[bluepath] (3.65,2.50) -- (4.15,2.50);
\node[anchor=west,inner sep=1pt] at (4.25,2.50) {Group 2};

\node[sw] (A1) at (1.7375,2.00) {$A_1$};
\node[sw] (A2) at (4.5125,2.00) {$A_2$};
\node[sw] (B1) at (0.35,1.35) {$B_1$};
\node[sw] (B2) at (3.125,1.35) {$B_2$};
\node[sw] (B3) at (5.90,1.35) {$B_3$};
\node[sw] (C1) at (0.35,0.70) {$C_1$};
\node[sw] (C2) at (2.20,0.70) {$C_2$};
\node[sw] (C3) at (4.05,0.70) {$C_3$};
\node[sw] (C4) at (5.90,0.70) {$C_4$};

\node[redhost] (H1) at (0.35,0) {$H_1$};
\node[redhost] (H2) at (1.78,0) {$H_2$};
\node[redhost,line width=0.85pt,fill=spRed!10] (H3) at (2.62,0) {$H_3$};
\node[redhost] (H4) at (3.63,0) {$H_4$};
\node[bluehost] (H5) at (4.47,0) {$H_5$};
\node[bluehost] (H6) at (5.06,0) {$H_6$};
\node[bluehost,line width=0.85pt,fill=spBlue!10] (H7) at (5.90,0) {$H_7$};
\node[bluehost] (H8) at (6.74,0) {$H_8$};

\draw[otherpath] (H2) -- (C2);
\draw[otherpath] (H4) -- (C3);
\draw[otherpath] (H6) -- (C4);
\draw[otherpath] (H8) -- (C4);
\draw[redpath] (H1) -- (C1);
\draw[redpath] (C1) -- (B1);
\draw[redpath] (B1) -- (A1);
\draw[redpath] (A1) -- (B2);
\draw[redpath] (B2) -- (C2);
\draw[redpath] (C2) -- (H3);
\draw[bluepath] (H5) -- (C3);
\draw[bluepath] (B2) -- (A2);
\draw[bluepath] (A2) -- (B3);
\draw[bluepath] (B3) -- (C4);
\draw[bluepath] (C4) -- (H7);
\draw[->,draw=spOrange!80!black,line width=1.05pt]
  (C3) -- node[left=1.4pt,inner sep=1pt,text=spOrange!80!black] {$E$} (B2);

\node[inner sep=0pt,text=spRed] at (2.62,-0.42) {Group 1 root};
\node[inner sep=0pt,text=spBlue] at (5.90,-0.42) {Group 2 root};
\end{tikzpicture}
\caption{[Simulation] Topology with asymmetric paths.}
\label{fig:eval-cc-topology}
\end{figure}
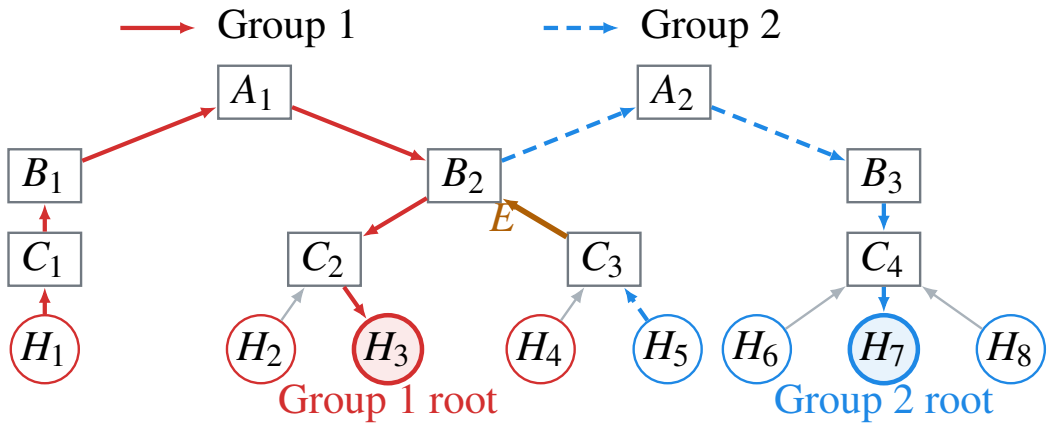

%% file: plots/fig-eval-cc-slack-goodput.tex
\begin{figure}[t]
\centering
\begin{tikzpicture}
\begin{axis}[
  arbor axis,axis on top,scale only axis,
  width=0.64\linewidth,height=60pt,
  xmin=-0.6,xmax=26,ymin=80,ymax=102,
  xtick={0,5,10,15,20,25},ytick={80,85,90,95,100},
  xlabel={Queueing delay at $E$ (\textmu s)},
  ylabel={Goodput / baseline (\%)},
  legend style={at={(0.5,1.03)},anchor=south,legend columns=2,
    /tikz/every even column/.append style={column sep=3pt}},
  unbounded coords=discard,filter discard warning=false,
]
\addplot[m0line,mark size=1.8pt,
  x filter/.code={
  \edef\rowroot{\thisrow{root}}\def\keeproot{h3}
  \ifx\rowroot\keeproot\else\def\pgfmathresult{nan}\fi
  }]
  table[col sep=comma,x=measuredQueueMedianUs,y=retainedPct]
    {plots/data/pgf/cc-slack-goodput-20260916.csv};
\addlegendentry{With slack}
\addplot[m2line,mark size=2pt,
  x filter/.code={
  \edef\rowroot{\thisrow{root}}\def\keeproot{h1}
  \ifx\rowroot\keeproot\else\def\pgfmathresult{nan}\fi
  }]
  table[col sep=comma,x=measuredQueueMedianUs,y=retainedPct]
    {plots/data/pgf/cc-slack-goodput-20260916.csv};
\addlegendentry{No slack}
\draw[sp bound line] (axis cs:12.664,80) -- (axis cs:12.664,102);
\node[anchor=south west,font=\footnotesize,inner sep=1pt]
  at (axis cs:13.1,80.5) {$\Delta\approx12.7$~\textmu s};
\end{axis}
\end{tikzpicture}
\caption{[Simulation] Goodput under transient queueing.}
\label{fig:eval-cc-slack-goodput}
\end{figure}
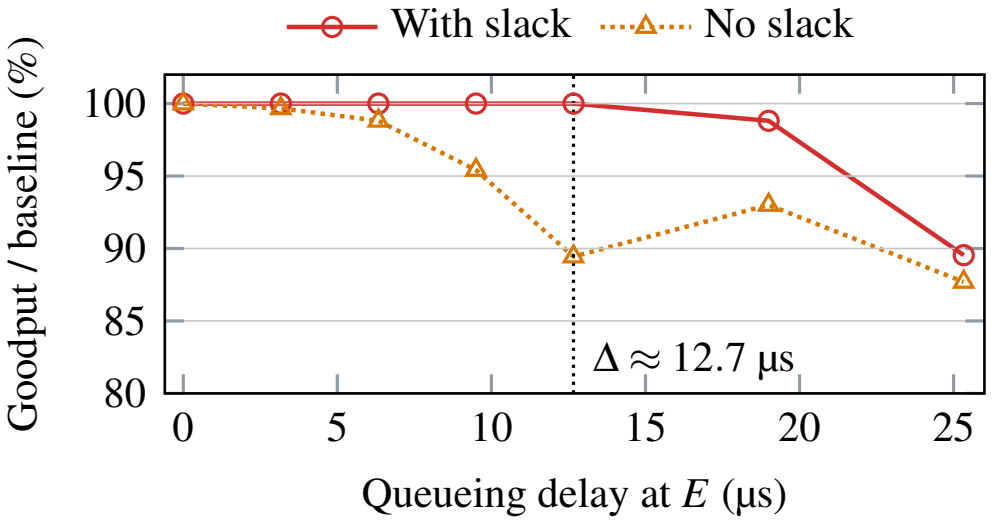

%% file: section/7-related.tex
\section{Related Work}
\label{sec:related}

% 在网集合通信系统。按聚合器分配粒度分两类(\cref{sec:problem})。作业级:SwitchML、
% NetReduce、SHARP、EPIC 在集合通信开始前为一个作业、连接或组预留一段连续的
% 聚合器区域,AIRP 保留同样的按作业预留、但允许控制器跨作业调整其大小。报文级:
% ATP、A2TP、PA-ATP、DSA 在每个报文自己的 RTT 内用去中心化哈希把报文绑定到
% 聚合器,冲突时回退到参数服务器。两类都把作业钉在一棵固定聚合树上,因此都未
% 解决 P1。P2:作业级的空闲预留无法出借,AIRP 只能通过慢于 RTT 数个数量级的
% 控制面重分配回收;报文级哈希在池子未满时就冲突,每次冲突都消耗回退带宽。P3:
% SwitchML/NetReduce/SHARP/ATP 不处理拖尾者,快 rank 持续注入;A2TP 节流拖尾
% 组但欠用带宽;PA-ATP 按进度在端侧调度发送;DSA 由高优先级张量抢占聚合器,
% 需要控制面定义优先级策略。\sysname 的区别在交换机内存协调维度:一份循环指针
% 分配器在带内、按 mPacket 逐个分配聚合器,不预留、不哈希、不需要控制器。
\parab{In-network collective systems.}
INC systems allocate memory over group lifetimes, individual collective
invocations, or packet exchanges~\cite{switchml,netreduce,sharp,epic,airp,atp,a2tp,paatp,dsa}.
\Cref{sec:problem} compares these allocation scopes and their route,
memory, and progress decisions.
\sysname coordinates switch memory with one cyclic pointer that binds
aggregators to new rounds in band (\cref{sec:coord-memory}). This
shared allocation order gives every group access to the pool as its
packets arrive, without per-job reservations, hash collisions, or
controller interaction.

% 原稿保留（本轮讨论前，供作者对照）：
% % 集合通信运行时。NCCL 与 Gloo 用 ring/tree/分层算法实现常用集合通信;MSCCL、
% % HiCCL、TACCL 进一步让编译器或用户组合发送、接收、规约与拷贝动作。这些系统
% % 决定数据如何分块、依赖如何调度,而底层传输仍然只接收点对点操作。\sysname
% % 不替换 collective schedule:TreeConnection 给 schedule 一个组级传输对象,六个
% % 原语只改变载荷嵌入方向。区别落在进度协调维度——root 发放的 credit 让整组
% % 进度由最慢的 leaf 决定,而点对点传输中每个连接各自推进。
% \parab{Collective communication runtimes.}
% NCCL~\cite{nccl} and Gloo~\cite{gloo} implement collectives with ring,
% tree, and hierarchical algorithms; MSCCL~\cite{msccl}, HiCCL~\cite{hiccl},
% and TACCL~\cite{taccl} let a compiler or the user compose send, receive,
% reduce, and copy steps. These systems decide how data is chunked and how
% dependencies are scheduled, while the transport underneath still executes
% independent point-to-point operations. \sysname does not replace the
% collective schedule; a TreeConnection gives the schedule a group-level
% transport object, and the six primitives only change where the payload is
% embedded (\cref{chap:design}). The difference lies in progress
% coordination: a root-paced credit bounds the progress of the whole group by
% its slowest leaf (\cref{sec:coord-progress}).
% 本轮修改：同步六原语概述，保留章节写法。
% 集合通信运行时。NCCL 与 Gloo 用 ring/tree/分层算法实现常用集合通信;MSCCL、
% HiCCL、TACCL 进一步让编译器或用户组合发送、接收、规约与拷贝动作。这些系统
% 决定数据如何分块、依赖如何调度,而底层传输仍然只接收点对点操作。\sysname
% 不替换 collective schedule:TreeConnection 给 schedule 一个组级传输对象,六个
% 原语只改变载荷嵌入方向。区别落在进度协调维度——root 发放的 credit 让整组
% 进度由最慢的 leaf 决定,而点对点传输中每个连接各自推进。
\parab{Collective communication runtimes.}
NCCL~\cite{nccl} and Gloo~\cite{gloo} implement ring, tree, and
hierarchical collectives; MSCCLang~\cite{msccl}, HiCCL~\cite{hiccl}, and
TACCL~\cite{taccl} compose send, receive, reduce, and copy steps. They
schedule chunks and dependencies over point-to-point transports.
\sysname gives these schedules a group-level transport object.
Root-driven transmission on a TreeConnection authorizes all leaves for the same
round, and group completions feed the root's CC policy
(\cref{sec:coord-progress}).

% Receiver-driven 传输与拥塞控制。Homa、NDP、ExpressPass 由接收端发放
% grant/credit 限制单个发送端注入。\sysname 也把发送许可放在接收端(root),但
% 一个 mPacket 同时授权全部 leaves 对一个 PSN 各发一份 rPacket,并携带
% 路径与逐级聚合器索引;单播 grant 不需要维持这些组内一致性。DCTCP、DCQCN、
% HPCC、TIMELY、Swift、Oscar 用 ECN、INT 或时延调节单条流。\sysname 不固定
% 控制律,只改变反馈的聚合范围:时延类读整组完成时间,ECN 类读各分支 CE 的
% OR,两者都只作用于 root 的 rate/window 两道门。区别在进度与路径协调:
% 一份反馈覆盖一棵 TreeChannel 上的整组 fan-in,而不是一条流。
\parab{Receiver-driven transport and congestion control.}
Homa~\cite{homa}, NDP~\cite{ndp}, and ExpressPass~\cite{expresspass} use
receiver-issued grants to bound one sender's injection. In \sysname, one
mPacket authorizes all leaves for one round; its TreeChannel and locally
assigned indices bind each reply to the chosen tree and the aggregators
along its branch. For individual flows, DCTCP~\cite{dctcp} and
DCQCN~\cite{dcqcn} use ECN, HPCC~\cite{hpcc} uses INT, and
TIMELY~\cite{timely}, Swift~\cite{swift}, and OSCAR~\cite{oscar} use delay
feedback. \sysname supplies RTT samples and merged branch CE marks
to the root's per-TreeChannel CC
interface (\cref{sec:coord-multipath}).

% 多路径传输。ECMP 按流哈希;CONGA、Hermes、Presto、LetFlow 按网络状态在
% flowlet 或报文粒度切换路径;Themis 用确定性 PSN–path 映射在商用 RNIC 上做
% packet spraying;MRC 定义每连接的 EV 集合并逐报文轮转。它们的调度对象都是
% 单个单播报文或流。在网 fan-in 多一条正确性条件:同一 PSN 的全部输入
% 必须走同一棵树并命中同一聚合器。\sysname 的区别在路径协调维度:root 为每个
% mPacket 选一条 TreeChannel,组播把选择复制给全部 leaves,rPacket 原路返回;
% 每条 TreeChannel 各自维护门,整组完成事件按树更新,后续 PSN 只在当前允许
% 发放的树间分配。
\parab{Multipath transport.}
ECMP~\cite{ecmp} hashes flows onto paths; CONGA~\cite{conga},
Hermes~\cite{hermes}, Presto~\cite{presto}, and LetFlow~\cite{letflow}
switch paths at flowlet or packet granularity based on network state;
Themis~\cite{themis} sprays packets over commodity RNICs with a
deterministic PSN-to-path mapping; MRC~\cite{mrc,mrcsrv6} defines a
per-connection set of entropy values and rotates them per packet.
In-network fan-in requires a round's contributions to follow one tree and
to agree on the local aggregator at each common aggregation node.
\sysname's root selects the TreeChannel; multicast carries that choice
and the indices assigned at each node to the leaves
(\cref{sec:coord-multipath}). Per-channel completion feedback guides
subsequent credit issuance.

%% file: section/8-conclusion.tex
\section{Conclusion}
\label{sec:conclusion}

\sysname makes in-network collectives a group transport whose packets
coordinate routes, switch memory, and progress. Placing decisions at roots
and aggregation nodes enables dynamic tree selection and shared-state
saturation at packet speed. The \sysname prototype on a Tofino and FPGA testbed shows 
a high bandwidth saturation with less CPU usage when running collectives, and an obvious JCT reduction in DDP and FSDP.

% The testbed reaches the 95-Gbps AllReduce target
% with 75\% fewer lcores in the tested symmetric configurations, reduces
% mean DDP job flow time by 5.6--51.1\% against the fastest per-configuration
% baseline, and reduces mean FSDP2 job flow time by 17.8--52.6\% against NCCL.
% BEGIN DUAL-WITNESS-20260913-010
% 原稿保留：结论中的人口实验预算同步为 AllReduce 稳态基准。
% With a fixed port-based capacity budget, the population study retains
% END DUAL-WITNESS-20260913-010
% BEGIN G5-SINGLE-SWITCH-20260914-011
% 原稿保留：结论同步新人口实验结果。
% With a fixed AllReduce steady-state budget, the population study retains
% \TBD{xx}\% of the per-job reference as communicating jobs per domain grow
% eightfold.
% END G5-SINGLE-SWITCH-20260914-011
With a fixed 10.625-MiB aggregation pool, the memory-allocation study retains
92.3--96.8\% of the per-job NIC-share reference as the configured
job count grows from 32 to 256.

%% file: section/9-appendix.tex
% Supplementary capacity analysis and evaluation.
\appendix

% Keep appendix hyperlink anchors distinct from the main sections.
\renewcommand{\theHsection}{app.\Alph{section}}
\renewcommand{\theHsubsection}{\theHsection.\arabic{subsection}}
\renewcommand{\theHsubsubsection}{\theHsubsection.\arabic{subsubsection}}

\input{section/A-capacity}
\input{section/B-eval}

%% file: section/A-capacity.tex
\section{Memory Budget}
\label{app:capacity}

The notation used below is defined in \cref{tab:memory-symbols}.

\subsection{Fluid-Model Budgets}
\label{app:capacity-fluid}

\parab{Simulated job-count sweep.}
In \cref{sec:eval-population}, 64 NICs form 16 sets of four.
Each job uses all four 400-Gbps NICs in one set. The combined AllReduce
throughput of jobs sharing a set is limited to 400~Gbps.
We use $P=8~\mathrm{KiB}$ and a common holding-time bound
$H\approx13.9$~\textmu s, estimated from RTT measurements across the
evaluated systems. With 400~Gbps equal to $50\times10^9$ bytes/s,
the fluid budget in \cref{sec:memory-requirement} gives
\begin{equation}
    \begin{aligned}
        A &= 16\left\lceil\frac{50\times10^9 H}{P}\right\rceil
            =16\times85=1{,}360,\\
        M &= AP=10.625~\mathrm{MiB}.
    \end{aligned}
    \label{eq:eval-memory-budget}
\end{equation}
The resulting pool is shared by all jobs and remains fixed throughout
the job-count sweep.

\parab{Testbed memory sweep.}
The jobs in \cref{fig:eval-phys-state} share one set of four 100-Gbps
NICs, with $P=8~\mathrm{KiB}$ per aggregator. From measured RTTs, we
estimate p99 holding times of 31.39, 32.49, 28.25, and 40.47~\textmu s
for \sysname, ATP, A2TP, and SwitchML, respectively. The largest value,
$H=40.47$~\textmu s, gives a common reference of 62 aggregators.
To provide headroom for bursts in allocation and packet transmission,
we double this fluid reference to 124 aggregators and round up to the
next power of two, giving the default pool of 128 aggregators.

\parab{Simulated memory sweep.}
\Cref{fig:app-mem-sweep} uses the same 400-Gbps ports, $P=8~\mathrm{KiB}$,
and $H\approx13.9$~\textmu s as the job-count sweep. For $J=8,16,24$,
there are 4, 8, and 12 active four-NIC sets, giving fluid
budgets of 2.66, 5.31, and 7.97~MiB, respectively.

\subsection{Packet-Level Extension}
\label{app:capacity-packets}

We extend the steady fluid memory budget in \cref{sec:memory-requirement}
to account for bursts in aggregator allocation and packet transmission.

Consider the five data primitives at one switch, with $P$ payload bytes
per packet. Each aggregator allocation is followed within the aggregator
holding time $H$ by a distinct outgoing data packet: an aggregate for Reduce, ReduceScatter,
or AllReduce, or one multicast copy for Broadcast or AllGather.
From the outgoing packets generated by each allocation, we select one
packet and record its physical output port. We then count the selected
packets and the distinct ports that carry them.

We count all allocations during $[t,t+H)$.
The selected packets must finish transmission during $[t,t+2H)$.
The combined bandwidth of the selected ports bounds
how many packets can finish in this window. For equal-rate ports,
this gives
\begin{equation}
    \text{allocations}
    \le\text{port count}\cdot
    \left\lceil\frac{2H\cdot\text{port rate}}{P}\right\rceil.
    \label{eq:packet-allocation-bound}
\end{equation}
Port rate is measured in bytes/s. For normal rounds, $H$ can be
bounded and estimated using the RTT upper bound $R$.
In the steady fluid model, using constant average rates reduces the
time-window factor in the budget from $2H$ to $H$.

%% file: section/B-eval.tex
\section{Additional Evaluation Details}
\label{app:eval}

For each experiment, we tune each system's protocol parameters and use
the best-performing settings found. Tuned parameters include
\sysname's CC target and credit-window limit, ATP's send-window limit,
A2TP's link-window limit and collision threshold, and recovery timeouts
for all four systems. We also tune DCQCN for the RDMA paths used by
NCCL and pipeline-parallel communication in the training experiments.

\subsection{Implementation Details}
\label{app:eval-baselines}

The 80-bit fixed header contains the version, packet type, control flags,
transmission ID, two 24-bit offsets, and data type.
Each aggregation level adds a 16-bit aggregator index
and an 8-bit fan-in field, giving 10 fixed bytes plus 3 bytes per level.
The number of levels is set by the topology. The UDP destination port
encodes the connection and TreeChannel.

\Cref{tab:app-resources} reports LUT, FF, BRAM, and URAM usage of the
routed FPGA protocol cores, excluding shared platform logic;
parentheses give device shares. A2TP reuses the ATP FPGA image for
aggregation, while its Tofino pipeline maintains per-aggregator metadata
and generates aggregator-congestion (Col) feedback.

\input{plots/tab-app-resources.tex}

\subsection{Primitive and Topology Extensions}
\label{app:eval-primitives}

\parab{Testbed primitive matrix.}
\Cref{tab:app-primitives} reports median goodput from five runs per
configuration, using four ranks and 128 aggregators, with two lcores
per endpoint for \sysname and eight per endpoint for the
AllReduce baselines. An additional \sysname Reduce configuration
increases only the root's allocation to four lcores. This raises
64-MiB Reduce goodput from 86.6 to 97.9~Gbps, although improvements
are not consistent across smaller inputs. AllGather goodput counts the data each rank
receives from the other three ranks; ReduceScatter goodput counts the
three result shards each rank contributes to other ranks.

The CPU sweep in \cref{fig:eval-pollers} uses 8-KiB payloads and
reports medians and full ranges over 5 runs.

\input{plots/tab-app-primitives.tex}

\parab{Two-tier testbed.}
We measure the goodput of all five data primitives on the two-tier
testbed in \cref{sec:impl-testbed}. One four-rank job uses 64-MiB inputs,
two lcores per endpoint, and dynamic selection between two TreeChannels.
\Cref{tab:app-ml2} reports medians of five runs per primitive,
with utilization relative to the 40-Gbps host rate.

\input{plots/tab-app-ml2.tex}

\parab{Topology depth.}
\label{app:eval-depth}
We use simulation to evaluate collective throughput on deeper network
topologies. \Cref{fig:app-depth} compares single-job goodput and aggregate
goodput across eight jobs on one-, two-, and three-tier networks.
The depth comparison fixes 128 endpoints, 200-Gbps links,
16 ranks per job, and 64-MiB AllReduce.
All INC models use 12~MiB at each aggregation-capable node.
\sysname and SwitchML aggregate hierarchically; \sysname has four
candidate trees, while SwitchML uses a balanced static assignment.
ATP and A2TP aggregate only at the ToR layer.
Bars report 5-run means with Student-$t$ 95\% confidence intervals.

\input{plots/fig-app-depth.tex}

With one job, \sysname reaches 97.9--98.6\% of the endpoint rate across
one, two, and three tiers, within 1.2\% of SwitchML.
The eight-job workload models a nominal 50\% communication duty cycle.
Each job alternates between computation and AllReduce, with computation
fixed at half the ideal duration of a full cycle. Four jobs start their
first collective at time zero; the other four start half a cycle later.
On two and three tiers, \sysname improves aggregate goodput over
SwitchML by 17.0\% and 15.6\%, respectively.

\subsection{Aggregation Memory}
\label{app:eval-capacity}

\parab{Testbed measurements.}
ATP collision rates in \cref{fig:motivation-hash-conflicts} count
collisions over aggregation attempts, using 4 ranks, 4 jobs,
51 pool sizes, and 5 runs per point.
The memory sweep in \cref{fig:eval-phys-state} reports 5-run
medians and full ranges; $A$ includes both SwitchML banks.
The handoff trace in \cref{fig:app-handoff} uses 1-ms bins with
10-run medians and interquartile ranges, aligned to the short job's
completion at $t=0$.

\parab{Controlled memory sweep.}
We extend the testbed memory sweep in \cref{sec:eval-multi} to larger
job counts in simulation. Active jobs use disjoint NICs to isolate
aggregation-state contention from contention on shared access links.
\Cref{fig:app-mem-sweep} uses the 64-NIC, 400-Gbps single-switch
configuration of \cref{sec:eval-population}, with $J=8,16,24$.
Each job has four ranks.
The shared-memory sweeps cover 1--8, 1--12, and 1--16~MiB for
$J=8,16,24$, respectively. Goodput is normalized to 400~Gbps.
Points are 3-run means; the horizontal dashed line marks 95\%.
The vertical markers show the fluid budgets in \cref{app:capacity-fluid}.

\input{plots/fig-app-mem-sweep.tex}

The first sampled budgets reaching 95\% are 2, 4, and 5~MiB for
\sysname at $J=8,16,24$. ATP and A2TP reach the same target at 3, 5,
and 8~MiB, while SwitchML reaches it at 5, 10, and 16~MiB.

\parab{Temporary communication pause.}
We simulate a job pause to test whether ongoing jobs can reuse the
paused job's aggregation capacity. Disjoint NICs isolate state reuse
from the shared-link effects in the testbed completion experiment
(\cref{fig:app-handoff}). Three eight-rank jobs share a 608-KiB pool
at the root, deliberately kept small to test state reuse under
contention. One job pauses for 250~ms during a sequence of AllReduces.
\Cref{fig:app-leave} shows the goodput of the other two jobs. During
the pause, \sysname reaches 99.5~Gbps, while the baselines remain below
line rate. Goodput falls again when the paused job resumes and all
three jobs compete for the pool.
The shaded interval spans the pause from 0 to 250~ms. Goodput is
normalized to 100~Gbps; each 50-ms bin shows the mean and full
range over 3 runs.

\input{plots/fig-app-leave.tex}

We also test sensitivity to job start times with eight jobs and 4~MiB
of aggregation memory at the spine (\cref{tab:app-phase}). \sysname and SwitchML
deliver identical goodput across all seven schedules; ATP and A2TP
vary by up to 11.4\% and 5.5\% from their respective means.
The random range covers 5 schedules. Max dev. is the largest
relative deviation from each system's mean over all 7 schedules.

\input{plots/tab-app-phase.tex}

\subsection{TreeChannel Selection}
\label{app:eval-multipath}

\parab{Testbed measurements.}
The traffic-share and goodput traces in \cref{fig:eval-tree-timeline}
are 500-ms-bin medians from separate sets of 5 runs under the same
nominal limit schedule. Traffic share uses internal-link bytes;
endpoint goodput is normalized to 40~Gbps.
\Cref{tab:eval-tree-selection} reports median JCT over 5 runs,
excluding 2 warm-up AllReduces.

\parab{Simulation policies.}
These simulations extend \cref{sec:eval-route} to more candidate TreeChannels
and competing jobs. All policies use \sysname with the same Swift
settings and differ only in how PSNs are assigned to TreeChannels.
Uniform preassigns consecutive PSNs to the candidates in round-robin
order, giving each TreeChannel an equal share. Best static uses prior knowledge
of the traffic pattern to select its weighted round-robin ratios.
The ratios remain fixed throughout the run.
Both fixed policies keep independent queues for each TreeChannel.
A blocked TreeChannel does not stop the others, but its assigned
PSNs remain queued there. 
Dynamic selects TreeChannels using \sysname's route coordination mechanism.

\parab{Fixed bandwidth.}
We test whether Dynamic approaches Best static without
knowing each TreeChannel's available bandwidth in advance.
The two-tier topology has 32 ToRs and 8 root switches, with
200-Gbps links. A 16-rank job spans 16 ToRs and runs 4 consecutive
256-MiB AllReduces over 4 candidate TreeChannels, starting each
collective as soon as the previous one completes.
We reduce 1 TreeChannel's available bandwidth or limit up to
3 TreeChannels to 10\% of line rate.

Goodput is the collective's logical data size divided by its full
completion time, averaged over the 4 collectives and normalized to
the 200-Gbps host rate. With Uniform,
faster TreeChannels can finish their fixed shares early and remain
idle until the slower TreeChannels finish. This waiting time is
included in the measured duration and lowers average goodput.

With at least 1 full-speed TreeChannel, Dynamic stays within 2.1~Gbps of
Best static (\cref{fig:app-residual}). When 1 TreeChannel is limited to 10\% of line rate,
Dynamic delivers 188.8~Gbps versus 61.3~Gbps for Uniform.

\input{plots/fig-app-residual.tex}

\parab{Changing bandwidth.}
The job runs 8 consecutive 256-MiB AllReduces while we shift a
20-Gbps limit to the next candidate every 12.8~ms, restoring the
previous TreeChannel to 200~Gbps. Goodput is measured from completed
logical bytes over the full 51.2-ms sequence.
Dynamic obtains 95.0\% of the available bandwidth, compared with
77.3\% for both Uniform and Best static, and recovers in
100--137.5~\textmu s (\cref{fig:app-rotation}).
The plots show cumulative completed data and 100-\textmu s goodput
windows; the dotted reference is 200~Gbps. Uniform and Best static
coincide.

\input{plots/fig-app-rotation.tex}

\parab{Overlapping candidate TreeChannels.}
We test whether independent TreeChannel selection avoids contention between
4 jobs, each with 2 candidate TreeChannels. In the disjoint case, jobs
use different TreeChannels. With avoidable overlap, each job can choose a
shared TreeChannel or a private one. With unavoidable overlap, all 4 jobs
are restricted to the same 2 TreeChannels (\cref{tab:app-tree-overlap}).
Goodput is normalized to 800~Gbps for Disjoint/Avoidable and
400~Gbps for Unavoidable;
For avoidable overlap, Dynamic reaches 96.4\% of the bandwidth limit
versus 46.1\% for Uniform.

\input{plots/tab-app-tree-overlap.tex}

To test bandwidth reuse when a job pauses communication, we use 3
jobs: $A$ can use only TreeChannel~0, $C$ only TreeChannel~1, and $B$ either.
$A$ and $B$ communicate continuously; $C$ alternates computation and
communication. When $C$ computes, $B$ moves traffic to TreeChannel~1, freeing
bandwidth on TreeChannel~0 for $A$ (\cref{fig:app-overlap}).
$C$ communicates for half of each cycle; shading marks its compute
phases. The 3 paired runs agree.

\input{plots/fig-app-overlap.tex}

\subsection{Progress Coordination}
\label{app:eval-progress}

\Cref{fig:eval-straggler} reports median testbed goodputs, with
whiskers spanning the available run ranges.

\parab{Heterogeneous groups in a small pool.}
\label{app:eval-heterogeneous}
This simulation complements \cref{sec:eval-progress} by testing whether
jobs with different link rates can each approach their bandwidth limit
when competing only for aggregation state.
Two four-rank jobs with disjoint NICs share 16 aggregators on a star topology.
One worker uplink of job A is capped at 50~Gbps; the other links are
100~Gbps. Both jobs use the same Swift settings and a 64-MiB
AllReduce. Across 24 startup offsets, mean goodputs over their common
communication window are 49.6 and 99.1~Gbps, with 95\% confidence-interval
half-widths below 0.01~Gbps.
All four consecutive 1-ms windows exceed 95\% of each job's own link
limit, with no overwrite or repair.

% BEGIN LAYOUT-20260918-007
\input{plots/fig-app-branch-skew.tex}
% END LAYOUT-20260918-007
\parab{RDMA interference.}
This simulation extends \cref{sec:eval-progress} to congestion on one
branch. We test whether RTT feedback keeps inputs closer together and
reduces aggregator demand. An eight-rank job uses one fixed tree with
sufficient aggregators per switch to ensure memory capacity does not limit
throughput. A competing RDMA flow uses separate endpoints and shares
only one 200-Gbps uplink with the job. We vary its sending-rate cap
from 0 to 150~Gbps and compare fixed-rate sending, group ECN, and
Swift's RTT feedback. At the 150-Gbps cap, RTT feedback reduces the
required aggregator count by 58\% relative to fixed-rate sending
(\cref{fig:app-branch-skew}).
Input arrival skew is the interval between a round's first and last
inputs at the root switch. The plots show p99 skew and required
aggregator counts, with means and Student-$t$ 95\% confidence intervals
over 3 paired source leaves.

% BEGIN LAYOUT-20260918-007
% 原稿保留：\input{plots/fig-app-branch-skew.tex}（提前到 RDMA interference 段前，使 Fig.21 能留在引用所在页）
% END LAYOUT-20260918-007

% BEGIN LAYOUT-20260918-006
\input{plots/fig-app-cc-gate.tex}
% END LAYOUT-20260918-006
\subsection{Congestion Control}
\label{app:eval-cc}

\parab{Controller response.}
To complement the steady-state utilization in \cref{sec:eval-cc},
\cref{fig:app-cc-gate} shows how each controller adjusts its sending
rate during the 200/100/200-Gbps link-rate change.
The CC rate converts the root's pacing and window settings into a
sending-rate estimate using the measured RTT; goodput measures the
actual completed data.
Goodput uses 200-\textmu s windows; shading marks the 100-Gbps
phase. Swift, OSCAR, and TIMELY use 1 deterministic run each;
group ECN uses 20 runs with Student-$t$ 95\% confidence intervals.

% BEGIN LAYOUT-20260918-006
% 原稿保留：\input{plots/fig-app-cc-gate.tex}（figure* 提前到 B.6 标题前，缩短与引用的距离）
% END LAYOUT-20260918-006

\parab{Branch slack.}
The goodput experiment in \cref{fig:eval-cc-slack-goodput} uses a
64-\textmu s queueing pulse at $E$. Goodput covers the 1-ms window
starting with the pulse and is normalized to each root's undisturbed
baseline. Each point is 1 deterministic run; the horizontal axis
uses median queueing delay, and the vertical line marks branch slack.

We verify the RTT prediction in \cref{sec:coord-multipath} using short
queue pulses and the two group~1 root placements in
\cref{sec:eval-cc}.
Across 14 measurements, the predicted RTT increases agree with the
measured medians within 330~ns (\cref{fig:app-cc-slack}).
Markers show measured medians, dashed lines the predictions, and
shading the independently measured 12.7-\textmu s slack.

\input{plots/fig-app-cc-slack.tex}

\parab{Fairness.}
Highlighted paths in \cref{fig:eval-cc-topology} mark each group's
slowest branch before queueing changes the branch delays.
We deliberately choose an extreme asymmetric placement in
\cref{fig:eval-cc-topology} to expose a fairness limitation of RTT
feedback. In \emph{Unequal paths}, the branch through $E$ is shorter
for group~1 than for group~2. For the \emph{Equal paths} control, we
move only group~1's root from $H_3$ to $H_1$; group~2's root stays at
$H_7$. The branches through $E$ now have the same hop count and are
the longest branches of their groups.
Queueing on $E$ therefore increases both RTTs. All four controllers
then give group~1 about 50\% of the combined goodput
(\cref{tab:app-cc-asym}). For a realistic workload setting,
\cref{app:eval-training} evaluates LLM training on a regular Clos
topology.
The group ECN comparison uses 20 paired runs, with a maximum 95\%
confidence-interval half-width of 0.003 percentage points; the
other controllers are deterministic.

\input{plots/tab-app-cc-asym.tex}

\subsection{Recovery and Robustness}
\label{app:eval-reliability}

The random-loss experiments in \cref{sec:eval-recovery} use a
64-MiB AllReduce, Swift, and sufficient aggregation capacity.
Recovery and retransmission timeouts are both 10~ms, and loss is
injected in both link directions. The loss-free reference achieves
180.9~Gbps. The 95\% confidence intervals for mean goodput are
57.4--68.0~Gbps for host-facing link loss and 61.1--70.5~Gbps for
inter-switch link loss.

\Cref{tab:app-fault-coverage} details the targeted faults and the
collective primitives tested for each fault category. These cases
cover mPackets with and without payload, barrier messages, and
recovery triggers. Each configured injection fires once; the
simulator's protocol counters check for missing or duplicate commits.

\input{plots/tab-app-fault-coverage.tex}

\raggedbottom
\clubpenalty=10000
\subsection{Training Details}
\label{app:eval-training}

\parab{Testbed training.}
We benchmark BERT-Large training with DDP and FSDP2 on synthetic
inputs, using the masked language modeling (MLM) objective, FP32,
and SGD.

DDP uses a sequence length of 128 and a per-rank microbatch size of
one, with dropout disabled. Each step averages gradients across
37 AllReduce buckets totaling 1.341~GB.

FSDP2 shards parameters and gradients across four ranks.
We prefetch one layer ahead during both forward and backward passes
to overlap communication with computation.

Model and communicator initialization is excluded from timing.
Each configuration runs once.

\Cref{tab:app-ddp-arrival,tab:app-fsdp-flow} give the per-job DDP and
FSDP2 JCTs underlying \cref{fig:eval-training}.
Tuple entries follow job arrival order.

\input{plots/tab-app-ddp-arrival.tex}

\input{plots/tab-app-fsdp-flow.tex}

\parab{Simulated training setup.}
We simulate Llama~3.1 workloads with 8B, 70B, and 405B parameters.
The cluster has 2k GPUs in 256 eight-GPU nodes, connected by a
three-tier Clos with 64 ToRs, 16 leaf switches, and 8 spines.
Each ToR connects 32 GPUs through dedicated 400-Gbps links and
one leaf through eight 800-Gbps uplinks, giving 2:1 oversubscription.
Each leaf serves four ToRs and connects to each spine through four
800-Gbps links, with no further oversubscription.

All three workloads use BF16 parameters and activations, a per-rank
microbatch size of one, and activation recomputation. For the 70B and
405B workloads, tensor-parallel communication stays within each
eight-GPU node over NVLink, while pipeline stages communicate over RDMA.
Compute times come from an
H100 roofline model. The 8B and 70B studies simulate the computation
and communication dependency graphs directly. For 405B, we simulate
each job's single-layer and final communication phases, then compose
the 126-layer backward tail while preserving dependencies and resource
serialization. Both \sysname and NCCL use this method.
The 70B and 405B workloads use 8k-token sequences, 32 gradient-accumulation
microbatches, and a 1F1B pipeline schedule. Their \emph{backward tail}
is the selected computation and communication window in the final
microbatch.
The 8B and 405B FSDP comparisons omit ATP, SwitchML, and A2TP, which
do not support the required AllGather/ReduceScatter workflow.

\parab{8B FSDP phase windows.}
Each Llama-3.1-8B job uses FSDP across 128 GPUs and 4k-token sequences.
We vary the number of jobs from one to 16. The forward window covers
layer 15's computation and AllGather. The backward window covers
layers 15/14, with AllGather and ReduceScatter overlapping through
one-layer prefetching.
Each point uses 1 measured iteration.
NCCL-flat uses RDMA; NCCL-NVLink uses NVLink within each node and
RDMA between nodes.
\sysname performs FSDP AllGather and ReduceScatter entirely over
the scale-out network, without using NVLink.
At low job concurrency, NCCL benefits from intra-node NVLink with
little scale-out contention. As more jobs compete for scale-out
bandwidth, \sysname's phase duration grows less
(\cref{fig:app-fsdp-phase}). At 16 jobs, its
forward and backward speedups over NCCL-NVLink are $1.20\times$ and
$1.41\times$.

\input{plots/fig-app-fsdp-phase.tex}

\parab{70B scale-out AllReduce comparison.}
Llama-3.1-70B uses replicated data parallelism with FP32 gradient
AllReduce, TP8, and PP16. DP16, DP4, and DP2 correspond to 2k, 512,
and 256 GPUs per job. Only the scale-out AllReduce implementation
changes across systems.
Each job's timer starts when its last rank reaches the window's
entry barrier and stops when its last rank completes the window exit.

\sysname reduces the maximum per-job backward-tail duration by
13.9--26.7\% relative to the fastest baseline for each configuration
(\cref{tab:app-classic3d}).
Each configuration uses 1 measured iteration. Table columns identify
jobs $\times$ GPUs/job; underlined entries mark the fastest baseline.

\input{plots/tab-app-classic3d.tex}

\parab{405B multi-primitive tail.}
Llama-3.1-405B uses TP8, PP8, CP2, and DP16/4/2. FSDP uses
AllGather and ReduceScatter within each DP group. Context parallelism
adds ring exchanges of attention keys and values and gradient AllReduce.
Gradients use BF16 with FP32 reduction. We compare \sysname and NCCL
using the same five job configurations as the 70B study, covering
25\% and 100\% of the cluster's GPUs with different job counts.
For each job, the selected tail's dependency graph is released at
time zero with earlier dependencies satisfied. Its composed duration
ends when the last operation completes.

\sysname reduces the maximum per-job composed backward-tail duration
by 20.2--44.4\% relative to NCCL
(\cref{tab:app-fsdp405b}).

\input{plots/tab-app-fsdp405b.tex}

%% file: plots/tab-app-resources.tex
\begin{table*}[t]
\centering\small
\caption{[Testbed] FPGA protocol-core resources.}
\label{tab:app-resources}
\setlength{\tabcolsep}{7pt}
\begin{tabular}{lrrrr}
\toprule
System & LUT & FF & BRAM (36 Kib) & URAM \\
\midrule
\sysname & 77,761 (3.02\%) & 77,120 (1.50\%) & 368 (9.84\%) & 260 (13.51\%) \\
ATP/A2TP & 68,952 (2.68\%) & 60,160 (1.17\%) & 394 (10.53\%) & 228 (11.84\%) \\
SwitchML & 73,074 (2.84\%) & 62,937 (1.22\%) & 404 (10.80\%) & 456 (23.69\%) \\
\bottomrule
\end{tabular}
\end{table*}

%% file: plots/tab-app-primitives.tex
\begin{table*}[t]
\centering\footnotesize
\caption{[Testbed] Collective goodput by input size (Gbps).}
\label{tab:app-primitives}
\setlength{\tabcolsep}{3pt}
\renewcommand{\arraystretch}{0.95}
\begin{tabular}{@{}ll*{6}{S[table-format=2.2,round-mode=places,round-precision=2]}@{}}
\toprule
\multirow{2}{*}{Primitive} & \multirow{2}{*}{System} & \multicolumn{6}{c}{Input size} \\
\cmidrule(lr){3-8}
& & {64~KiB} & {256~KiB} & {1~MiB} & {4~MiB} & {16~MiB} & {64~MiB} \\
\midrule
\multirow{4}{*}{AllReduce}
& \sysname (2 lcores) & 7.489 & 23.622 & 50.890 & 77.749 & 90.359 & 97.217 \\
& ATP (8 lcores) & 7.547 & 22.067 & 46.491 & 76.570 & 92.040 & 96.537 \\
& SwitchML (8 lcores) & 7.853 & 24.655 & 52.394 & 72.131 & 91.774 & 96.429 \\
& A2TP (8 lcores) & 7.393 & 22.428 & 49.022 & 77.229 & 92.199 & 96.458 \\
\midrule
\multirow{2}{*}{Reduce}
& \sysname (2 lcores) & 10.303 & 28.479 & 57.202 & 73.295 & 85.109 & 86.592 \\
& \sysname (4 root lcores) & 9.005 & 28.804 & 60.418 & 85.205 & 95.155 & 97.869 \\
\midrule
Broadcast & \sysname (2 lcores) & 11.901 & 33.514 & 64.950 & 85.838 & 93.564 & 96.580 \\
\midrule
AllGather & \sysname (2 lcores) & 24.407 & 49.778 & 71.160 & 84.640 & 90.462 & 92.553 \\
\midrule
ReduceScatter & \sysname (2 lcores) & 22.642 & 50.775 & 79.816 & 93.166 & 97.189 & 98.283 \\
\bottomrule
\end{tabular}
\end{table*}

%% file: plots/tab-app-ml2.tex
\begin{table}[t]
\centering\footnotesize
\caption{[Testbed] Two-tier collective goodput.}
\label{tab:app-ml2}
\setlength{\tabcolsep}{3pt}
\renewcommand{\arraystretch}{0.95}
\begin{tabular}{lS[table-format=2.2,round-mode=places,round-precision=2]r}
\toprule
Primitive & {Goodput (Gbps)} & Util. \\
\midrule
% inlined from plots/data/pgf/physical-two-tier-presentation-body.tex
AllReduce & 37.726 & 94.3\% \\
Reduce & 36.811 & 92.0\% \\
Broadcast & 38.290 & 95.7\% \\
AllGather & 36.154 & 90.4\% \\
ReduceScatter & 38.694 & 96.7\% \\
\bottomrule
\end{tabular}
\end{table}

%% file: plots/fig-app-depth.tex
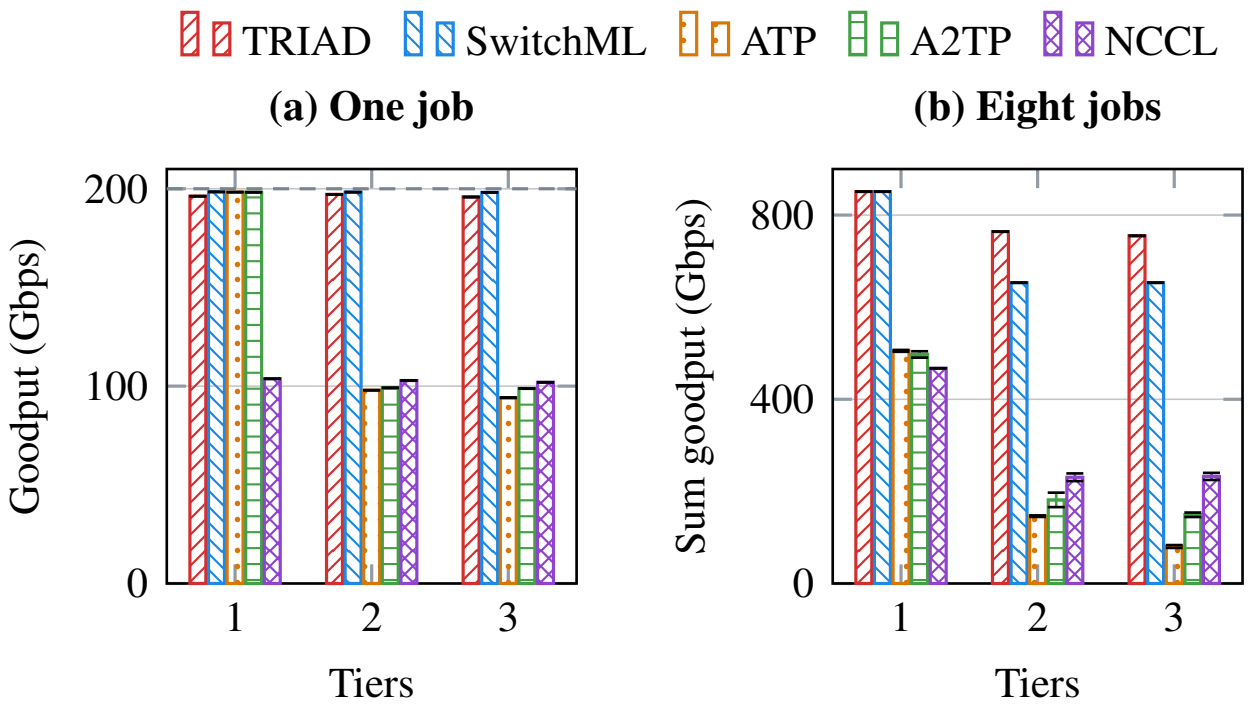
\begin{figure}[t]
\centering
\begin{tikzpicture}
\begin{groupplot}[
  group style={group size=2 by 1,horizontal sep=0.20\columnwidth},
  arbor axis,arbor panel,ybar,/pgf/bar width=3pt,
  scale only axis,width=0.32\linewidth,height=78pt,
  xmin=-0.5,xmax=2.5,xtick={0,1,2},xticklabels={1,2,3},xlabel={Tiers},
]
\nextgroupplot[title={(a) One job},ymin=0,ymax=210,ylabel={Goodput (Gbps)},ytick={0,100,200},legend to name=depthlegend,legend columns=0]
\addplot[m0bar,bar shift=-7pt,
  error bars/.cd,y dir=both,y explicit]
  table[col sep=comma,x=x,y=arbor,y error=arbor_error]
  {plots/data/pgf/transport-depth-single.csv};
\addlegendentry{\sysname}
\addplot[m1bar,bar shift=-3.5pt,
  error bars/.cd,y dir=both,y explicit]
  table[col sep=comma,x=x,y=switchml,y error=switchml_error]
  {plots/data/pgf/transport-depth-single.csv};
\addlegendentry{SwitchML}
\addplot[m2bar,bar shift=0pt,
  error bars/.cd,y dir=both,y explicit]
  table[col sep=comma,x=x,y=atp,y error=atp_error]
  {plots/data/pgf/transport-depth-single.csv};
\addlegendentry{ATP}
\addplot[m3bar,bar shift=3.5pt,
  error bars/.cd,y dir=both,y explicit]
  table[col sep=comma,x=x,y=a2tp,y error=a2tp_error]
  {plots/data/pgf/transport-depth-single.csv};
\addlegendentry{A2TP}
\addplot[m4bar,bar shift=7pt,
  error bars/.cd,y dir=both,y explicit]
  table[col sep=comma,x=x,y=nccl,y error=nccl_error]
  {plots/data/pgf/transport-depth-single.csv};
\addlegendentry{NCCL}
\addplot[sharp plot,sp ref line,forget plot] coordinates {(-0.5,200) (2.5,200)};
\nextgroupplot[title={(b) Eight jobs},ymin=0,ymax=900,ylabel={Sum goodput (Gbps)},ytick={0,400,800}]
\addplot[m0bar,bar shift=-7pt,
  error bars/.cd,y dir=both,y explicit]
  table[col sep=comma,x=x,y=arbor,y error=arbor_error]
  {plots/data/pgf/transport-depth-multijob.csv};
\addplot[m1bar,bar shift=-3.5pt,
  error bars/.cd,y dir=both,y explicit]
  table[col sep=comma,x=x,y=switchml,y error=switchml_error]
  {plots/data/pgf/transport-depth-multijob.csv};
\addplot[m2bar,bar shift=0pt,
  error bars/.cd,y dir=both,y explicit]
  table[col sep=comma,x=x,y=atp,y error=atp_error]
  {plots/data/pgf/transport-depth-multijob.csv};
\addplot[m3bar,bar shift=3.5pt,
  error bars/.cd,y dir=both,y explicit]
  table[col sep=comma,x=x,y=a2tp,y error=a2tp_error]
  {plots/data/pgf/transport-depth-multijob.csv};
\addplot[m4bar,bar shift=7pt,
  error bars/.cd,y dir=both,y explicit]
  table[col sep=comma,x=x,y=nccl,y error=nccl_error]
  {plots/data/pgf/transport-depth-multijob.csv};
\end{groupplot}
\node[anchor=south,yshift=13pt] at ($(group c1r1.north west)!0.5!(group c2r1.north east)$) {\pgfplotslegendfromname{depthlegend}};
\end{tikzpicture}
\caption{[Simulation] AllReduce goodput across network tiers.}
\label{fig:app-depth}
\end{figure}

%% file: plots/fig-app-mem-sweep.tex
\begin{figure*}[t]
\centering
% Author-provided three-run means; every supplied capacity point is plotted.
% Fluid references: (J/2)*85*8192/2^20 MiB for J=8,16,24.
\begin{tikzpicture}
\begin{groupplot}[
  group style={group size=3 by 1,horizontal sep=0.045\textwidth},
  arbor axis,arbor panel,unbounded coords=jump,
  scale only axis,width=0.22\textwidth,height=80pt,
  xmin=0.8,ymin=0,ymax=105,ytick={0,20,40,60,80,100},
  xticklabel style={font=\footnotesize,rotate=0,anchor=north},
  xlabel={Memory (MiB)},
]
\nextgroupplot[title={(a) 8 jobss ($J=8$)},xmax=8.3,xtick={1,2,4,6,8},
  ylabel={Goodput (\%)},legend to name=multitenantmemorylegend,
  legend columns=4,
  legend style={/tikz/every even column/.append style={column sep=5pt}},
]
\addplot[sp bound line,forget plot] coordinates {(1,100) (8,100)};
\addplot[sp ref line,forget plot] coordinates {(1,95) (8,95)};
\addplot[sp budget line,forget plot] coordinates {(2.65625,0) (2.65625,105)};
\addplot[m0line]
  table[col sep=comma,x=memoryMiB,y=arbor,
    restrict expr to domain={\thisrow{totalJobs}}{8:8}]
    {plots/data/pgf/g5-single-switch64-400g-memory-20260914.csv};
\addlegendentry{\sysname}
\addplot[m1line]
  table[col sep=comma,x=memoryMiB,y=switchml,
    restrict expr to domain={\thisrow{totalJobs}}{8:8}]
    {plots/data/pgf/g5-single-switch64-400g-memory-20260914.csv};
\addlegendentry{SwitchML}
\addplot[m2line]
  table[col sep=comma,x=memoryMiB,y=atp,
    restrict expr to domain={\thisrow{totalJobs}}{8:8}]
    {plots/data/pgf/g5-single-switch64-400g-memory-20260914.csv};
\addlegendentry{ATP}
\addplot[m3line]
  table[col sep=comma,x=memoryMiB,y=a2tp,
    restrict expr to domain={\thisrow{totalJobs}}{8:8}]
    {plots/data/pgf/g5-single-switch64-400g-memory-20260914.csv};
\addlegendentry{A2TP}
\nextgroupplot[title={(b) 16 jobs ($J=16$)},xmax=12.5,xtick={1,4,8,10,12},
  yticklabels={},
]
\addplot[sp bound line,forget plot] coordinates {(1,100) (12,100)};
\addplot[sp ref line,forget plot] coordinates {(1,95) (12,95)};
\addplot[sp budget line,forget plot] coordinates {(5.3125,0) (5.3125,105)};
\addplot[m0line]
  table[col sep=comma,x=memoryMiB,y=arbor,
    restrict expr to domain={\thisrow{totalJobs}}{16:16}]
    {plots/data/pgf/g5-single-switch64-400g-memory-20260914.csv};
\addplot[m1line]
  table[col sep=comma,x=memoryMiB,y=switchml,
    restrict expr to domain={\thisrow{totalJobs}}{16:16}]
    {plots/data/pgf/g5-single-switch64-400g-memory-20260914.csv};
\addplot[m2line]
  table[col sep=comma,x=memoryMiB,y=atp,
    restrict expr to domain={\thisrow{totalJobs}}{16:16}]
    {plots/data/pgf/g5-single-switch64-400g-memory-20260914.csv};
\addplot[m3line]
  table[col sep=comma,x=memoryMiB,y=a2tp,
    restrict expr to domain={\thisrow{totalJobs}}{16:16}]
    {plots/data/pgf/g5-single-switch64-400g-memory-20260914.csv};
\nextgroupplot[title={(c) 24 jobs ($J=24$)},xmax=16.6,xtick={1,4,8,12,16},
  yticklabels={},
]
\addplot[sp bound line,forget plot] coordinates {(1,100) (16,100)};
\addplot[sp ref line,forget plot] coordinates {(1,95) (16,95)};
\addplot[sp budget line,forget plot] coordinates {(7.96875,0) (7.96875,105)};
\addplot[m0line]
  table[col sep=comma,x=memoryMiB,y=arbor,
    restrict expr to domain={\thisrow{totalJobs}}{24:24}]
    {plots/data/pgf/g5-single-switch64-400g-memory-20260914.csv};
\addplot[m1line]
  table[col sep=comma,x=memoryMiB,y=switchml,
    restrict expr to domain={\thisrow{totalJobs}}{24:24}]
    {plots/data/pgf/g5-single-switch64-400g-memory-20260914.csv};
\addplot[m2line]
  table[col sep=comma,x=memoryMiB,y=atp,
    restrict expr to domain={\thisrow{totalJobs}}{24:24}]
    {plots/data/pgf/g5-single-switch64-400g-memory-20260914.csv};
\addplot[m3line]
  table[col sep=comma,x=memoryMiB,y=a2tp,
    restrict expr to domain={\thisrow{totalJobs}}{24:24}]
    {plots/data/pgf/g5-single-switch64-400g-memory-20260914.csv};
\end{groupplot}
\node[anchor=south,yshift=13pt] at (group c2r1.north)
  {\pgfplotslegendfromname{multitenantmemorylegend}};
\end{tikzpicture}
\caption{[Simulation] Aggregation-memory sweeps with disjoint NICs.}
\label{fig:app-mem-sweep}
\end{figure*}
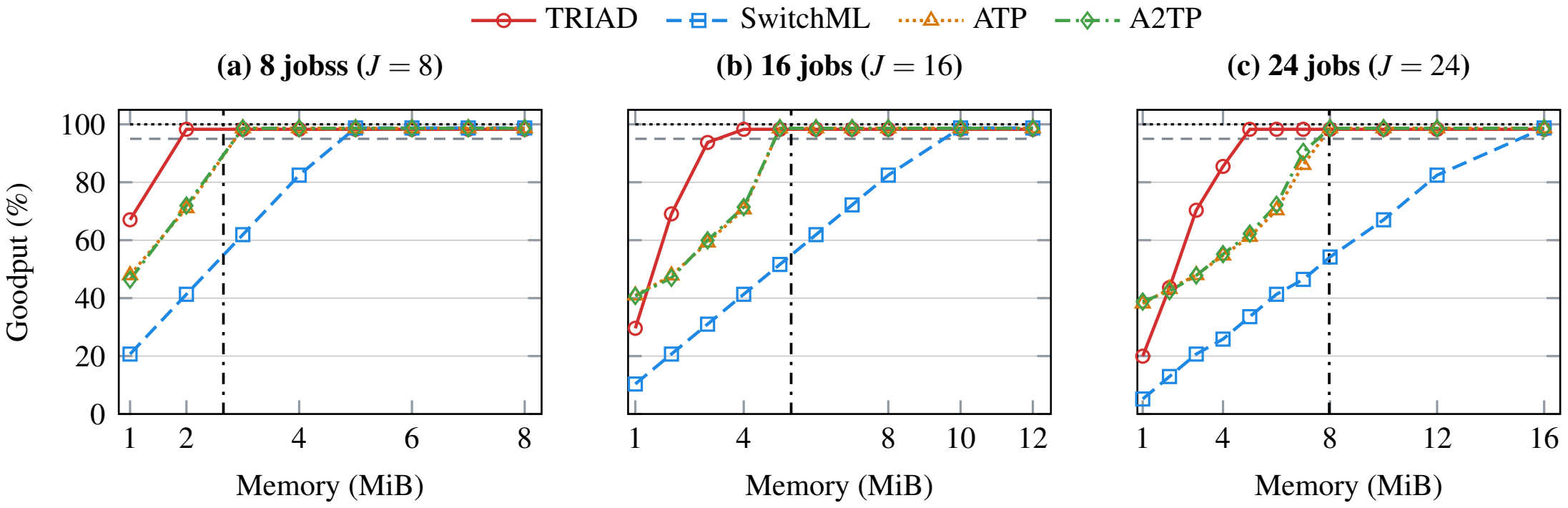

%% file: plots/fig-app-leave.tex
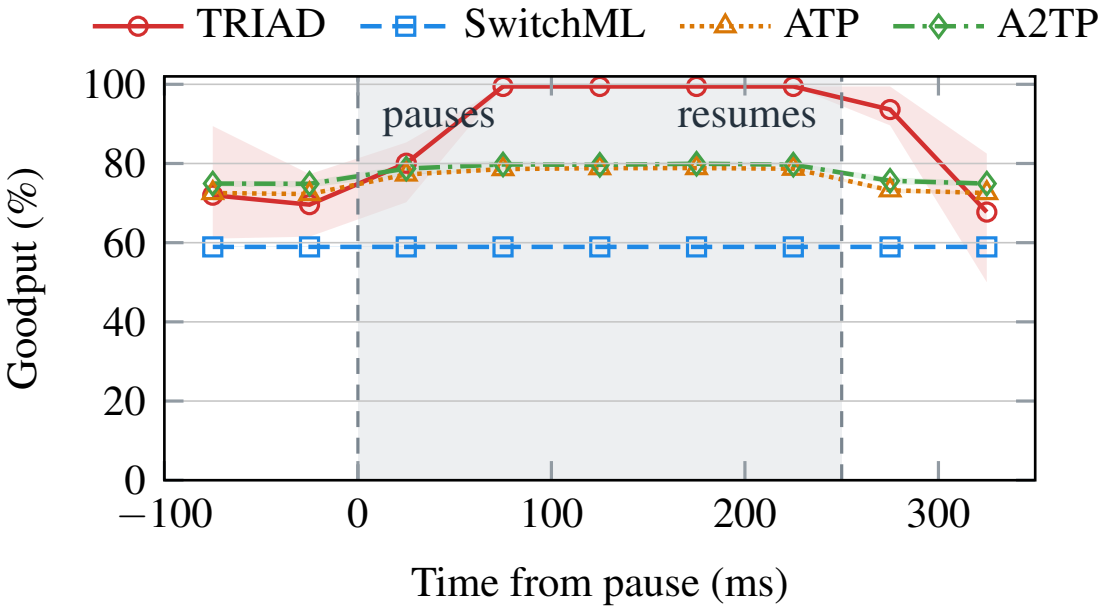
\begin{figure}[t]
\centering
\begin{tikzpicture}
\begin{axis}[
  arbor axis,
  axis on top,
  scale only axis,width=0.68\linewidth,height=76pt,
  xmin=-100,xmax=350,ymin=0,ymax=102,
  xtick={-100,0,100,200,300},
  ytick={0,20,40,60,80,100},
  xlabel={Time from pause (ms)},
  ylabel={Goodput (\%)},
  legend style={at={(0.5,1.03)},anchor=south,legend columns=0},
]
\path[sp shade] (axis cs:0,0) rectangle (axis cs:250,102);

\addplot[name path=arborUpper,draw=none,forget plot]
  table[col sep=comma,x=timeMs,y=arborMax]
    {plots/data/pgf/multitenant-dynamic-leave-time.csv};
\addplot[name path=arborLower,draw=none,forget plot]
  table[col sep=comma,x=timeMs,y=arborMin]
    {plots/data/pgf/multitenant-dynamic-leave-time.csv};
\addplot[m0band,forget plot]
  fill between[of=arborUpper and arborLower];

\addplot[name path=switchmlUpper,draw=none,forget plot]
  table[col sep=comma,x=timeMs,y=switchmlMax]
    {plots/data/pgf/multitenant-dynamic-leave-time.csv};
\addplot[name path=switchmlLower,draw=none,forget plot]
  table[col sep=comma,x=timeMs,y=switchmlMin]
    {plots/data/pgf/multitenant-dynamic-leave-time.csv};
\addplot[m1band,forget plot]
  fill between[of=switchmlUpper and switchmlLower];

\addplot[name path=atpUpper,draw=none,forget plot]
  table[col sep=comma,x=timeMs,y=atpMax]
    {plots/data/pgf/multitenant-dynamic-leave-time.csv};
\addplot[name path=atpLower,draw=none,forget plot]
  table[col sep=comma,x=timeMs,y=atpMin]
    {plots/data/pgf/multitenant-dynamic-leave-time.csv};
\addplot[m2band,forget plot]
  fill between[of=atpUpper and atpLower];

\addplot[name path=a2tpUpper,draw=none,forget plot]
  table[col sep=comma,x=timeMs,y=a2tpMax]
    {plots/data/pgf/multitenant-dynamic-leave-time.csv};
\addplot[name path=a2tpLower,draw=none,forget plot]
  table[col sep=comma,x=timeMs,y=a2tpMin]
    {plots/data/pgf/multitenant-dynamic-leave-time.csv};
\addplot[m3band,forget plot]
  fill between[of=a2tpUpper and a2tpLower];

\addplot[m0line]
  table[col sep=comma,x=timeMs,y=arbor]
    {plots/data/pgf/multitenant-dynamic-leave-time.csv};
\addlegendentry{\sysname}
\addplot[m1line]
  table[col sep=comma,x=timeMs,y=switchml]
    {plots/data/pgf/multitenant-dynamic-leave-time.csv};
\addlegendentry{SwitchML}
\addplot[m2line]
  table[col sep=comma,x=timeMs,y=atp]
    {plots/data/pgf/multitenant-dynamic-leave-time.csv};
\addlegendentry{ATP}
\addplot[m3line]
  table[col sep=comma,x=timeMs,y=a2tp]
    {plots/data/pgf/multitenant-dynamic-leave-time.csv};
\addlegendentry{A2TP}

\draw[sp ref line] (axis cs:0,0) -- (axis cs:0,102);
\draw[sp ref line] (axis cs:250,0) -- (axis cs:250,102);
\node[font=\footnotesize,text=spInk,anchor=north west] at (axis cs:3,99)
  {pauses};
\node[font=\footnotesize,text=spInk,anchor=north east] at (axis cs:247,99)
  {resumes};
\end{axis}
\end{tikzpicture}
\caption{[Simulation] Aggregator reuse during a job pause.}
\label{fig:app-leave}
\end{figure}

%% file: plots/tab-app-phase.tex
\begin{table}[t]
\centering
\small
\caption{[Simulation] Goodput across job start schedules.}
\label{tab:app-phase}
\setlength{\tabcolsep}{3pt}
\sisetup{round-mode=places,round-precision=2}
\begin{tabular}{lrrrr}
\toprule
Scheme & Aligned & Staggered & Random range & Max dev. \\
\midrule
\sysname & \num{99.455} & \num{99.455} & \num{99.455} & 0.00\% \\
ATP & \num{80.059} & \num{95.195} & \num{88.691}--\num{94.006} & 11.37\% \\
SwitchML & \num{78.532} & \num{78.532} & \num{78.532} & 0.00\% \\
A2TP & \num{82.644} & \num{88.911} & \num{87.761}--\num{88.813} & 5.47\% \\
\bottomrule
\end{tabular}
\end{table}

%% file: plots/fig-app-residual.tex
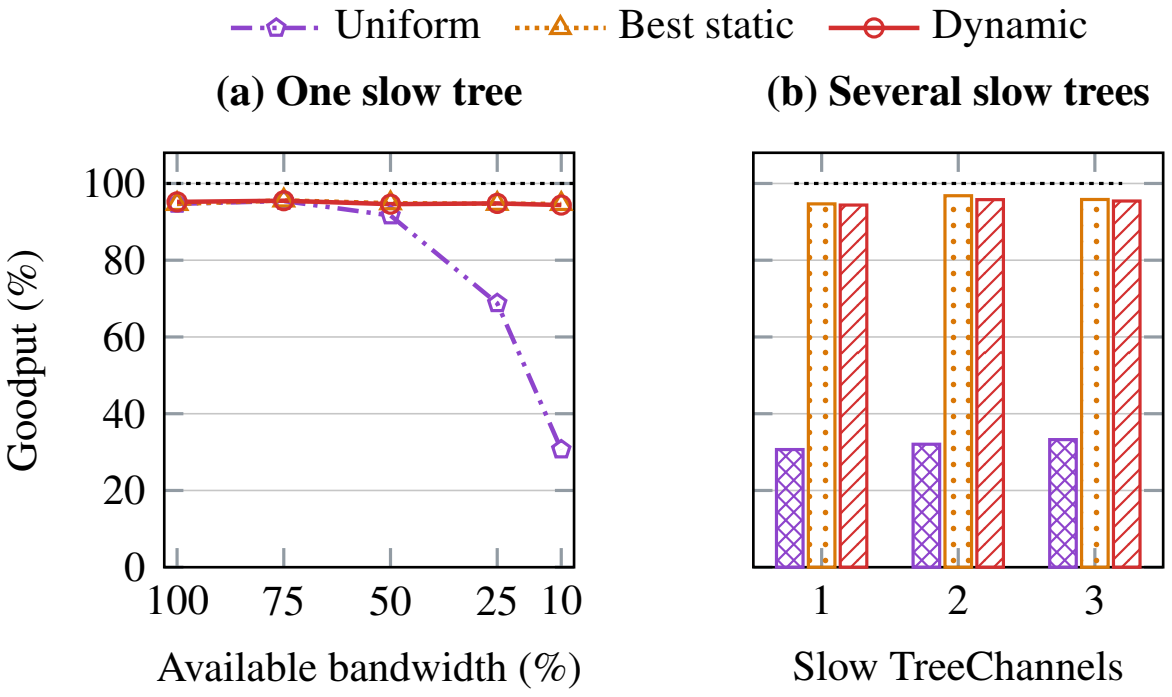
\begin{figure}[t]
\centering
\begin{tikzpicture}
\begin{groupplot}[
  group style={group size=2 by 1,horizontal sep=0.14\columnwidth},
  arbor axis,arbor panel,
  scale only axis,width=0.32\columnwidth,height=78pt,
  ymin=0,ymax=108,
  ytick={0,20,40,60,80,100},
]
\nextgroupplot[
  title={(a) One slow tree},
  xmin=7,xmax=103,
  xtick={10,25,50,75,100},
  x dir=reverse,
  xlabel={Available bandwidth (\%)},
  ylabel={Goodput (\%)},
  legend to name=g3residuallegend,
  legend columns=3,
]
\addplot[m4line]
  table[col sep=comma,x=residualCapacityPct,y=uniformPct]
  {plots/data/pgf/g3-online-residual-collective-one-v1.csv};
\addlegendentry{Uniform}
\addplot[m2line]
  table[col sep=comma,x=residualCapacityPct,y=beststaticPct]
  {plots/data/pgf/g3-online-residual-collective-one-v1.csv};
\addlegendentry{Best static}
\addplot[m0line]
  table[col sep=comma,x=residualCapacityPct,y=dynamicPct]
  {plots/data/pgf/g3-online-residual-collective-one-v1.csv};
\addlegendentry{Dynamic}
\addplot[sp bound line,forget plot]
  coordinates {(7,100) (103,100)};

\nextgroupplot[
  title={(b) Several slow trees},
  ybar,bar width=5pt,
  xmin=0.5,xmax=3.5,
  xtick={1,2,3},
  xlabel={Slow TreeChannels},
  yticklabels={},
]
\addplot[m4bar,bar shift=-6pt]
  table[col sep=comma,x=slowTreeCount,y=uniformPct]
  {plots/data/pgf/g3-online-residual-collective-multi-v1.csv};
\addplot[m2bar,bar shift=0pt]
  table[col sep=comma,x=slowTreeCount,y=beststaticPct]
  {plots/data/pgf/g3-online-residual-collective-multi-v1.csv};
\addplot[m0bar,bar shift=6pt]
  table[col sep=comma,x=slowTreeCount,y=dynamicPct]
  {plots/data/pgf/g3-online-residual-collective-multi-v1.csv};
\addplot[sharp plot,sp bound line,forget plot]
  coordinates {(0.8,100) (3.2,100)};
\end{groupplot}
\node[anchor=south,yshift=13pt] at ($(group c1r1.north east)!0.5!(group c2r1.north west)$)
  {\pgfplotslegendfromname{g3residuallegend}};
\end{tikzpicture}
\caption{[Simulation] Goodput with unequal link rates.}
\label{fig:app-residual}
\end{figure}

%% file: plots/fig-app-rotation.tex
\begin{figure}[htbp]
\centering
\begin{tikzpicture}
\begin{groupplot}[
  group style={group size=2 by 1,horizontal sep=0.17\linewidth},
  arbor axis,arbor panel,scale only axis,width=0.32\linewidth,height=0.31\linewidth,
  xmin=0,xmax=51.2,xtick={0,25.6,51.2},xlabel={Time (ms)},
]
\nextgroupplot[title={(a) Completed data},ymin=0,ymax=1.42,ylabel={Data (GiB)},legend to name=rotationlegend,legend columns=2]
\path[sp shade light] (axis cs:0.0,0) rectangle (axis cs:12.8,1.42);
\node[font=\footnotesize,anchor=north] at (axis cs:6.4,1.40) {$T_0$};
\path[sp shade] (axis cs:12.8,0) rectangle (axis cs:25.6,1.42);
\node[font=\footnotesize,anchor=north] at (axis cs:19.2,1.40) {$T_1$};
\path[sp shade light] (axis cs:25.6,0) rectangle (axis cs:38.4,1.42);
\node[font=\footnotesize,anchor=north] at (axis cs:32.0,1.40) {$T_2$};
\path[sp shade] (axis cs:38.4,0) rectangle (axis cs:51.2,1.42);
\node[font=\footnotesize,anchor=north] at (axis cs:44.8,1.40) {$T_3$};
\addplot[sp bound line] table[col sep=comma,x=timeMs,y=feasibleGiB]{plots/data/pgf/g3-online-rotation-cumulative.csv};
\addlegendentry{200-Gbps reference}
\addplot[m4line,mark repeat=100,mark phase=50,line width=0.45pt] table[col sep=comma,x=timeMs,y=fixedGiB]{plots/data/pgf/g3-online-rotation-cumulative.csv};
\addlegendentry{Uniform}
\addplot[m2mark,mark repeat=100,mark phase=1] table[col sep=comma,x=timeMs,y=fixedGiB]{plots/data/pgf/g3-online-rotation-cumulative.csv};
\addlegendentry{Best static}
\addplot[m0line,mark repeat=100,mark phase=25,line width=0.55pt] table[col sep=comma,x=timeMs,y=dynamicGiB]{plots/data/pgf/g3-online-rotation-cumulative.csv};
\addlegendentry{Dynamic}
\nextgroupplot[title={(b) Goodput},ymin=0,ymax=300,ylabel={Goodput (Gbps)},xlabel={Time (ms)},ytick={0,100,200,300}]
\path[sp shade light] (axis cs:0.0,0) rectangle (axis cs:12.8,300);
\path[sp shade] (axis cs:12.8,0) rectangle (axis cs:25.6,300);
\path[sp shade light] (axis cs:25.6,0) rectangle (axis cs:38.4,300);
\path[sp shade] (axis cs:38.4,0) rectangle (axis cs:51.2,300);
\addplot[sp bound line] table[col sep=comma,x=timeMs,y=feasibleGbps]{plots/data/pgf/g3-rotation-window-presentation.csv};
\addplot[m4line,mark repeat=100,mark phase=50,line width=0.45pt] table[col sep=comma,x=timeMs,y=fixedGbps]{plots/data/pgf/g3-rotation-window-presentation.csv};
\addplot[m2mark,mark repeat=100,mark phase=1] table[col sep=comma,x=timeMs,y=fixedGbps]{plots/data/pgf/g3-rotation-window-presentation.csv};
\addplot[m0line,mark repeat=100,mark phase=25,line width=0.55pt] table[col sep=comma,x=timeMs,y=dynamicGbps]{plots/data/pgf/g3-rotation-window-presentation.csv};
\end{groupplot}
\node[anchor=south,yshift=10pt] at ($(group c1r1.north west)!0.5!(group c2r1.north east)$) {\pgfplotslegendfromname{rotationlegend}};
\end{tikzpicture}
\caption{[Simulation] Adaptation to a moving bottleneck.}
\label{fig:app-rotation}
\end{figure}
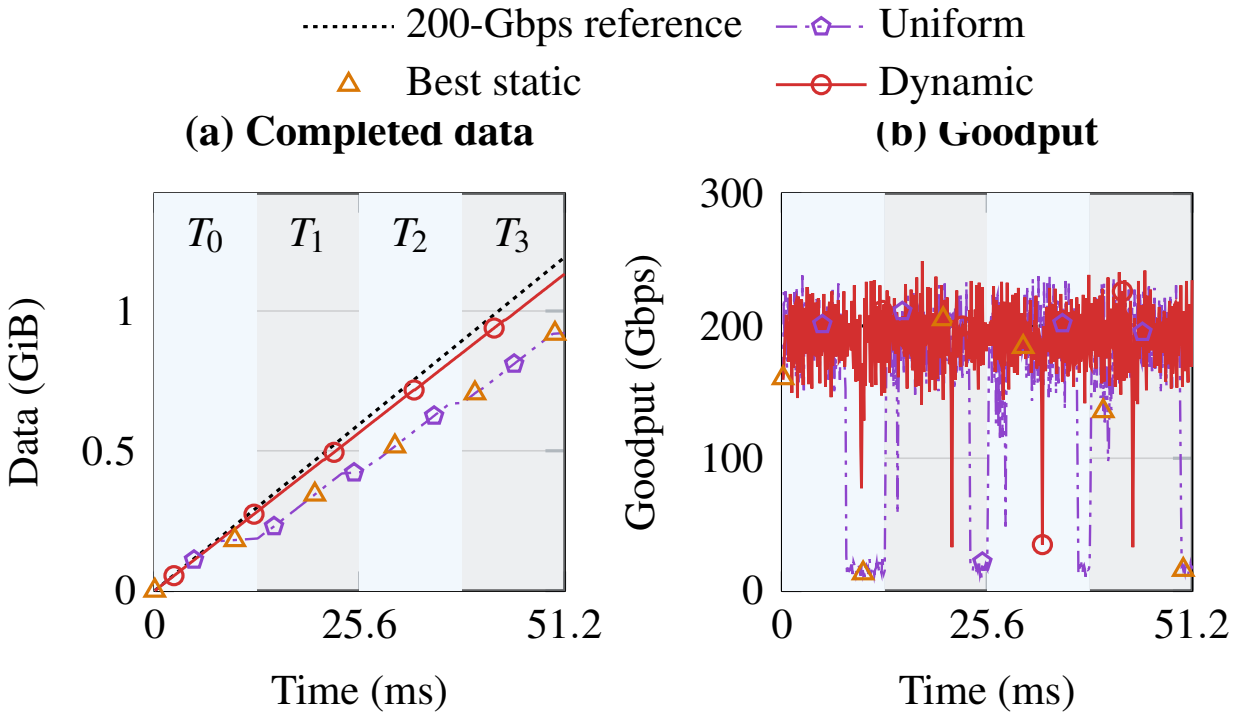

%% file: plots/tab-app-tree-overlap.tex
\begin{table}[t]
\centering\small
\caption{[Simulation] Goodput under TreeChannel overlap.}
\label{tab:app-tree-overlap}
\setlength{\tabcolsep}{4pt}
\begin{tabular}{lrrr}
\toprule
Candidate sets & Uniform & Best static & Dynamic \\
\midrule
% inlined from plots/data/pgf/tree-overlap-presentation-body.tex
Disjoint & 97.0 & 97.0 & 97.2 \\
Avoidable & 46.1 & 96.3 & 96.4 \\
Unavoidable & 96.4 & 96.4 & 96.5 \\
\bottomrule
\end{tabular}
\end{table}

%% file: plots/fig-app-overlap.tex
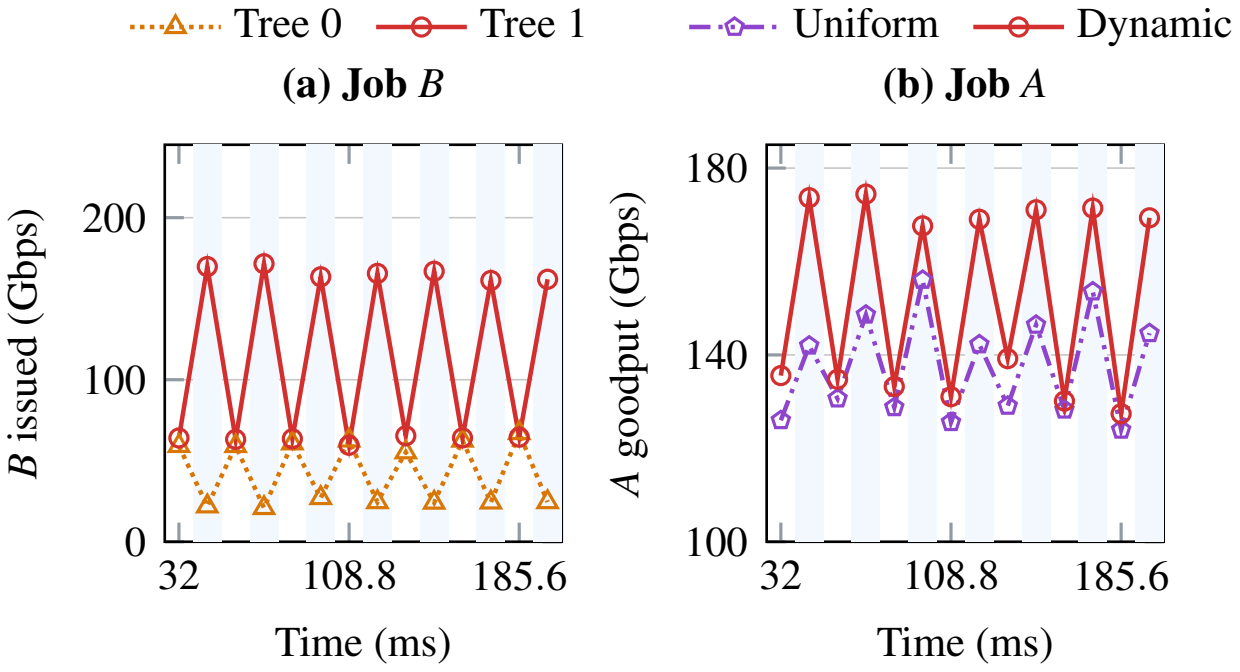
\begin{figure}[htbp]
\centering
\begin{tikzpicture}
\begin{groupplot}[
  group style={group size=2 by 1,horizontal sep=0.16\linewidth},
  arbor axis,arbor panel,
  scale only axis,width=0.31\linewidth,height=0.31\linewidth,
  xmin=25.6,xmax=204.8,
  xtick={32,108.8,185.6},
]
\nextgroupplot[
  title={(a) Job $B$},
  ymin=0,ymax=245,
  ytick={0,100,200},
  xlabel={Time (ms)},
  ylabel={$B$ issued (Gbps)},
  legend style={at={(0.5,1)},anchor=south,yshift=15pt,legend columns=2},
]
\path[sp shade light] (axis cs:38.4,0) rectangle (axis cs:51.2,245);
\path[sp shade light] (axis cs:64.0,0) rectangle (axis cs:76.8,245);
\path[sp shade light] (axis cs:89.6,0) rectangle (axis cs:102.4,245);
\path[sp shade light] (axis cs:115.2,0) rectangle (axis cs:128.0,245);
\path[sp shade light] (axis cs:140.8,0) rectangle (axis cs:153.6,245);
\path[sp shade light] (axis cs:166.4,0) rectangle (axis cs:179.2,245);
\path[sp shade light] (axis cs:192.0,0) rectangle (axis cs:204.8,245);
\addplot[m2line]
  table[col sep=comma,x=timeMs,y=dynamicBRoot0IssuedGbps]
  {plots/data/pgf/g3-indirect-c3-timeline-v3.csv};
\addlegendentry{Tree 0}
\addplot[m0line]
  table[col sep=comma,x=timeMs,y=dynamicBRoot1IssuedGbps]
  {plots/data/pgf/g3-indirect-c3-timeline-v3.csv};
\addlegendentry{Tree 1}

\nextgroupplot[
  title={(b) Job $A$},
  ymin=100,ymax=185,
  ytick={100,140,180},
  xlabel={Time (ms)},
  ylabel={$A$ goodput (Gbps)},
  legend style={at={(0.5,1)},anchor=south,yshift=15pt,legend columns=2},
]
\path[sp shade light] (axis cs:38.4,100) rectangle (axis cs:51.2,185);
\path[sp shade light] (axis cs:64.0,100) rectangle (axis cs:76.8,185);
\path[sp shade light] (axis cs:89.6,100) rectangle (axis cs:102.4,185);
\path[sp shade light] (axis cs:115.2,100) rectangle (axis cs:128.0,185);
\path[sp shade light] (axis cs:140.8,100) rectangle (axis cs:153.6,185);
\path[sp shade light] (axis cs:166.4,100) rectangle (axis cs:179.2,185);
\path[sp shade light] (axis cs:192.0,100) rectangle (axis cs:204.8,185);
\addplot[m4line]
  table[col sep=comma,x=timeMs,y=uniformACompletedGbps]
  {plots/data/pgf/g3-indirect-c3-timeline-v3.csv};
\addlegendentry{Uniform}
\addplot[m0line]
  table[col sep=comma,x=timeMs,y=dynamicACompletedGbps]
  {plots/data/pgf/g3-indirect-c3-timeline-v3.csv};
\addlegendentry{Dynamic}
\end{groupplot}
\end{tikzpicture}
\caption{[Simulation] Bandwidth reuse across jobs.}
\label{fig:app-overlap}
\end{figure}

%% file: plots/fig-app-branch-skew.tex
\begin{figure}[htbp]
\centering
\begin{tikzpicture}
\begin{groupplot}[
  group style={group size=2 by 1,horizontal sep=0.17\linewidth},
  arbor axis,arbor panel,
  scale only axis,width=0.32\linewidth,height=0.31\linewidth,
  xmin=-5,xmax=155,
  xtick={0,50,100,150},
  xlabel={Rate cap (Gbps)},
]
\nextgroupplot[
  title={(a) Arrival skew},
  ymin=0,ymax=270,
  ytick={0,50,100,150,200,250},
  ylabel={p99 skew (\textmu s)},
  legend to name=branchskewlegend,
  legend columns=3,
]
\addplot[m1line,error bars/.cd,y dir=both,y explicit]
  table[col sep=comma,x=backgroundCapGbps,y=fixedBranchSpanP99Us,
    y error=fixedBranchSpanP99UsCi]
    {plots/data/pgf/fixed-tree-branch-skew-plot.csv};
\addlegendentry{Fixed rate}
\addplot[m2line,error bars/.cd,y dir=both,y explicit]
  table[col sep=comma,x=backgroundCapGbps,y=dcqcnBranchSpanP99Us,
    y error=dcqcnBranchSpanP99UsCi]
    {plots/data/pgf/fixed-tree-branch-skew-plot.csv};
\addlegendentry{Group ECN}
\addplot[m0line,error bars/.cd,y dir=both,y explicit]
  table[col sep=comma,x=backgroundCapGbps,y=swiftBranchSpanP99Us,
    y error=swiftBranchSpanP99UsCi]
    {plots/data/pgf/fixed-tree-branch-skew-plot.csv};
\addlegendentry{RTT feedback}

\nextgroupplot[
  title={(b) Aggregator demand},
  ymin=0,ymax=750,
  ytick={0,150,300,450,600,750},
  ylabel={Aggregators},
]
\addplot[m1line,error bars/.cd,y dir=both,y explicit]
  table[col sep=comma,x=backgroundCapGbps,y=fixedRequiredDepthSlots,
    y error=fixedRequiredDepthSlotsCi]
    {plots/data/pgf/fixed-tree-branch-skew-plot.csv};
\addplot[m2line,error bars/.cd,y dir=both,y explicit]
  table[col sep=comma,x=backgroundCapGbps,y=dcqcnRequiredDepthSlots,
    y error=dcqcnRequiredDepthSlotsCi]
    {plots/data/pgf/fixed-tree-branch-skew-plot.csv};
\addplot[m0line,error bars/.cd,y dir=both,y explicit]
  table[col sep=comma,x=backgroundCapGbps,y=swiftRequiredDepthSlots,
    y error=swiftRequiredDepthSlotsCi]
    {plots/data/pgf/fixed-tree-branch-skew-plot.csv};
\end{groupplot}
\node[anchor=south,yshift=13pt] at ($(group c1r1.north west)!0.5!(group c2r1.north east)$)
  {\pgfplotslegendfromname{branchskewlegend}};
\end{tikzpicture}
\caption{[Simulation] Input skew and aggregator demand.}
\label{fig:app-branch-skew}
\end{figure}
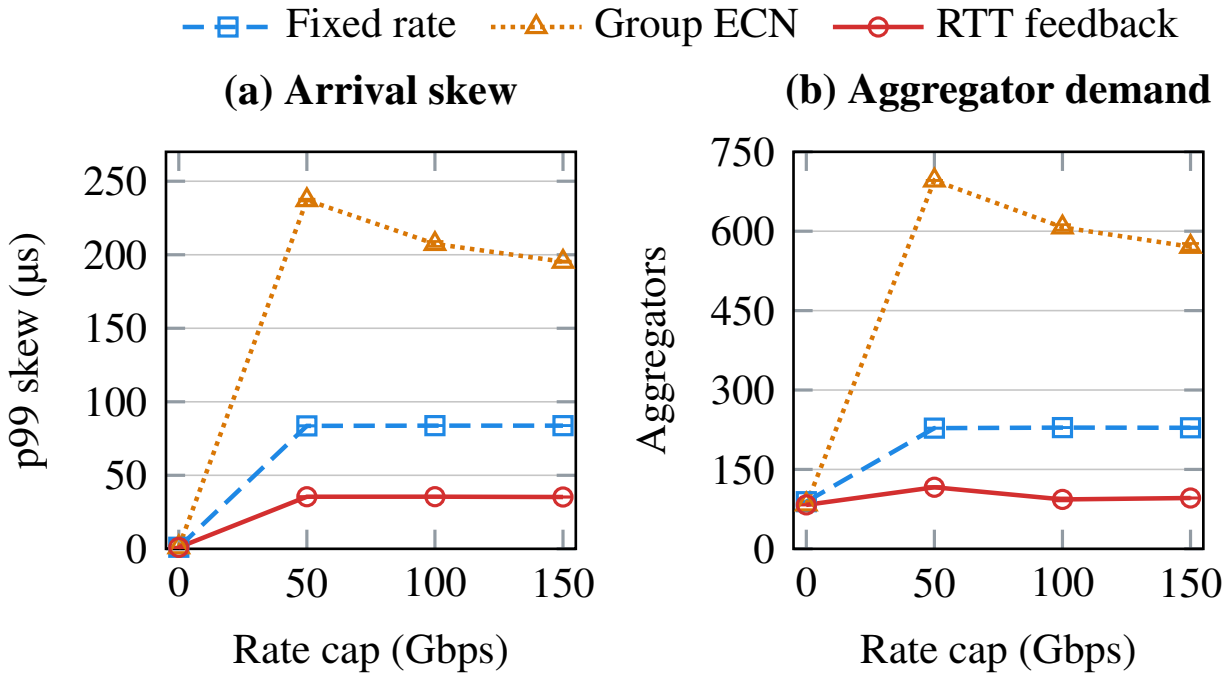

%% file: plots/fig-app-cc-gate.tex
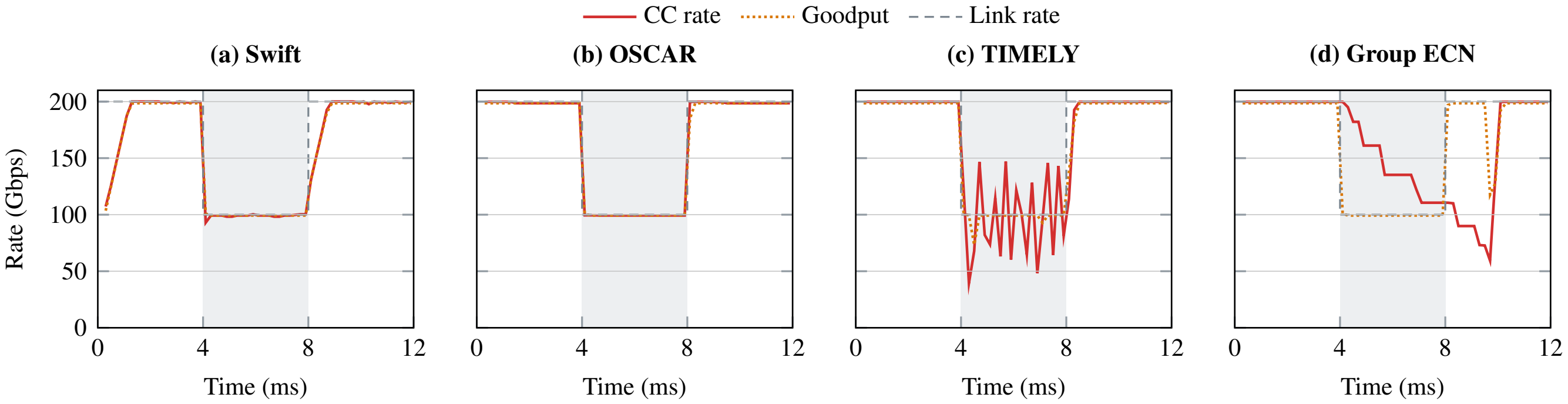
\begin{figure*}[t]
\centering
\begin{tikzpicture}
\begin{groupplot}[
  group style={group size=4 by 1,
    horizontal sep=0.04\linewidth,
    xlabels at=edge bottom,xticklabels at=edge bottom,
    ylabels at=edge left,yticklabels at=edge left},
  arbor axis,arbor panel,axis on top,
  scale only axis,width=0.20\linewidth,height=76pt,
  xmin=0,xmax=12,ymin=0,ymax=210,
  xtick={0,4,8,12},
  ytick={0,50,100,150,200},
  xlabel={Time (ms)},
  ylabel={Rate (Gbps)},
]
\nextgroupplot[
  title={(a) Swift},
  legend to name=ccgateresponselegend,
  legend columns=3,
]
\path[sp shade] (axis cs:4,0) rectangle (axis cs:8,210);
\addplot[m0line,mark=none]
  table[col sep=comma,x=timeMs,y=swiftGateGbps]
    {plots/data/pgf/cc_gate_timeseries.csv};
\addlegendentry{CC rate}
\addplot[m2line,mark=none]
  table[col sep=comma,x=timeMs,y=swiftGoodputGbps]
    {plots/data/pgf/cc_gate_timeseries.csv};
\addlegendentry{Goodput}
\addplot[sp ref line]
  coordinates {(0,200) (4,200) (4,100) (8,100) (8,200) (12,200)};
\addlegendentry{Link rate}

\nextgroupplot[title={(b) OSCAR}]
\path[sp shade] (axis cs:4,0) rectangle (axis cs:8,210);
\addplot[m0line,mark=none]
  table[col sep=comma,x=timeMs,y=oscarGateGbps]
    {plots/data/pgf/cc_gate_timeseries.csv};
\addplot[m2line,mark=none]
  table[col sep=comma,x=timeMs,y=oscarGoodputGbps]
    {plots/data/pgf/cc_gate_timeseries.csv};
\addplot[sp ref line]
  coordinates {(0,200) (4,200) (4,100) (8,100) (8,200) (12,200)};

\nextgroupplot[title={(c) TIMELY}]
\path[sp shade] (axis cs:4,0) rectangle (axis cs:8,210);
\addplot[m0line,mark=none]
  table[col sep=comma,x=timeMs,y=timelyGateGbps]
    {plots/data/pgf/cc_gate_timeseries.csv};
\addplot[m2line,mark=none]
  table[col sep=comma,x=timeMs,y=timelyGoodputGbps]
    {plots/data/pgf/cc_gate_timeseries.csv};
\addplot[sp ref line]
  coordinates {(0,200) (4,200) (4,100) (8,100) (8,200) (12,200)};

\nextgroupplot[title={(d) Group ECN}]
\path[sp shade] (axis cs:4,0) rectangle (axis cs:8,210);
\addplot[name path=dcqcnGateHigh,draw=none,forget plot]
  table[col sep=comma,x=timeMs,y=dcqcnGateGbpsHigh]
    {plots/data/pgf/cc_gate_timeseries.csv};
\addplot[name path=dcqcnGateLow,draw=none,forget plot]
  table[col sep=comma,x=timeMs,y=dcqcnGateGbpsLow]
    {plots/data/pgf/cc_gate_timeseries.csv};
\addplot[m0band,forget plot]
  fill between[of=dcqcnGateHigh and dcqcnGateLow];
\addplot[name path=dcqcnGoodputHigh,draw=none,forget plot]
  table[col sep=comma,x=timeMs,y=dcqcnGoodputGbpsHigh]
    {plots/data/pgf/cc_gate_timeseries.csv};
\addplot[name path=dcqcnGoodputLow,draw=none,forget plot]
  table[col sep=comma,x=timeMs,y=dcqcnGoodputGbpsLow]
    {plots/data/pgf/cc_gate_timeseries.csv};
\addplot[m2band,forget plot]
  fill between[of=dcqcnGoodputHigh and dcqcnGoodputLow];
\addplot[m0line,mark=none]
  table[col sep=comma,x=timeMs,y=dcqcnGateGbps]
    {plots/data/pgf/cc_gate_timeseries.csv};
\addplot[m2line,mark=none]
  table[col sep=comma,x=timeMs,y=dcqcnGoodputGbps]
    {plots/data/pgf/cc_gate_timeseries.csv};
\addplot[sp ref line]
  coordinates {(0,200) (4,200) (4,100) (8,100) (8,200) (12,200)};
\end{groupplot}
\node[anchor=south,yshift=13pt] at ($(group c1r1.north west)!0.5!(group c4r1.north east)$)
  {\pgfplotslegendfromname{ccgateresponselegend}};
\end{tikzpicture}
\caption{[Simulation] Controller responses to link-rate changes.}
\label{fig:app-cc-gate}
\end{figure*}

%% file: plots/fig-app-cc-slack.tex
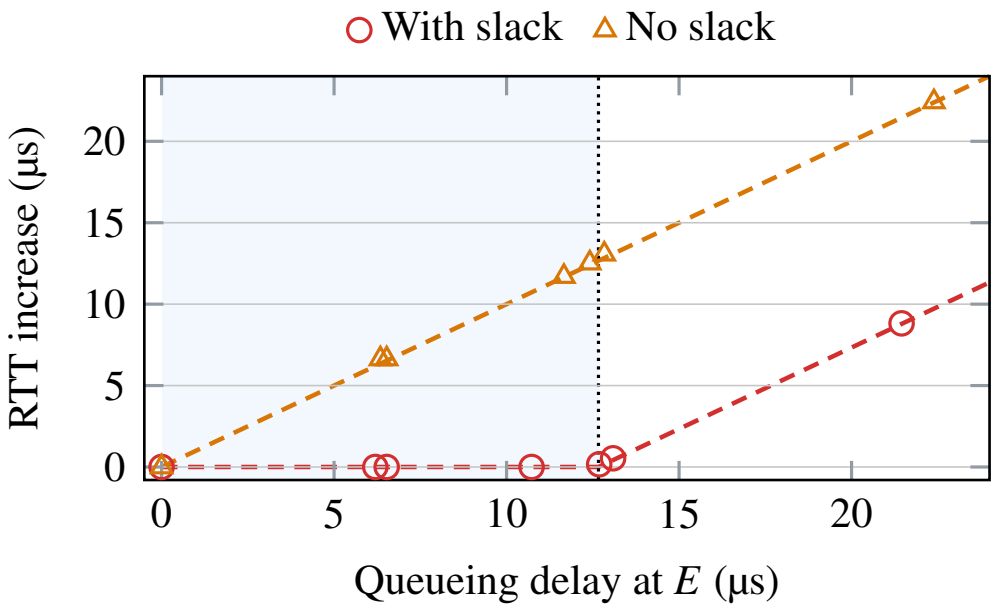
\begin{figure}[htbp]
\centering
\begin{tikzpicture}
\begin{axis}[
  arbor axis,axis on top,scale only axis,width=0.66\linewidth,height=76pt,
  xmin=-0.5,xmax=24,ymin=-0.8,ymax=24,
  xtick={0,5,10,15,20},ytick={0,5,10,15,20},
  xlabel={Queueing delay at $E$ (\textmu s)},
  ylabel={RTT increase (\textmu s)},
  legend style={at={(0.5,1.02)},anchor=south,legend columns=2},
]
\path[sp shade light] (axis cs:0,-0.8) rectangle (axis cs:12.664,24);
\addplot[m0line,mark=none,densely dashed,forget plot] coordinates {(0,0) (12.664,0) (24,11.336)};
\addplot[m2line,mark=none,densely dashed,forget plot] coordinates {(0,0) (24,24)};
\addplot[m0mark,mark size=2.2pt,restrict expr to domain={\thisrow{critical}}{0:0}]
  table[col sep=comma,x=qUs,y=observedUs]{plots/data/pgf/cc_slack.csv};
\addlegendentry{With slack}
\addplot[m2mark,mark size=2.2pt,restrict expr to domain={\thisrow{critical}}{1:1}]
  table[col sep=comma,x=qUs,y=observedUs]{plots/data/pgf/cc_slack.csv};
\addlegendentry{No slack}
\draw[sp bound line] (axis cs:12.664,-0.8)--(axis cs:12.664,24);
\end{axis}
\end{tikzpicture}
\caption{[Simulation] RTT response to queueing.}
\label{fig:app-cc-slack}
\end{figure}

%% file: plots/tab-app-cc-asym.tex
\begin{table}[htbp]
\centering\small
\caption{[Simulation] Group~1 goodput share (\%).}
\label{tab:app-cc-asym}
\begin{filecontents*}{plots/data/pgf/cc.csv}
x,controller,controllerLabel,runs,hiddenUtil,hiddenUtilCi,visibleUtil,visibleUtilCi,hiddenShare,hiddenShareCi,visibleShare,visibleShareCi,hiddenJain,visibleJain,hiddenAggregateGbps,visibleAggregateGbps
0,swift,Swift,1,99.3024,0.0,99.293866667,0.0,92.967409949,0.0,50.0,0.0,0.575215353,1.0,198.997333333,198.587733333
1,oscar,OSCAR,1,99.3024,0.0,99.293866667,0.0,54.812650395,0.0,50.00429664,0.0,0.990820404,0.999999993,198.587733333,198.6048
2,timely,TIMELY,1,91.2896,0.0,99.293866667,0.0,54.016853933,0.0,50.103128223,0.0,0.993587341,0.999995746,182.272,198.587733333
3,dcqcn,DCQCN-style,20,99.3024,0.0,99.3024,0.0,49.97548598,0.002700413,50.0,0.0,0.999999747,1.0,198.417066667,198.587733333
\end{filecontents*}
\pgfplotstabletypeset[
  col sep=comma,columns={controllerLabel,hiddenShare,visibleShare},
  columns/controllerLabel/.style={string type,column name={Controller},column type=l,
    postproc cell content/.code={%
  \ifnum\pgfplotstablerow=3
    \pgfkeyssetvalue{/pgfplots/table/@cell content}{Group ECN}%
  \fi
    }},
  columns/hiddenShare/.style={column name={Unequal paths},fixed,fixed zerofill,precision=2,column type=r},
  columns/visibleShare/.style={column name={Equal paths},fixed,fixed zerofill,precision=2,column type=r},
  every head row/.style={before row=\toprule,after row=\midrule},
  every last row/.style={after row=\bottomrule},
]{plots/data/pgf/cc.csv}
\end{table}

%% file: plots/tab-app-fault-coverage.tex
\begin{table}[htbp]
\centering\footnotesize
\caption{[Simulation] Packet faults and tested collectives.}
\label{tab:app-fault-coverage}
\setlength{\tabcolsep}{2.5pt}
\begin{tabularx}{\linewidth}{@{}>{\raggedright\arraybackslash}p{0.44\linewidth}Yr@{}}
\toprule
Fault & Primitives & Cases \\
\midrule
% inlined from plots/data/pgf/fault-coverage-compact-body.tex
mPacket loss & AllReduce, Reduce, ReduceScatter & 3 \\
Inter-switch mPacket loss & AllReduce & 1 \\
mPacket loss (with payload) & AllReduce, Broadcast, AllGather & 3 \\
mPacket delay or duplication (with payload) & AllReduce & 2 \\
Barrier message loss & AllReduce, Barrier & 2 \\
Barrier message delay or duplication & AllReduce & 2 \\
Recovery-trigger loss & AllReduce & 1 \\
\bottomrule
\end{tabularx}
\end{table}

%% file: plots/tab-app-ddp-arrival.tex
\begin{table}[htbp]
\centering\footnotesize
\setlength{\tabcolsep}{1.5pt}
\captionsetup{width=\linewidth}
\caption{[Testbed] Per-job DDP JCT (s).}
\label{tab:app-ddp-arrival}
% Use the native 8-pt table; do not enlarge to the full text width.
\begin{tabular}{@{}llccc@{}}
\toprule
System & $J$ & $\Delta=50$ s & $\Delta=150$ s & $\Delta=200$ s \\
\midrule
% inlined from plots/data/pgf/ddp-arrival-compact-body.tex
\sysname & 1 & (165.3) & (165.3) & (165.3) \\
 & 2 & (282.2, 282.4) & (180.3, 179.5) & (164.5, 164.8) \\
 & 4 & \makecell[c]{(413.6, 513.0,\\514.4, 488.0)} & \makecell[c]{(177.7, 204.9,\\228.6, 206.6)} & \makecell[c]{(165.0, 164.5,\\164.0, 164.0)} \\
\midrule
SwitchML & 1 & (175.1) & (175.1) & (175.1) \\
 & 2 & (328.1, 328.1) & (273.8, 274.3) & (251.6, 250.9) \\
 & 4 & \makecell[c]{(601.7, 640.0,\\642.4, 619.5)} & \makecell[c]{(370.3, 454.9,\\456.7, 410.2)} & \makecell[c]{(336.9, 369.9,\\378.8, 346.2)} \\
\midrule
ATP & 1 & (191.5) & (191.5) & (191.5) \\
 & 2 & (402.1, 402.6) & (309.9, 309.9) & (262.0, 261.1) \\
 & 4 & \makecell[c]{(710.7, 815.1,\\815.9, 782.9)} & \makecell[c]{(316.4, 546.3,\\547.6, 470.9)} & \makecell[c]{(260.4, 318.8,\\369.3, 312.1)} \\
\midrule
A2TP & 1 & (188.4) & (188.4) & (188.4) \\
 & 2 & (368.5, 368.4) & (290.7, 290.1) & (255.3, 253.5) \\
 & 4 & \makecell[c]{(754.8, 864.2,\\868.8, 833.5)} & \makecell[c]{(289.5, 478.4,\\485.1, 418.4)} & \makecell[c]{(252.4, 294.1,\\323.0, 280.6)} \\
\midrule
NCCL & 1 & (232.5) & (232.5) & (232.5) \\
 & 2 & (677.2, 679.4) & (446.2, 447.9) & (326.8, 324.4) \\
 & 4 & \makecell[c]{(1608.2, 1838.1,\\1851.1, 1807.2)} & \makecell[c]{(613.7, 1393.6,\\1390.0, 1267.4)} & \makecell[c]{(358.7, 967.0,\\1064.5, 924.4)} \\
\bottomrule
\end{tabular}
\end{table}

%% file: plots/tab-app-fsdp-flow.tex
\begin{table}[htbp]
\centering
\footnotesize
\caption{[Testbed] FSDP2 JCT and training throughput.}
\label{tab:app-fsdp-flow}
\setlength{\tabcolsep}{2.5pt}
\begin{tabular}{@{}rlrr@{}}
\toprule
Jobs & System & JCT (s) & Samples/s \\
\midrule
% inlined from plots/data/pgf/fsdp-flow-compact-body.tex
1 & \sysname & (257.3) & 15.545 \\
1 & NCCL & (313.0) & 12.780 \\
2 & \sysname & (465.7, 465.8) & 15.509 \\
2 & NCCL & (802.8, 803.2) & 9.376 \\
4 & \sysname & (921.1, 1048.9, 1023.1, 1001.9) & 13.890 \\
4 & NCCL & (1963.1, 2144.7, 2180.0, 2143.2) & 6.977 \\
\bottomrule
\end{tabular}
\end{table}

%% file: plots/fig-app-fsdp-phase.tex
\begin{figure}[htbp]
\centering
\begin{tikzpicture}
\begin{groupplot}[
  group style={group size=2 by 1,horizontal sep=0.17\linewidth},
  arbor axis,arbor panel,scale only axis,width=0.32\linewidth,height=0.31\linewidth,
  xmin=0,xmax=17,xtick={1,4,8,12,16},xlabel={Jobs $J$},ylabel={Phase time (ms)},
  unbounded coords=jump,
]
\nextgroupplot[title={(a) Forward},ymin=0,ymax=22,ytick={0,5,10,15,20},legend to name=fsdpphaselegend,legend columns=3]
\addplot[m0line] table[col sep=comma,x=jobs,y=triad,
  restrict expr to domain={\thisrow{phase}}{0:0}]
{plots/data/pgf/fsdp8b-phase-presentation.csv};
\addlegendentry{\sysname}
\addplot[m4line] table[col sep=comma,x=jobs,y=nccl_flat,
  restrict expr to domain={\thisrow{phase}}{0:0}]
{plots/data/pgf/fsdp8b-phase-presentation.csv};
\addlegendentry{NCCL-flat}
\addplot[m5line] table[col sep=comma,x=jobs,y=nccl_nvlink,
  restrict expr to domain={\thisrow{phase}}{0:0}]
{plots/data/pgf/fsdp8b-phase-presentation.csv};
\addlegendentry{NCCL-NVLink}
\nextgroupplot[title={(b) Backward},ymin=0,ymax=120,ytick={0,30,60,90,120}]
\addplot[m0line] table[col sep=comma,x=jobs,y=triad,
  restrict expr to domain={\thisrow{phase}}{1:1}]
{plots/data/pgf/fsdp8b-phase-presentation.csv};
\addplot[m4line] table[col sep=comma,x=jobs,y=nccl_flat,
  restrict expr to domain={\thisrow{phase}}{1:1}]
{plots/data/pgf/fsdp8b-phase-presentation.csv};
\addplot[m5line] table[col sep=comma,x=jobs,y=nccl_nvlink,
  restrict expr to domain={\thisrow{phase}}{1:1}]
{plots/data/pgf/fsdp8b-phase-presentation.csv};
\end{groupplot}
\node[anchor=south,yshift=13pt] at ($(group c1r1.north west)!0.5!(group c2r1.north east)$) {\pgfplotslegendfromname{fsdpphaselegend}};
\end{tikzpicture}
\caption{[Simulation] 8B FSDP phase time vs.\ job count.}
\label{fig:app-fsdp-phase}
\end{figure}
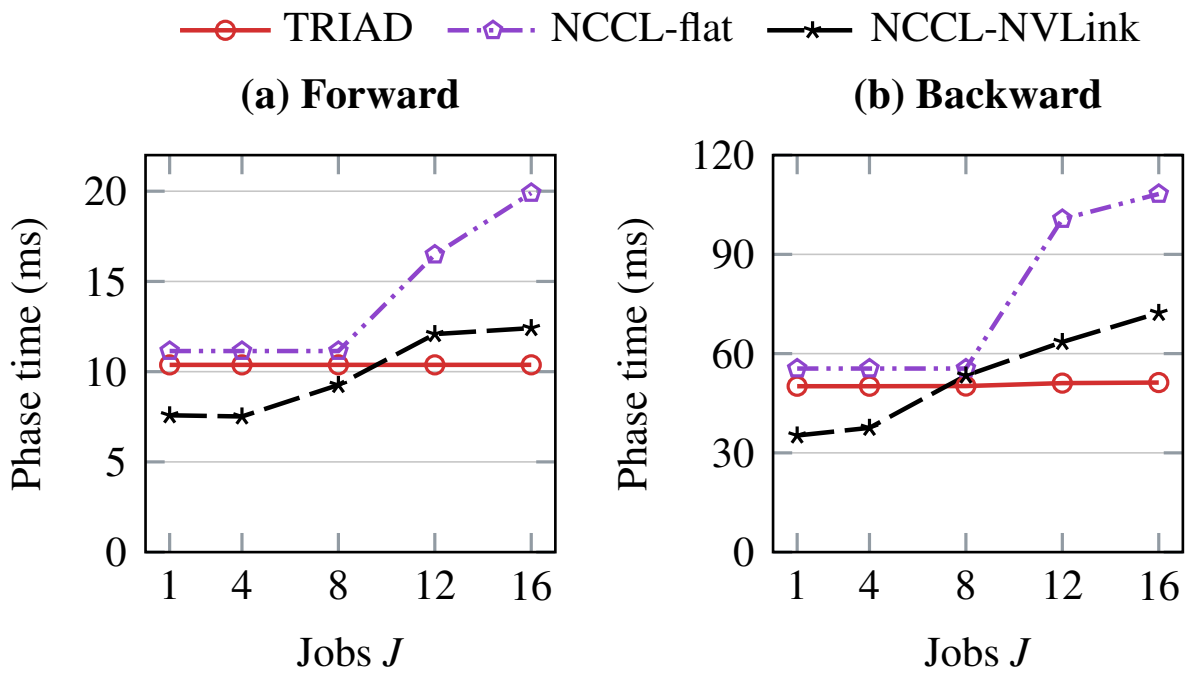

%% file: plots/tab-app-classic3d.tex
\begin{table}[htbp]
\centering\footnotesize
\captionsetup{width=\linewidth}
\caption{[Simulation] 70B backward-tail duration (ms).}
\label{tab:app-classic3d}
\setlength{\tabcolsep}{1.5pt}
\sisetup{round-mode=places,round-precision=2}
\begin{tabular}{@{}lrrrrr@{}}
\toprule
% inlined from plots/data/pgf/classic3d-compact-body.tex
System & $1\times2\mathrm{k}$ & $1\times512$ & $4\times512$ & $2\times256$ & $8\times256$ \\
\midrule
\sysname & \textbf{\num{358.791}} & \textbf{\num{350.544}} & \textbf{\num{376.935}} & \textbf{\num{349.960}} & \textbf{\num{376.212}} \\
SwitchML & \underline{\num{477.716}} & \num{481.080} & \underline{\num{481.960}} & \num{480.660} & \underline{\num{482.462}} \\
ATP & \num{860.796} & \num{487.986} & \num{991.616} & \underline{\num{406.301}} & \num{494.858} \\
A2TP & \num{708.031} & \underline{\num{478.037}} & \num{752.596} & \num{410.789} & \num{491.901} \\
NCCL & \num{592.643} & \num{486.684} & \num{597.854} & \num{440.077} & \num{495.453} \\
Reduction & 24.9\% & 26.7\% & 21.8\% & 13.9\% & 22.0\% \\
\bottomrule
\end{tabular}
\end{table}

%% file: plots/tab-app-fsdp405b.tex
\begin{table}[htbp]
\centering
\footnotesize
\caption{[Simulation] 405B backward-tail duration (ms).}
\label{tab:app-fsdp405b}
\setlength{\tabcolsep}{3pt}
\sisetup{round-mode=places,round-precision=2}
\begin{tabular}{@{}lrrr@{}}
\toprule
Jobs $\times$ GPUs/job & \sysname & NCCL & Reduction \\
\midrule
% inlined from plots/data/pgf/fsdp405b-arbor-nccl-table-body.tex
$1\times2\mathrm{k}$ & \num{3107.003} & \num{4236.405} & $26.7\%$ \\
$1\times512$  & \num{1772.138} & \num{2370.280} & $25.2\%$ \\
$4\times512$  & \num{2012.483} & \num{3618.359} & $44.4\%$ \\
$2\times256$  & \num{1498.647} & \num{1878.085} & $20.2\%$ \\
$8\times256$  & \num{1766.740} & \num{2707.193} & $34.7\%$ \\
\bottomrule
\end{tabular}
\end{table}